\documentclass[12pt]{article}

\usepackage[T1]{fontenc}
\usepackage{lmodern}

\usepackage{setspace}
\setdisplayskipstretch{1}

\usepackage[margin=1.25in]{geometry}

\usepackage[dvipsnames]{xcolor}
\usepackage{pdfpages}
\usepackage{float}
\usepackage{multirow}
\usepackage{caption}
\usepackage{subcaption}
\usepackage{epigraph}
\usepackage{titlesec}

\titleformat{\section}
  {\normalfont\large\bfseries}{\thesection}{1em}{}
\titleformat{\subsection}
  {\normalfont\normalsize\bfseries}{\thesubsection}{1em}{}

\usepackage{mathtools}
\usepackage{amssymb}
\usepackage{amsthm}
\usepackage{amsfonts}
\usepackage{aliascnt}
\usepackage{accents}
\usepackage{dutchcal}
\usepackage{bbm}
\makeatletter
\DeclareFontEncoding{LS2}{}{\noaccents@}
\DeclareFontSubstitution{LS2}{libertinust1mathex}{m}{n}
\DeclareSymbolFont{uprightintegrals}{LS2}{libertinust1mathex}{m}{n}
\DeclareMathSymbol{\upintop}{\mathop}{uprightintegrals}{"7E}
\renewcommand{\int}{\DOTSI\upintop\ilimits@}
\makeatother

\usepackage{enumitem}
\usepackage{sgame}
\usepackage{tikz}
\usepackage{tikz-cd}
\usetikzlibrary{calc,shapes,arrows}
\usepackage{tcolorbox}
\usepackage{listings}
\usepackage[normalem]{ulem}

\usepackage[round]{natbib}
\newcommand{\E}{\mathbb{E}}
\newcommand{\R}{\mathbf{R}}

\newcommand{\1}{\mathbf{1}}

\newcommand{\Prb}{\mathbb{P}}

\setlist[enumerate]{label=\textnormal{(\roman*)},itemsep=3pt,topsep=5pt}

\newtheorem{theorem}{Theorem}[section]

\newaliascnt{proposition}{theorem}
\newtheorem{proposition}[proposition]{Proposition}
\aliascntresetthe{proposition}

\newaliascnt{lemma}{theorem}
\newtheorem{lemma}[lemma]{Lemma}
\aliascntresetthe{lemma}

\newaliascnt{corollary}{theorem}
\newtheorem{corollary}[corollary]{Corollary}
\aliascntresetthe{corollary}

\newaliascnt{claim}{theorem}

\aliascntresetthe{claim}

\theoremstyle{definition}

\newaliascnt{definition}{theorem}
\newtheorem{definition}[definition]{Definition}
\aliascntresetthe{definition}

\newaliascnt{example}{theorem}
\newtheorem{example}[example]{Example}
\aliascntresetthe{example}

\newaliascnt{assumption}{theorem}

\aliascntresetthe{assumption}

\newaliascnt{condition}{theorem}

\aliascntresetthe{condition}

\newaliascnt{question}{theorem}

\aliascntresetthe{question}

\newaliascnt{remark}{theorem}

\aliascntresetthe{remark}

\newaliascnt{remarks}{theorem}

\aliascntresetthe{remarks}

\newaliascnt{aside}{theorem}

\aliascntresetthe{aside}

\newaliascnt{note}{theorem}

\aliascntresetthe{note}

\usepackage{thmtools}
\usepackage{thm-restate}

\usepackage{hyperref}

\hypersetup{
    colorlinks=true,
    linkcolor=OrangeRed,
    filecolor=Thistle,
    urlcolor=Thistle,
    citecolor=Thistle,
}

\usepackage[nameinlink]{cleveref}

\makeatletter
\@for\geometry@alias:=proposition,lemma,corollary,claim,definition,example,assumption,condition,question,remark,remarks,aside,note\do{%
  \expandafter\def\csname theH\geometry@alias\endcsname{\theHtheorem}%
}
\makeatother

\crefname{theorem}{theorem}{theorems}
\Crefname{theorem}{Theorem}{Theorems}
\crefname{proposition}{proposition}{propositions}
\Crefname{proposition}{Proposition}{Propositions}
\crefname{lemma}{lemma}{lemmas}
\Crefname{lemma}{Lemma}{Lemmas}
\crefname{corollary}{corollary}{corollaries}
\Crefname{corollary}{Corollary}{Corollaries}
\crefname{claim}{claim}{claims}
\Crefname{claim}{Claim}{Claims}
\crefname{definition}{definition}{definitions}
\Crefname{definition}{Definition}{Definitions}
\crefname{example}{example}{examples}
\Crefname{example}{Example}{Examples}
\crefname{assumption}{assumption}{assumptions}
\Crefname{assumption}{Assumption}{Assumptions}
\crefname{axiom}{axiom}{axioms}
\Crefname{axiom}{Axiom}{Axioms}

\makeatletter
\let\cref@old@isrefconsecutive\cref@isrefconsecutive
\def\cref@isrefconsecutive#1#2{%
  \begingroup
    \def\cref@assumptiontype{assumption}%
    \cref@gettype{#1}{\cref@typea}%
    \ifx\cref@typea\cref@assumptiontype
      \endgroup
      \@cref@refconsecutivefalse
    \else
      \endgroup
      \cref@old@isrefconsecutive{#1}{#2}%
    \fi
}
\makeatother

\crefname{condition}{condition}{conditions}
\Crefname{condition}{Condition}{Conditions}
\crefname{question}{question}{questions}
\Crefname{question}{Question}{Questions}
\crefname{remark}{remark}{remarks}
\Crefname{remark}{Remark}{Remarks}
\crefname{remarks}{remarks}{remarks}
\Crefname{remarks}{Remarks}{Remarks}
\crefname{aside}{aside}{asides}
\Crefname{aside}{Aside}{Asides}
\crefname{note}{note}{notes}
\Crefname{note}{Note}{Notes}
\crefname{appendix}{appendix}{appendices}
\Crefname{appendix}{Appendix}{Appendices}

\newcommand{\secref}[1]{\hyperref[#1]{\S\ref*{#1}}}
\newcommand{\conditionref}[1]{\hyperref[#1]{\textcolor{Blue}{\textnormal{\ref*{#1}}}}}
\newcommand{\Conditionref}[1]{\hyperref[#1]{\textcolor{Blue}{\textnormal{\ref*{#1}}}}}

\definecolor{backcolour}{rgb}{0.63,0.79,0.95}
\lstdefinestyle{mystyle}{
  backgroundcolor=\color{backcolour},
  basicstyle=\ttfamily\footnotesize,
  breakatwhitespace=false,
  breaklines=true,
  captionpos=b,
  keepspaces=true,
  numbers=left,
  numbersep=5pt,
  showspaces=false,
  showstringspaces=false,
  showtabs=false,
  tabsize=2
}


\definecolor{editcolor}{rgb}{0.70,0.10,0.10}

\definecolor{extcolor}{rgb}{0.00,0.42,0.22}

\begin{document}
  \title{The Dividing-the-Pie Order}
  \author{Mark Whitmeyer \and Zibo Zhao\thanks{Arizona State University}}
  \date{\today}
  \maketitle
  \begin{abstract}
      We introduce a new stochastic order, which characterizes universal improvements in problems in which a principal distributes rewards from a common pool. For moral hazard in teams, the order ranks monitoring structures; for allocation or procurement with verification, exogenous information structures about agents' types; and for production with a common resource, vectors of (expected) returns. This ``dividing-the-pie'' order is strictly weaker than the lower orthant order and the increasing convex order, and, for fixed equal marginals, is strictly weaker than the reversed supermodular or concordance orders.
  \end{abstract}

  \renewcommand{\contentsname}{Contents\vspace{-15pt}}
  \begingroup
  \makeatletter
  \def\Hy@colorlink#1{\begingroup\color{OrangeRed}}
  \def\Hy@endcolorlink{\endgroup}
  \makeatother
  \tableofcontents
  \endgroup

  \section{Introduction}

  There are many settings in which a principal must decide how to distribute a common resource among several agents. A manager is endowed with a pool of funds from which she can pay her subordinates. Or perhaps there is a single promotion, which she can give to at most one of them. The principal could be a funding agency, endowed with one grant to bestow and several applicants. A headquarters has a fixed budget and several divisions that could use it. 

  Information is valuable to the principal in such problems--about who worked hardest, say, or who is most deserving of a grant. In these ``dividing-the-pie'' problems, what sorts of information are better for a principal than others?

  Consider a principal who wants two agents to work. Working costs each agent \(c>0\), shirking is free, and the principal has a pot of funds of size \(B > 0\) from which she can pay the workers. Compare two possible binary information structures. The first concerns the output of the team: conditional on both agents working, ``success'' realizes with probability \(1/2\) and any shirking by either results in ``fail.'' The second ranks the agents: if both agents work, each is named the better agent with probability \(1/2\), and one who shirks is never named. 

  Notably, provided the other agent works, the two information structures are equally informative about either agent: under either one, a particular event occurs with probability \(1/2\) when he works and never when he shirks. But they have radically different consequences for the principal's contracting problem. Suppose she wishes to induce effort--of course, the principal pays each agent after and only after the event that his shirking rules out, and the payment must be at least \(2c\) for him to work. Under the first information structure, this event is the same for both agents, so the principal must pay \(4c\) in total after a success. But when they are ranked, the two events are disjoint, and she never pays more than \(2c\). As a result, when $2c\leq B<4c$, the ranking induces both agents to work but team output cannot.

  Also notably, the standard comparisons of information do not produce this ranking! First, neither signal is more informative than the other in the sense of \citet{blackwell1953}. Team output can certify that nobody shirked, which the ranking cannot do, while the ranking distinguishes the two unilateral deviations, which team output cannot. The multivariate convex order and the linear convex order,\footnote{These orders are useful in contracting problems \citep{chen2026}.} applied to likelihood ratios, also fail to rank the two information structures. For one, both compare the sum of the likelihood ratios across agents, which is not one of the margins on which a principal dividing a pie acts.

  In this paper, we introduce the stochastic order that compares information in these problems. For an integrable random vector \(X=(X_1,\ldots,X_n)\), take the statistic
  \[M_X(\alpha,\lambda)\coloneqq \E\left[\max\left\{0,\max_{1\leq i\leq n}\left(\alpha_i+\lambda_iX_i\right)\right\}\right], \qquad (\alpha\in\R^n,\ \lambda\in\R_+^n),\]
  and say that \(X\) dominates \(Y\) in the \emph{dividing-the-pie order}, \(X\succeq_{\mathsf{DTP}}Y\), if \(M_X(\alpha,\lambda)\geq M_Y(\alpha,\lambda)\) for every \(\alpha\) and \(\lambda\) (\Cref{def:order}). The expression inside the expectation is the value of a simple decision: you see the realization of \(X\) and then give one unit of a resource to one of \(n\) agents or to nobody, where the value of giving it to agent \(i\) is \(\alpha_i+\lambda_iX_i\). \(X\succeq_{\mathsf{DTP}}Y\) if and only if the strongest claim, \(\max_i(\alpha_i+\lambda_iX_i)\), is larger under \(X\) in the increasing convex order for all intercepts and slopes.

  Three consequences are especially revealing about the order. First, it favors coordinates that are individually larger or more dispersed: \(X\succeq_{\mathsf{DTP}}Y\) implies that each \(X_i\) dominates \(Y_i\) in the increasing convex order (because you can ignore all agents but one). Second, holding the marginal distributions fixed, it penalizes positive dependence. After all, when both of two claims are strong at once, only one can be served. Third, for Gaussian random vectors with equal means, it reduces to comparisons of the variance of each coordinate and of each positively weighted difference between two coordinates (\Cref{prop:gaussian-vectors}). These are the two margins on which you act, whether an agent is worth serving at all and which of two agents to serve.

  In \secref{sec:statistical}, we translate the order to information structures, which is easiest to understand through a contracting interpretation. Take a ``target'' state, and for each of \(n\) agents, a set of unilateral deviations. Following each signal, each deviation gets a ``score,'' which is one minus its likelihood ratio relative to the target and indicates evidence against that deviation. If the principal gives agent \(i\) a signal-contingent share of the pie \(w_i\), then high-score realizations are precisely those on which rewarding him favors the target over the deviation. And because the agents are fed from a common pie, the principal must decide whose evidence to reward after each realization. The dividing-the-pie order compares experiments precisely by how well they permit her to make this choice. More concretely, \Cref{thm:replacement} says that \(P\succeq_\Phi Q\) (dominance in the dividing-the-pie order for experiments) if and only if every rule dividing the pie under \(Q\) can be replaced by one under \(P\) that gives each agent the same expected share in the target state and a weakly smaller expected share after each of his deviations. In the opening example, the agents' scores move together under team output and in opposite directions under this ranking.

  We study four applications. The first, in \secref{sec:model}, is moral hazard in teams with a cap on total payments, as we have already discussed. In addition to this cap being a common constraint placed on managers in organizations, it also arises naturally in relational contracts, in which the principal cannot credibly promise more than the surplus from continuing the relationship \citep{levin2002}.\footnote{In \Cref{sec:relational}, we derive the smallest pool of discretionary payments that deters a given collection of deviations and, from it, the lowest discount factor at which a stationary relational contract sustains the target action profile.}

  Our second and third applications replace hidden actions with hidden types. In \secref{sec:allocation}, a principal allocates a single object without transfers among agents who all want it. The agents report their types, and the principal then observes a signal whose distribution depends on their true types. The object is the only reward she can offer, and a false report takes on the role of shirking. Just like in that environment, the principal would like to give the object to an agent after realizations that are likely if his report is true and unlikely if it is false. Again, the comparison is weaker than Blackwell's because the principal must tell a true report from a false one but never needs to tell two false reports apart. \Cref{thm:allocation} reveals that \(P\) dominates \(Q\) in the dividing-the-pie order at every profile of reports if and only if every allocation rule that the principal can implement under \(Q\) she can also implement under \(P\).

  In \secref{sec:procurement}, now the allocation is a pre-specified function of the reports, the agents have private costs, and the principal compensates them subject to a cap on total payments. Provided distinct report profiles lead to distinct allocations, \Cref{thm:procurement} states that the same dividing-the-pie comparison holds if and only if \(P\) weakly lowers the principal's minimum expected payment for every specification of the agents' costs.

  Our fourth application, in \secref{sec:production}, does not contain an incentive problem. Instead, a planner observes a vector of returns and then divides a productive resource between two activities. The dividing-the-pie order also compares distributions of skills in the model of \citet{roy1951}. If each worker joins the sector in which he produces the most (or none if he would produce a negative amount in every sector), aggregate output is \(M_X(\alpha,\lambda)\), where \(\lambda_i\) is the price of skill in sector \(i\) and \(\alpha_i\) is output that does not depend on skill. Hence, \(X\succeq_{\mathsf{DTP}}Y\) if and only if the workforce \(X\) can match every vector of sectoral employment attainable under \(Y\) while supplying weakly more total skill to every sector (\Cref{prop:roy-frontier}). Holding fixed the distribution of skill in each sector, output is lowest when the same workers are the most skilled in every sector.

  \paragraph{Organization.} \secref{sec:probability-characterizations} defines and characterizes the order. \secref{sec:statistical} carries it over to experiments. \secref{sec:model}, \secref{sec:allocation}, \secref{sec:procurement}, and \secref{sec:production} study four applications, and finally \secref{sec:comparisons} compares the DTP order with others. \Cref{app:omitted} contains omitted proofs. We defer to \Cref{app:supplement,sec:gausss,sec:frontier,sec:relational,app:compare} further characterizations, results on supplementary information and on relational contracts, as well as miscellanea related to the comparisons with other orders.

  \section{The Dividing-the-Pie Order}
  \label{sec:probability-characterizations}

  For an integrable random vector \(X=(X_1,\ldots,X_n)\),\footnote{Throughout, we make the standing assumption that all random vectors are integrable.} define
  \begin{equation} \label{eq:max-transform} M_X(\alpha,\lambda) \coloneqq \E\left[\max\left\{0,\max_{1\leq i\leq n} \left(\alpha_i+\lambda_iX_i\right)\right\}\right], \qquad (\alpha\in\R^n,\ \lambda\in\R_+^n). \end{equation}
  \begin{definition}\label{def:order} For random vectors \(X,Y\in\R^n\), \(X\) dominates \(Y\) in the \emph{dividing-the-pie (DTP) order}, \(X\succeq_{\mathsf{DTP}} Y\), if \(M_X(\alpha,\lambda)\geq M_Y(\alpha,\lambda)\) for every \(\alpha\in\R^n\) and \(\lambda\in\R_+^n\).
  \end{definition}

  \begin{definition}\label{def:convex-orders} For random variables \(A,B \in \R\), \(A\) dominates \(B\) in the \emph{increasing convex order}, \(A\geq_{\mathrm{icx}}B\), if \(\E(A-k)_+\geq\E(B-k)_+\) for every \(k\in\R\). \(A\) dominates \(B\) in the \emph{convex order}, \(A\geq_{\mathrm{cx}}B\), if, in addition, \(\E A = \E B\).
  \end{definition}

  Let \(\1\) denote a vector of ones. For \(\alpha\in\R^n\) and \(\lambda\in\R_+^n\) and random vectors \(X,Y\in\R^n\), write \(T(X) \coloneqq\max_{1\leq i\leq n}(\alpha_i+\lambda_iX_i)\). Let \(F_X(x)\coloneqq\mathbb{P}(X_1\leq x_1,\ldots,X_n\leq x_n)\) denote the joint cumulative distribution function (CDF) of \(X\).

  \begin{proposition}
  \label{prop:max-icx}
  For random vectors \(X,Y\in\R^n\), the following are equivalent: 
  \begin{enumerate}[nosep,noitemsep,label=(\roman*)]
  \item\label{cond:max-icx-i} \(X\succeq_{\mathsf{DTP}}Y\).
  \item\label{cond:max-icx-ii} \(T(X)\geq_{\mathrm{icx}}T(Y)\) for every \(\alpha\in\R^n\) and \(\lambda\in\R_+^n\).
  \item\label{cond:max-icx-iii} \(\int_0^\infty \left[F_X(x+tv)-F_Y(x+tv)\right] dt\leq0\) for every \(x\in\R^n\) and \(v\in\R_{++}^n\).
  \end{enumerate}
  \end{proposition}

  \subsection{Gaussian \& lognormal vectors}
  \label{subsec:gaussian-vectors}

  Suppose that \(X\) and \(Y\) have the same mean. If \(X\succeq_{\mathsf{DTP}}Y\), then each \(X_i \geq_{\mathrm{cx}} Y_i\) and likewise for every difference \(\lambda_iX_i-\lambda_jX_j\) with nonnegative weights. For Gaussian random vectors, these necessary comparisons are also sufficient.
  \begin{proposition}
  \label{prop:gaussian-vectors}
  Let \(X\) and \(Y\) be Gaussian random vectors in \(\R^n\) with \(\E X=\E Y\) and covariance matrices \(\Sigma^X\) and \(\Sigma^Y\), and let \(\Omega\coloneqq\Sigma^X-\Sigma^Y\). The following are equivalent:
  \begin{enumerate}[nosep,noitemsep,label=(\roman*)]
  \item\label{cond:gaussian-vectors-i} \(X\succeq_{\mathsf{DTP}}Y\).
  \item\label{cond:gaussian-vectors-ii} \(\operatorname{Var}(X_i)\geq\operatorname{Var}(Y_i)\) for every \(i\), and \(\operatorname{Var}(\lambda_iX_i-\lambda_jX_j)\geq\operatorname{Var}(\lambda_iY_i-\lambda_jY_j)\) for every \(i\neq j\) and \(\lambda_i,\lambda_j\geq0\).
  \item\label{cond:gaussian-vectors-iii} \(\Omega_{ii}\geq0\) for every \(i\), and \(\Omega_{ij}\leq\sqrt{\Omega_{ii}\Omega_{jj}}\) for every \(i\neq j\).
  \end{enumerate}
  \end{proposition}

  In general, the multivariate convex order between \(X\) and \(Y\) requires that \(\Omega=\Sigma^X-\Sigma^Y\) be positive semidefinite, that is, \(u^\top\Omega u\geq0\) for every \(u\in\R^n\). \conditionref{cond:gaussian-vectors-ii} requires this comparison only when \(u\) has one nonzero coordinate or two nonzero coordinates of opposite signs.

  Suppose now that \(S\) and \(S'\) are lognormal and have the same mean. Here again, if \(S_i\geq_{\mathrm{cx}} S'_i\) for every \(i\) and likewise for every difference \(\lambda_i S_i-\lambda_j S_j\) with nonnegative weights, then \(S\succeq_{\mathsf{DTP}}S'\).

  \begin{proposition}\label{prop:lognormal-vectors}
  Let \(S\) and \(S'\) be lognormal random vectors in \(\R^n\) with \(\E S=\E S'\), let \(\Sigma\) and \(\Lambda\) be the covariance matrices of \(\log S\) and \(\log S'\), respectively, and let \(\Omega\coloneqq\Sigma-\Lambda\). The following are equivalent:
  \begin{enumerate}[nosep,noitemsep,label=(\roman*)]
  \item\label{cond:lognormal-vectors-i} \(S\succeq_{\mathsf{DTP}}S'\).
  \item\label{cond:lognormal-vectors-iii} \(\Omega_{ii}\geq0\) for every \(i\), and \(\Omega_{ij}\leq\sqrt{\Omega_{ii}\Omega_{jj}}\) for every \(i\neq j\).
  \end{enumerate}
  \end{proposition}
  
  \subsection{Fixed marginal distributions}
  \label{sec:fixed-marginals}

  For bivariate random vectors with the same marginals, \(F_X\leq F_Y\) implies \(X\succeq_{\mathsf{DTP}} Y\).\footnote{Each function \(\max\{0,\alpha_1+\lambda_1x_1,\alpha_2+\lambda_2x_2\}\), with \(\lambda_1,\lambda_2\geq0\), is submodular, and so \citet[Theorem~2 and Corollary~2.1]{tchen1980} imply that \(X\succeq_{\mathsf{DTP}} Y\) whenever \(F_X\leq F_Y\) and the marginals agree.}

  For \(a,b\geq0\), write \(D(X;r,s) \coloneqq a(X_1-r)_+-b(X_2-s)_+\) for \(r, s \in \R\).
  \begin{proposition}
  \label{prop:fixed-marginal-characterizations}
  Let \(X,Y\in\R^2\) have identical marginals. The following are equivalent:
  \begin{enumerate}[label=(\roman*),nosep,noitemsep]
  \item\label{cond:fixed-marginal-characterizations-i} \(X\succeq_{\mathsf{DTP}} Y\).
  \item\label{cond:fixed-marginal-characterizations-ii} For every \(r,s\in\R\) and \(a,b\geq0\), \[\E\min\left\{a(X_1-r)_+,b(X_2-s)_+\right\} \leq \E\min\left\{a(Y_1-r)_+,b(Y_2-s)_+\right\}.\]
  \item\label{cond:fixed-marginal-characterizations-iii} For every \(r,s\in\R\) and \(a,b\geq0\), \(D(X;r,s)\geq_{\mathrm{cx}}D(Y;r,s)\).
  \end{enumerate}
  \end{proposition}

  For \(a,b>0\), let \(W=\min\{a(X_1-r)_+,b(X_2-s)_+\}\). Since \(W\geq0\), \(\E W=\int_0^\infty\mathbb{P}(W>t) dt\). For \(t\geq0\), \(W>t\) if and only if both \(X_1>r+t/a\) and \(X_2>s+t/b\). Therefore, \(\E\min\left\{a(X_1-r)_+,b(X_2-s)_+\right\} =\int_0^\infty \mathbb{P}\left(X_1>r+\frac{t}{a},\ X_2>s+\frac{t}{b}\right) dt\).

  \subsubsection{Extremal couplings}
  \label{subsec:extremal-couplings}

  For a CDF \(F_i\), let \(Q_i(u)\coloneqq\inf\{x\in\R\colon F_i(x)\geq u\}\), \(0<u<1\), denote its quantile function. Let \(\mu_1,\ldots,\mu_n\) be laws with CDFs \(F_1,\ldots,F_n\), and let \(U\) be uniform on \((0,1)\). Define \(Z^+\coloneqq(Q_1(U),\ldots,Q_n(U))\), and when \(n=2\), \(Z^-\coloneqq(Q_1(U),Q_2(1-U))\).

  \begin{proposition}
  \label{prop:extremal-couplings}
  \begin{enumerate}[nosep,noitemsep,label=(\roman*)]
  \item\label{cond:extremal-couplings-i} For laws \(\mu_1,\mu_2\), every coupling \(Z\) of these marginals satisfies \(Z^-\succeq_{\mathsf{DTP}} Z\succeq_{\mathsf{DTP}} Z^+\).
  \item\label{cond:extremal-couplings-ii} For laws \(\mu_1,\ldots,\mu_n\), every coupling \(Z\) of these marginals satisfies \(Z\succeq_{\mathsf{DTP}} Z^+\). 
  \item\label{cond:extremal-couplings-iii} For every \(n\geq3\), there are marginals for which no coupling dominates all other couplings in \(\succeq_{\mathsf{DTP}}\), which failure occurs when every marginal assigns probability \(1/2\) to each of \(-a\) and \(a\), for any \(a\in(0,1)\).
  \end{enumerate}
  \end{proposition}

  \citet[Theorem~4]{tchen1980} constructs a coupling for which \(\max\{Z_1,\ldots,Z_k\}\) is stochastically largest for every \(k\). The DTP order requires the comparison for every choice of separate intercepts and slopes. %, including tests that select any pair of coordinates.

  \section{Statistical experiments}
  \label{sec:statistical}

  Let \(\Theta\) be a finite set of states. An experiment \(P\) consists of a finite set of signals \(S\) and a conditional distribution \(P_\theta\) on \(S\) for each \(\theta\in\Theta\).\footnote{It is easy to see that \Cref{thm:replacement,thm:core,thm:two,thm:allocation,thm:procurement} also hold on general measurable signal spaces with finite \(\Theta\).} Let \(p_\theta(s)\) denote the probability of signal \(s\) conditional on state \(\theta\). A second experiment \(Q\) has finite set of signals \(T\) and conditional distributions \(Q_\theta\), with probabilities \(q_\theta(t)\).

  For the comparison below, label the states \(0\) and \((i,d)\), where \(i=1,\ldots,n\) and \(d\) belongs to a finite nonempty set \(D_i\): \(\Theta=\{0\}\cup\{(i,d)\colon i=1,\ldots,n,\ d\in D_i\}\).\footnote{In the applications, \(0\) will denote an action or type profile, and \((i,d)\) will denote an alternative that changes only agent \(i\)'s action or type.} For \(f\colon S\to\R\), let \(P_\theta f\coloneqq\sum_{s\in S}p_\theta(s)f(s)\) be its expected value conditional on state \(\theta\). For each \(i\), collect the probabilities and expected values for \(d\in D_i\) into the vectors \(p_i(s)\coloneqq(p_{id}(s))_{d\in D_i}\) and \(P_i f\coloneqq(P_{id}f)_{d\in D_i}\). Do analogously for \(Q\).
  When \(D_i=\{d\}\), omit \(d\) and write \(P_i,p_i,Q_i,q_i\) for \(P_{id},p_{id},Q_{id},q_{id}\).

  For \(a\in\R_+^n\) and \(b_i\in\R_+^{D_i}\), define
  \begin{equation} \label{eq:density-transform} \Phi_P(a,b)\coloneqq \sum_{s\in S} \max\{0,a_i p_0(s)-b_i\cdot p_i(s)\colon i=1,\ldots,n\}. \end{equation}
  The experiment \(P\) dominates \(Q\), \(P\succeq_\Phi Q\), if \(\Phi_P(a,b)\geq\Phi_Q(a,b)\) for every such \(a,b\).\footnote{Intuitively, \(\Phi_P(a,b)\) is the maximum weighted net payoff of a principal who observes the signal and then divides one unit of a common pie among the agents. Giving one unit to agent \(i\) yields \(a_i\) in the target state, costs \(b_{id}\) in state \((i,d)\), and yields zero when another agent deviates. Because the principal's payoff is linear in the division, an optimal rule either assigns the entire pie to one agent or to nobody.}

  To relate this comparison to the order on random vectors, suppose that \(p_0(s)>0\) for every \(s\in S\) and \(q_0(t)>0\) for every \(t\in T\). Define \(L_i(s)\coloneqq\frac{p_i(s)}{p_0(s)}\), \(X_i(s)\coloneqq\1-L_i(s)\), and \(Y_i(t)\coloneqq\1-\frac{q_i(t)}{q_0(t)}\). We regard \(X=(X_i)_{i=1}^n\) as a random vector under \(s\sim P_0\) and call \(X\) the \textit{score vector} of \(P\). Likewise for \(Y\).

  To match the coefficient vector \(b_i\) in \eqref{eq:density-transform}, we extend \eqref{eq:max-transform} by replacing the product \(\lambda_iX_i\) with the inner product \(\lambda_i\cdot X_i\):
  \begin{equation} \label{eq:block-max-transform} M_X(\alpha,\lambda)\coloneqq \E\max\{0,\alpha_i+\lambda_i\cdot X_i\colon i=1,\ldots,n\}, \qquad (\alpha\in\R^n,\ \lambda_i\in\R_+^{D_i}). \end{equation}
  As before, \(X\succeq_{\mathsf{DTP}} Y\) means that \(M_X(\alpha,\lambda)\geq M_Y(\alpha,\lambda)\) for every such \(\alpha,\lambda\).

  Notably, \(P\succeq_{\Phi} Q\) \(\iff\) \(X\succeq_{\mathsf{DTP}} Y\).\footnote{Indeed, \(p_0(s)\left(\alpha_i+\lambda_i\cdot X_i(s)\right) =\left(\alpha_i+\lambda_i\cdot\1\right)p_0(s) -\lambda_i\cdot p_i(s)\). Set \(a_i=\alpha_i+\lambda_i\cdot\1\) and \(b_i=\lambda_i\). If \(a_i<0\), the expression on the right-hand side is weakly negative at every signal. Replacing this \(a_i\) by zero thus leaves the maximum with zero unchanged. Conversely, given \(a,b\geq0\), choose \(\lambda_i=b_i\) and \(\alpha_i=a_i-b_i\cdot\1\), and take expectations.} Equivalently, \(X\succeq_{\mathsf{DTP}} Y\) \(\iff\) \((b_i\cdot X_i)_i\succeq_{\mathsf{DTP}}(b_i\cdot Y_i)_i\) for every collection \(b_i\in\R_+^{D_i}\). Let \(\mu\) be a law for \(x=(x_{id})\) under which every coordinate is at most one and has mean zero. Define probability measures
  \begin{equation} \label{eq:canonical-score-experiment} P_0(dx)\coloneqq\mu(dx), \qquad \text{\&} \qquad P_{id}(dx)\coloneqq(1-x_{id})\mu(dx).\end{equation}
  And write \(\Delta\coloneqq\{x\in\R_+^n\colon\sum_i x_i\leq1\}\).

  \begin{theorem}\label{thm:replacement} Fix \(B>0\). Then \(P\succeq_{\Phi} Q\) if and only if, for every \(w\colon T\to B\Delta\), there is \(v\colon S\to B\Delta\) such that \(P_0v_i=Q_0w_i\) and \(P_iv_i\leq Q_iw_i\) for every \(i\). This property holds for one positive \(B\) if and only if it holds for every positive \(B\).
  \end{theorem}

  \(P\) dominates \(Q\) exactly when it can deliver the same rewards while leaving every deviating agent with less. To see why, fix weights \(a,b\geq0\) and value a rule \(v\) under \(P\) at \(\sum_i\left(a_iP_0v_i-b_i\cdot P_iv_i\right)\). This value is linear in \(v\), and the rules \(v\colon S\to B\Delta\) form a compact convex set whose extreme points are the rules that, after each signal, give the entire pie to one agent or to nobody. Some extreme point is optimal: after each signal \(s\), it gives the pie to an agent maximizing \(a_ip_0(s)-b_i\cdot p_i(s)\), provided that this maximum is positive, and nothing otherwise. As a result, the best rule under \(P\) is worth \(B\Phi_P(a,b)\), and the best rule under \(Q\) is worth \(B\Phi_Q(a,b)\). One direction is now immediate: a replacement \(v\) is worth at least as much under \(P\) as \(w\) is under \(Q\), whatever the weights, so \(\Phi_P(a,b)\geq\Phi_Q(a,b)\).

  For the converse, suppose that some rule \(w\) under \(Q\) cannot be replaced. The expected rewards generated by \(w\) then lie outside the closed convex set of rewards attainable under \(P\), enlarged to include every increase in rewards after deviations. A strict separating hyperplane delivers weights for which \(w\) is worth strictly more than every rule under \(P\). The enlargement makes \(b\) nonnegative, and a negative \(a_i\) can be replaced by zero, because agent \(i\) is then never given the pie under \(P\) in either case, and the value of \(w\) can only rise. Since \(w\) is worth at most \(B\Phi_Q(a,b)\), we obtain \(\Phi_Q(a,b)>\Phi_P(a,b)\), contradicting \(P\succeq_\Phi Q\).\footnote{The equivalence is of the classical kind for comparisons of experiments restricted to a class of decision problems, as in \citet{blackwell1953} and \citet{torgersen1970}.}

  \subsection{Gaussian likelihood ratios}

  Let \(L=(L_{id})\) and \(H=(H_{id})\) be positive random vectors, with one coordinate for each state \((i,d)\in\Theta\setminus\{0\}\), satisfying \(\log L\sim N\left(-\tfrac12\operatorname{diag}\Sigma,\Sigma\right)\) and \(\log H\sim N\left(-\tfrac12\operatorname{diag}\Lambda,\Lambda\right)\).  Likelihood ratios of this form arise from Gaussian experiments: suppose the signal is a random vector \(x\) with law \(N(m_\theta,V)\) in state \(\theta\), where the covariance matrix \(V\) is positive definite and does not depend on the state, and write \(\eta_{id}\coloneqq m_{id}-m_0\). Then
  \[ \log\frac{dP_{id}}{dP_0}(x)=\eta_{id}^\top V^{-1}(x-m_0)-\tfrac12\eta_{id}^\top V^{-1}\eta_{id}. \]
  Under \(P_0=N(m_0,V)\), \(x-m_0\sim N(0,V)\). The displayed log-likelihood ratios are jointly normal, with covariance entries \(\Sigma_{id,je}=\eta_{id}^\top V^{-1}\eta_{je}\) and means \(-\tfrac12\Sigma_{id,id}\).

  \begin{proposition}\label{prop:gaussian} Suppose \(\Sigma_{id,id}\geq\Lambda_{id,id}\) for every \(i\) and \(d\in D_i\). If \(\Sigma_{id,ie}\geq\Lambda_{id,ie}\) for every \(i\) and distinct \(d,e\in D_i\), and \(\Sigma_{id,je}\leq\Lambda_{id,je}\) for every \(i\ne j\), \(d\in D_i\), and \(e\in D_j\), then \(X\succeq_{\mathsf{DTP}} Y\). If \(\Sigma_{id,id}=\Lambda_{id,id}\) for every \(i\) and \(d\in D_i\), these inequalities are also necessary for \(X\succeq_{\mathsf{DTP}} Y\). In every case, \(X\succeq_{\mathsf{DTP}} Y\) implies \(\Sigma_{id,id}\geq\Lambda_{id,id}\) for every \(i\) and \(d\in D_i\).
  \end{proposition}

  \section{Application I. Monitoring}\label{sec:model}

  Our first application is to moral hazard in teams when the principal is endowed with a shared reward that she allocates among the agents. This form arises naturally for several reasons. In multilateral relational contracts, self-enforcement bounds total discretionary bonuses by the surplus from continuing the relationship.\footnote{As in, for example, \citet{levin2002}, \citet{kvaloyolsen2019}, and \citet{kvaloyolsen2023}.} When performance assessments are subjective, a principal whose total wage cost depends on her report of the workers' performance would be tempted to understate workers' performance. Committing in advance to the total payout removes the temptation.\footnote{See, e.g., \citet{rajanreichelstein2006}, \citet{budde2007}, and \citet{ishiguroyasuda2023}.} The scarcity of allocatable rewards may be literal: the principal may have only a fixed bonus budget, a prize purse, or a single indivisible prize to allocate.\footnote{\citet{goelhanncaruthers2026} motivate this problem in part by crowdsourcing.} In each case, the agents compete for a common reward, which couples their incentive problems.

  Formally, there are a principal and \(n\) agents, indexed by \(I=\{1,\ldots,n\}\). Each agent chooses an action, following which a monitoring technology generates a signal \(s \in S\), where $S$ is finite. Before the agents choose, the principal commits to a contract \(w\), which, for every signal \(s\), specifies the amount \(w_i(s) \geq 0\) that the principal pays each agent \(i\). Fix a target action profile, denoted \(0\), and for each agent \(i\), let \(D_i\) be a finite nonempty set of deviations from that agent's target action. State \((i,d)\) denotes the profile in which agent \(i\) chooses \(d\in D_i\) and every other agent chooses the target action. Under \(P\), the signal has distribution \(P_0\) in state \(0\) and distribution \(P_{id}\) in state \((i,d)\). We write \(P_i=(P_{id})_{d\in D_i}\).

  We assume that there is a cap \(B>0\) on the sum of payments: after any signal \(s\), the principal may pay the agents at most \(B\) in total, i.e., a contract must satisfy \(\sum_i w_i(s)\leq B\) for every \(s\in S\). The set of \emph{contracts} under \(P\) is
  \[ \mathcal W_P\coloneqq \left\{w\colon S\rightarrow\R_+^n\colon \sum_iw_i(s)\leq B\text{ for every }s\in S\right\}. \]
  The agents are risk neutral and have outside option zero. Agent \(i\)'s target action costs him \(k_{i0}\), and the vector \(k_i=(k_{id})_{d\in D_i}\) records the costs of that agent's deviations. Write \(k=((k_{i0},k_i))_{i\in I} \geq \mathbf{0}\) for the \emph{cost profile}.

  A contract \(w\in\mathcal W_P\) \emph{implements the target} if the agents' participation and incentive-compatibility constraints are satisfied:
  \begin{equation}\label{eq:ic-ir} P_0w_i\geq k_{i0}, \qquad \text{\&} \qquad (P_0w_i)\1-P_iw_i\geq k_{i0}\1-k_i \quad\text{for every }i. \end{equation}
  Let \(C_P(k)\) be the minimum of \(P_0\sum_iw_i\) over contracts satisfying \eqref{eq:ic-ir}, with value \(+\infty\) when no such contract exists. \Cref{thm:replacement} reveals that \(\succeq_{\Phi}\) is exactly the ``right'' order for minimizing this cost.
  \begin{theorem}\label{thm:core} Fix \(B>0\). The following are equivalent:
  \begin{enumerate}[nosep,noitemsep,label=(\roman*)]
  \item\label{cond:core-i} \(P\succeq_{\Phi} Q\).
  \item\label{cond:core-ii} For every \(w\in\mathcal W_Q\), there is \(v\in\mathcal W_P\) such that \(P_0v_i=Q_0w_i\) and \(P_iv_i\leq Q_iw_i\) for every \(i\).
  \item\label{cond:core-iii} \(C_P(k)\leq C_Q(k)\) for every cost profile \(k\).
  \end{enumerate}
  The comparison in \conditionref{cond:core-iii} holds for one \(B > 0\) if and only if it holds for every \(B > 0\).
  \end{theorem}

  \Cref{thm:replacement} delivers \conditionref{cond:core-i} \(\iff\) \conditionref{cond:core-ii}, so the new content in this result is the connection between replacement and implementation cost. Under a contract \(w\), \(Q_0w_i\) is what agent \(i\) receives in expectation when the agents choose the target, while \(Q_iw_i\) records what the contract would still pay him after each of his deviations. Incentives depend on the difference. A replacement contract under \(P\) preserves the first term and weakly lowers the second, thereby giving every agent at least as much reason to choose the target, at exactly the same expected cost to the principal. Replacing an optimal contract under \(Q\) consequently implies \(C_P(k)\leq C_Q(k)\).

  The converse uses the same idea in reverse. Fix any contract \(w\) under \(Q\), and choose the action costs to match its expected payments: set \(k_{i0}\coloneqq Q_0w_i\) and \(k_i\coloneqq Q_iw_i\). The contract \(w\) then leaves agent \(i\) with zero utility whether he chooses the target or any deviation, so every participation and incentive constraint binds. Moreover, no contract can implement the target for less than \(\sum_iQ_0w_i\), because participation alone requires that much. Consequently, if \(P\) weakly lowers the minimum cost for every cost profile, an optimal contract under \(P\) must give each agent exactly \(Q_0w_i\) at the target. Its incentive constraints then require it to give him no more than \(Q_iw_i\) after each deviation. This contract is precisely the replacement in \conditionref{cond:core-ii}.\footnote{\(\succeq_\Phi\) also has bite infinitely repeated games with imperfect public monitoring. Fix the finite action sets of \(n\geq2\) players, each with at least two actions. When does replacing \(Q\) with \(P\) expand the set of equilibrium payoffs for every specification of stage payoffs and every discount factor? Without transfers, we can show that \(P\succeq_\Phi Q\) at every pure action profile is necessary but not sufficient for such an expansion of the set of public communication equilibrium payoffs (in the sense of \citet{rahman2026}). With voluntary transfers and money burning, as in \citet{goldlueckekranz2012}, \(P\succeq_\Phi Q\) at every mixed action profile is sufficient but not necessary for the analogous expansion of the set of public perfect equilibrium payoffs.}

  %In short, the theorem identifies what makes one monitoring technology better than another. A better technology lets the principal preserve the compensation needed to induce the target while withdrawing more of that compensation after deviations. Limited liability requires the principal to provide incentives through positive rewards, and the common cap makes the opportunities to reward different agents compete with one another. \(\succeq_\Phi\) compares technologies by exactly this joint ability.

  \subsection{General payment constraints with two agents}
  \label{sec:two}

  We now replace the cap \(\sum_iw_i(s)\leq B\) by a general restriction on the two agents' payments. Throughout this subsection, \(I=\{1,2\}\). Fix a nonempty, compact, convex, and downward-closed set \(K\subseteq\R_+^2\). A contract assigns to each signal \(s\) a pair of payments \(w(s)\in K\).

  Let \(\overline w_i=\max\{w_i\colon w\in K\}\). Agent \(i\)'s utility from a payment \(x\in[0,\overline w_i]\) is \(u_i(x)\), where \(u_i\) is continuous, strictly increasing, and concave, with \(u_i(0)=0\). The principal's cost of paying \(x\) to agent \(i\) is \(\psi_i(x)\), where \(\psi_i\) is continuous, increasing, and convex, with \(\psi_i(0)=0\). Call a triple \((K,u,\psi)\) satisfying these conditions \emph{admissible}.

  If the agents choose the target action profile, the signal has distribution \(P_0\). The principal's expected cost of a contract \(w\) is, accordingly, \(J_P(w)\coloneqq P_0\left[\psi_1(w_1)+\psi_2(w_2)\right]\). For \(q\in\R^2\) and \(r=(r_1,r_2)\), where \(r_i=(r_{id})_{d\in D_i}\), let \(V_P(q,r)\) be the least expected cost of a contract that satisfies
  \begin{equation}\label{eq:two-exact-constraints} P_0u_i(w_i)=q_i, \qquad \text{\&} \qquad P_iu_i(w_i)\leq r_i \quad(i=1,2). \end{equation}
  Set \(V_P(q,r)=+\infty\) if no contract has these properties.

  Write \(C_P(k)\) for the minimum of the same objective over contracts satisfying participation and incentive compatibility:
  \begin{equation}\label{eq:two-ic-ir} P_0u_i(w_i)\geq k_{i0}, \qquad \text{\&} \qquad \left(P_0u_i(w_i)\right)\1-P_iu_i(w_i) \geq k_{i0}\1-k_i \quad(i=1,2). \end{equation}

  \begin{theorem}\label{thm:two} The following are equivalent:
  \begin{enumerate}[nosep,noitemsep,label=(\roman*)]
  \item\label{cond:two-i} \(P\succeq_{\Phi} Q\).
  \item\label{cond:two-ii} For every admissible \((K,u,\psi)\) and every \(q,r\), \(V_P(q,r)\leq V_Q(q,r)\).
  \item\label{cond:two-iii} For every admissible \((K,u,\psi)\) and every cost profile \(k\), \(C_P(k)\leq C_Q(k)\).
  \end{enumerate}
  \end{theorem}

  In \Cref{thm:core}, the risk neutrality of agents and the linear budget constraint do not give the principal an incentive to smooth payments across signals or between agents. \Cref{thm:two} shows that with two agents, \(\succeq_\Phi\) remains necessary and sufficient with differentially risk averse agents, convex payment costs, and a set of feasible payments that is any compact, convex, downward-closed set \(K\). In such a setting, optimal contracts may not be extreme, and the principal's expected cost \(P_0[\psi_1(w_1)+\psi_2(w_2)]\) depends on the full distribution of the payment \(w(s)=(w_1(s),w_2(s))\). \conditionref{cond:two-ii} $\implies$ \conditionref{cond:two-iii} is immediate, and \conditionref{cond:two-iii} $\implies$ \conditionref{cond:two-i} holds because $K$ also admits all linear budget constraints. 

  To see why \conditionref{cond:two-i} \(\implies\) \conditionref{cond:two-ii}, fix a contract \(w\) under \(Q\) and write payments in utils \(z_i=u_i(w_i)\). The set \(U\subseteq\R_+^2\) of feasible utility pairs is convex and downward closed, and payment costs in utils \(\kappa_i(z_i)\coloneqq\psi_i(u_i^{-1}(z_i))\) are convex. When \(n=2\), the upper boundary of \(U\) is a decreasing concave function \(z_2=b(z_1)\).

  For each signal \(t\), holding agent~1's utility fixed at \(z_1(t)\), the most we can give agent~2 is \(b(z_1(t))\). Flipping the roles of the agents produces a second point on the boundary of \(U\). Let \(\overline z_i=u_i(\overline w_i)\). Include also the endpoints \((0,\overline z_2)\) and \((\overline z_1,b(\overline z_1))\) of the graph of \(b\).\footnote{If \(b(\overline z_1)>0\), agent~2 can receive up to \(b(\overline z_1)\) utils even when agent~1 receives \(\overline z_1\). In this case, we extend the graph of \(b\) vertically down to \((\overline z_1,0)\) and include this point as well.} Consider two successive points \((x,y)\) and \((x',y')\) along the boundary, with \(x\leq x'\) and \(y\geq y'\). Feasibility requires $\1_{\{x<x'\leq z_1\}}+\1_{\{y'<y\leq z_2\}}\leq1$, i.e., the agents divide a pie worth \(x'-x\) to agent~1 and \(y-y'\) to agent~2. Applying \Cref{thm:replacement} separately to each pie yields a replacement \(z'\) under \(P\), feasible by concavity of \(b\), with \(P_0z'_i=Q_0z_i\) and \(P_iz'_i\leq Q_iz_i\).

  The principal also saves on payment costs. To see why, fix one of the points chosen above and let \(k\) be its first coordinate. Together, the pies for which \(x'\leq k\) are worth \(k\) utils to agent~1. From the remaining pies he receives exactly \((z_1-k)_+\) utils under \(Q\) and at least \((z'_1-k)_+\) utils under \(P\). Since his expected utility from each pie at the target is unchanged, \(P_0(z'_1-k)_+\leq Q_0(z_1-k)_+\). The inequality holds for every \(k\in[0,\overline z_1]\), since the left-hand side is convex in \(k\) and the right-hand side is linear between successive values of \(z_1\). Along with \(P_0z'_1=Q_0z_1\), this implies that at the target, agent~1's utility under \(Q\) dominates his utility under \(P\) in the convex order. %The same argument applies to agent~2.

  \section{Application II. Allocation with verification}
  \label{sec:allocation}

  The order \(\succeq_\Phi\) compares verification technologies when a principal allocates an object without transfers. There are \(n\) agents. Agent \(i\) has a type \(\theta_i \in \Theta_i\) (finite) with \(|\Theta_i|\geq2\), and \(\Theta\coloneqq\prod_i\Theta_i\). Every type strictly prefers receiving the object to not receiving it. We normalize the utility from not receiving the object to zero.

  The agents report their types before the principal observes an exogenous signal about their types. Under technology \(P\), conditional on the type profile \(\theta\), the signal has distribution \(P_\theta\) on a finite set \(S\), with probability mass function \(p_\theta\). The law of the signal depends on the true types but not on the reports, and the agents cannot influence it. A direct mechanism specifies allocation probabilities \(q_i(r,s)\) such that \(q_i(r,s)\geq0\) and \(\sum_i q_i(r,s)\leq1\) for every report profile \(r\) and signal \(s\). Note that the principal may leave the object unassigned. Write \(q_i(r)\) for the function \(s\mapsto q_i(r,s)\). Accordingly, \(P_\theta q_i(r)\) is agent \(i\)'s probability of receiving the object when the agents report \(r\) and their true types are \(\theta\).

  A mechanism is \textit{ex-post} incentive compatible (EPIC) if
  \begin{equation}\label{eq:allocation-epic} P_\theta q_i(\theta) \geq P_\theta q_i(r_i,\theta_{-i}) \qquad \text{for every }i,\theta,\text{ and }r_i\in\Theta_i. \end{equation}

  For a full-support prior \(\pi\) on \(\Theta\), a mechanism is Bayesian incentive compatible (BIC) if
  \begin{equation} \label{eq:allocation-bic} \sum_{\theta_{-i}}\pi(\theta_{-i}\mid\theta_i) P_\theta q_i(\theta) \geq \sum_{\theta_{-i}}\pi(\theta_{-i}\mid\theta_i) P_\theta q_i(r_i,\theta_{-i}) \end{equation}
  for every \(i,\theta_i,\) and \(r_i\).

  Let \(\mathcal A_P\) denote the set of truthful allocation profiles \(x_i(\theta)\coloneqq P_\theta q_i(\theta)\) that EPIC mechanisms attain under \(P\), and let \(\mathcal B_P(\pi)\) denote the truthful allocation profiles that BIC mechanisms attain under \(P\) and prior \(\pi\).\footnote{For each technology \(P\), the set \(\mathcal M_P\coloneqq \left\{ \left(P_\theta f_i\right)_{i,\theta} \colon f\colon S\to\R_+^n,\ \sum_i f_i\leq1 \right\}\) is the image of a finite product of simplexes under a linear map, so it is compact and convex. A mechanism selects one element of \(\mathcal M_P\) for each report profile. Both the \textit{ex-post} and Bayesian incentive constraints are closed linear restrictions on this finite family of moments. As a consequence, \(\mathcal A_P\) and \(\mathcal B_P(\pi)\) are compact and convex.} Explicitly,
  \begin{align*}
  \mathcal{A}_P &\coloneqq \left\{\left(P_\theta q_i(\theta)\right)_{i,\theta} \;\middle|\; q\colon\Theta\times S\to\Delta \text{ satisfies \eqref{eq:allocation-epic}}\right\}, \quad \text{\&}\\
  \mathcal{B}_P(\pi) &\coloneqq \left\{\left(P_\theta q_i(\theta)\right)_{i,\theta} \;\middle|\; q\colon\Theta\times S\to\Delta \text{ satisfies \eqref{eq:allocation-bic}}\right\}.
  \end{align*}
  Let \(V_i(\theta)\in\R\) be the principal's value from assigning the object to agent \(i\) at type profile \(\theta\), and call \(V=(V_i(\theta))_{i,\theta}\) the principal's \textit{value profile}, normalizing her value when the object is unassigned to zero. For a set \(\mathcal A\) of truthful allocation profiles, define \(W(\mathcal A;\pi,V) \coloneqq \max_{x\in\mathcal A} \sum_{\theta\in\Theta}\pi(\theta) \sum_i V_i(\theta)x_i(\theta)\). For each report profile \(r\), define \(P[r]\coloneqq \left( P_r; \left(P_{(t_i,r_{-i})}\right)_{i,\ t_i\in\Theta_i\setminus\{r_i\}} \right)\) and \(Q[r]\) analogously.\footnote{$P_r$ is the distribution of the verification signal $s$ when the agents' true type profile is $r$, $P_{(t_i,r_{-i})}$ is the probability distribution of the verification signal $s$ when agent $i$'s true type is $t_i$ (rather than $r_i$) and every other agent's true type is $r_{-i}$.}

  \begin{theorem}
  \label{thm:allocation}
  Fix a full-support prior \(\pi\). The following are equivalent:
  \begin{enumerate}[nosep,noitemsep,label=(\roman*)]
  \item\label{cond:allocation-i} \(P[r]\succeq_\Phi Q[r]\) for every \(r\in\Theta\).
  \item\label{cond:allocation-ii} \(\mathcal A_Q\subseteq\mathcal A_P\).
  \item\label{cond:allocation-iii} \(\mathcal B_Q(\pi)\subseteq\mathcal B_P(\pi)\).\footnote{If \conditionref{cond:allocation-i} fails at \(r\), the same truthful allocation profile violates the inclusion in \conditionref{cond:allocation-iii} for every full-support prior. In the proof we give agent \(i\) nothing unless the other agents' types are \(r_{-i}\). Consequently, a misreport that benefits him at \(r_{-i}\) cannot hurt him elsewhere and is profitable however little probability he assigns to \(r_{-i}\).}
  \end{enumerate}
  \end{theorem}

  \conditionref{cond:allocation-ii} is equivalent to requiring that \(W(\mathcal A_P;\pi,V)\geq W(\mathcal A_Q;\pi,V)\) for every \(V\in\R^{n|\Theta|}\). \conditionref{cond:allocation-iii} is equivalent to requiring that \(W(\mathcal B_P(\pi);\pi,V)\geq W(\mathcal B_Q(\pi);\pi,V)\) for every \(V\in\R^{n|\Theta|}\).

  \citet[Theorem~1]{ballkattwinkel2025} compare pass-fail tests when an agent can deliberately fail. Here the signal is exogenous, so the principal may reward either outcome. Given \(r\), \(P[r]\succeq_\Phi Q[r]\) means that every signal-contingent allocation rule under \(Q\) can be matched by one under \(P\) that gives type \(r\) the same allocation probability and every other type a weakly lower allocation probability. Neither order implies the other.\footnote{For one direction, consider two deterministic tests. Under the first, type \(r\) fails and every other type passes; under the second, the labels pass and fail are reversed. The tests are equivalent under \(\succeq_\Phi\), but the first is not more \(r\)-discerning than the second in the sense of \citet{ballkattwinkel2025}, because their conversion of test outcomes must be increasing. For the other direction, an uninformative test is more \(r\)-discerning in their sense than a test that type \(r\) passes with probability \(1/2\) and another type passes with probability \(9/10\). Under \(\succeq_\Phi\), the latter test is strictly better because the principal can reward failure.} Because every type wants the object, our comparison is weaker than Blackwell's order: the principal need only distinguish type \(r\) from the remaining types, not distinguish those types from one another. For example, with three types, a signal that reveals only whether the type is \(r\) is equivalent here to full revelation.

  \subsection{General allocation constraints with two agents}

  Suppose there are two agents, and let \(K\subseteq\R_+^2\) be nonempty, compact, convex, and downward closed--call such a \(K\) \textit{admissible}. Replace the single-object constraint by \(q(r,s)\in K\). Here \(q_i\) is a quantity of a divisible resource, and type \(\theta_i\) has utility \(v_i(\theta_i)q_i\), with \(v_i(\theta_i)>0\). Write \(\mathcal A_P(K)\) and \(\mathcal B_P(K,\pi)\) for the truthful quantity profiles attained by the corresponding EPIC and BIC mechanisms. Their IC inequalities remain \eqref{eq:allocation-epic} and \eqref{eq:allocation-bic}, but now the principal's value \(V_i(\theta)\) is a value per unit.

  \begin{corollary}
  \label{cor:allocation-general}
  Fix a full-support prior \(\pi\). With two agents, the following statements are equivalent:
  \begin{enumerate}[nosep,noitemsep,label=(\roman*)]
  \item\label{cond:allocation-general-i} \(P[r]\succeq_\Phi Q[r]\) for every \(r\in\Theta\).
  \item\label{cond:allocation-general-ii} \(\mathcal A_Q(K)\subseteq\mathcal A_P(K)\) for every admissible \(K\).
  \item\label{cond:allocation-general-iii} \(\mathcal B_Q(K,\pi)\subseteq\mathcal B_P(K,\pi)\) for every admissible \(K\).
  \end{enumerate}
  Equivalently, for every admissible \(K\) and every value profile \(V\), \(P\) weakly raises the principal's maximum value under EPIC and under BIC.
  \end{corollary}

  \section{Application III. Procurement with verification}
  \label{sec:procurement}

  We can also use our order to compare minimum payments by a principal when agents incur private costs from a prescribed allocation. We retain the finite type spaces \(\Theta_i\) and the verification technologies from \secref{sec:allocation}. The agents report before they observe the verification signal, whose law \(P_\theta\) depends on the true type profile.

  Let \(\mathcal X\) be a finite set of physical outcomes, and fix an injective allocation rule \(x\colon\Theta\to\mathcal X\) and a payment cap \(B>0\). Agent \(i\)'s cost is a function \(c_i\colon\mathcal X\times\Theta_i\to\R_+\) and each has an outside option of \(0\). A mechanism under \(P\) supplements the fixed allocation rule with payments \(w_i(r,s)\) satisfying
  \begin{equation} \label{eq:procurement-cap} w_i(r,s)\geq0, \qquad \text{\&} \qquad \sum_i w_i(r,s)\leq B \end{equation}
  for every report profile \(r\) and signal \(s\). When the true profile is \(\theta\), the agents report \(r\), and the signal is \(s\), agent \(i\)'s utility is \(w_i(r,s)-c_i(x(r),\theta_i)\).

  For a report profile \(r\), write \(w_i(r)\) for the function \(s\mapsto w_i(r,s)\). If the true type profile is \(\theta\) and the report profile is \(r\), then agent \(i\)'s expected utility is \(U_i(r\mid\theta)\coloneqq P_\theta w_i(r)-c_i(x(r),\theta_i)\). A mechanism is \textit{ex-post} individually rational (EPIR) and \textit{ex-post} incentive compatible (EPIC) if \(U_i(\theta\mid\theta) \geq0\) and \(U_i(\theta\mid\theta) \geq U_i((r_i,\theta_{-i})\mid\theta)\) for every \(i,\theta,\) and \(r_i\in\Theta_i\). For a full-support prior \(\pi\), define the interim utility of type \(t_i\) from reporting \(a_i\) by
  \[ \mathcal U_i(a_i\mid t_i) \coloneqq \sum_{\theta_{-i}}\pi(\theta_{-i}\mid t_i) U_i((a_i,\theta_{-i})\mid(t_i,\theta_{-i})) \]
  Interim individual rationality and Bayesian incentive compatibility require
  \begin{equation}
      \label{eq:procurement} \mathcal U_i(t_i\mid t_i) \geq0, \qquad \text{\&} \qquad \mathcal U_i(t_i\mid t_i) \geq\mathcal U_i(a_i\mid t_i)
  \end{equation}
  for every \(i,t_i,\) and \(a_i\).

  The principal's expected total payment when the agents report truthfully is
  \[ J_P(w;\pi)\coloneqq \sum_{\theta\in\Theta}\pi(\theta)\sum_i P_\theta w_i(\theta). \]
  Let \(C_P(c;\pi)\) be the minimum of \(J_P(w;\pi)\) over EPIR and EPIC payment menus satisfying \eqref{eq:procurement-cap}. Let \(D_P(c;\pi)\) be the corresponding minimum under \eqref{eq:procurement-cap} and \eqref{eq:procurement}.

  \begin{theorem}
  \label{thm:procurement}
  Fix \(B>0\), an injective allocation rule \(x\colon\Theta\to\mathcal X\), and a full-support prior \(\pi\). The following are equivalent:
  \begin{enumerate}[nosep,noitemsep,label=(\roman*)]
  \item\label{cond:procurement-i} \(P[r]\succeq_\Phi Q[r]\) for every \(r\in\Theta\).
  \item\label{cond:procurement-ii} For every collection of cost functions \(c_i\colon\mathcal X\times\Theta_i\to\R_+\), \(C_P(c;\pi)\leq C_Q(c;\pi)\).
  \item\label{cond:procurement-iii} For every such collection of cost functions, \(D_P(c;\pi)\leq D_Q(c;\pi)\).
  \item\label{cond:procurement-iv} For every such collection of cost functions, \(D_Q(c;\pi)<+\infty\) \(\implies\) \(D_P(c;\pi)<+\infty\).
  \end{enumerate}
  \end{theorem}

  \conditionref{cond:procurement-iii} \(\Longleftarrow\) \conditionref{cond:procurement-i} \(\Longrightarrow\) \conditionref{cond:procurement-ii} follow by applying \Cref{thm:replacement} \(r\)-by-\(r\), whereas both converses use the same cost-matching construction as in \Cref{thm:core}. This reveals a surprising isomorphism between procurement with verification and moral hazard in teams. At each report profile \(r\), truthful reporting plays the role of the target action profile in \secref{sec:model}, with each unilateral misreport by a type \(t_i\neq r_i\) playing the role of a unilateral deviation. \conditionref{cond:procurement-iii} \(\implies\) \conditionref{cond:procurement-iv} is immediate. The converse says that to compare minimum expected payments under interim participation and Bayesian incentive compatibility, it suffices to compare the cost profiles for which the principal can implement \(x\).

  \section{Application IV. Production with a common resource}\label{sec:production}
  The order \(\succeq_{\mathsf{DTP}}\) also compares production opportunities when two activities compete for a common resource.\footnote{\citet{chodrudi2005} and \citet{bishliubish2010} are special cases. \citet{chodrudivanmieghem2012} also fits \Cref{cor:production}, with concave production and positive production and switching costs. The dividing-the-pie comparison is also sufficient when only the best of several outcomes matters to a planner, as in the research portfolios of \citet{dasguptamaskin1987}.} Now there are no strategic agents. Instead, a planner observes a vector of returns \(X=(X_1,X_2)\), then simply divides a common productive resource between the two activities. \textit{Feasible} allocations are those belonging to a nonempty compact convex set \(K\subseteq\R_+^2\) that is downward closed. For each activity, let \(r_i\) be a continuous, strictly increasing, concave production function on \([0,\overline q_i]\), where \(\overline q_i\coloneqq\max\{q_i\colon q\in K\}\), and suppose \(r_i(0)=0\). Let \(c_i\) be continuous, nondecreasing, and convex on the same interval, with \(c_i(0)=0\).

  Fix \(K,r,c\). For \(\alpha\in\R^2\) and \(\lambda\in\R_+^2\), define the expected optimized surplus
  \[ V_X(\alpha,\lambda) \coloneqq \E\max_{q\in K} \sum_{i=1}^2\left[ \left(\alpha_i+\lambda_iX_i\right)r_i(q_i)-c_i(q_i) \right]. \]

  \begin{corollary}
  \label{cor:production}
  For random vectors \(X,Y\in\R^2\), the comparison \(X\succeq_{\mathsf{DTP}} Y\) holds if and only if \(V_X(\alpha,\lambda) \geq V_Y(\alpha,\lambda)\) for every \(\alpha,\lambda\) and every feasible resource set, production functions, and cost functions satisfying the preceding assumptions.
  \end{corollary}

  \begin{proof}
  Apply \Cref{prop:optimization-order} with \(u_i=r_i\), for which \(\E\Gamma(v(X))=V_X(\alpha,\lambda)\) and likewise for \(Y\).\end{proof}
  The random vectors in \Cref{cor:production} could also be vectors of posterior means, induced by the planner observing a Blackwell experiment about a random vector of returns. We can simplify things dramatically in a Gaussian environment:
  \begin{example}
  \label{ex:common-noise}
  Let \(n\geq2\), and let \(\theta\) be Gaussian with independent coordinates of unit variance. Experiment \(\mathcal G\) reveals \(\theta_i+\eta+\varepsilon_i\) for each \(i\), and \(\mathcal H\) reveals \(\theta_i+\varepsilon_i'\) for each \(i\). The errors are independent of \(\theta\) and of one another and have mean zero, with \(\operatorname{Var}(\eta)=\tau>0\), \(\operatorname{Var}(\varepsilon_i)=\kappa\geq0\), and \(\operatorname{Var}(\varepsilon_i')=\tau+\kappa\). Let \(J\) be the \(n\times n\) matrix of ones, and let \(\phi(x)\coloneqq1/(1+x)\). The covariance matrices of the posterior means are
  \[ \Sigma^{\mathcal G}=\left[(1+\kappa)I+\tau J\right]^{-1}=\phi(\kappa)\left(I-\tfrac1nJ\right)+\phi(\kappa+n\tau)\tfrac1nJ \qquad\text{\&}\qquad \Sigma^{\mathcal H}=\phi(\kappa+\tau)I. \]
  Hence, \(D=\Sigma^{\mathcal G}-\Sigma^{\mathcal H}\) has entries
  \[
  \begin{aligned}
  D_{ii}&=\left(1-\tfrac1n\right)\phi(\kappa)+\tfrac1n\phi(\kappa+n\tau)-\phi(\kappa+\tau)>0, \quad \text{\&}\\
  D_{ij}&=\tfrac1n\left[\phi(\kappa+n\tau)-\phi(\kappa)\right]<0 \qquad(i\neq j),
  \end{aligned}
  \]
  where the first inequality holds because \(\phi\) is strictly convex. Let \(X^{\mathcal{G}}\) and \(X^{\mathcal{H}}\) denote the distributions of posterior means. By \Cref{prop:gaussian-vectors}, \(X^{\mathcal G}\succeq_{\mathsf{DTP}}X^{\mathcal H}\), but \(X^{\mathcal G}\not\preceq_{\mathsf{DTP}}X^{\mathcal H}\). Neither signal is a garbling of the other.\footnote{\(D\) has the eigenvalue \(\phi(\kappa+n\tau)-\phi(\kappa+\tau)<0\), with the vector of ones as its eigenvector, and the eigenvalue \(\phi(\kappa)-\phi(\kappa+\tau)>0\), so the posterior means are not ranked in the convex order.}
  \end{example}

  In \Cref{ex:common-noise}, the common error makes the planner less informed about the sum of the returns. At the same time, it makes the planner more informed about each return separately and about every positively weighted difference between two returns. \Cref{prop:gaussian-vectors} shows that the dividing-the-pie order requires exactly these latter comparisons. A headquarters that reallocates a fixed budget across projects, as in \citet{stein1997}, is thus better served by an evaluator whose errors are common to the projects than by independent evaluators with the same error variance.

  \subsection{Occupational choice}
  \label{subsec:roy}

  We can also use \(\succeq_{\mathsf{DTP}}\) to compare skill distributions in the model of \citet{roy1951}. A unit mass of workers is described by a random vector \(X\in\R^n\), where \(X_i\) is a worker's skill in sector \(i\). A worker employed in sector \(i\) produces \(\alpha_i+\lambda_iX_i\), where \(\lambda_i\geq0\) is the price of skill in that sector and \(\alpha_i\in\R\) is a component of output that does not depend on skill. A worker who is not employed produces zero. If every worker joins the sector in which he produces the most, or none if he would produce a negative amount in every sector, aggregate output is \(M_X(\alpha,\lambda)\). Thus, \(X\succeq_{\mathsf{DTP}}Y\) if and only if aggregate output is weakly higher when skills are distributed as \(X\) than when they are distributed as \(Y\), for every \(\alpha\) and \(\lambda\).

  The order has an equivalent statement in terms of quantities. An \emph{assignment} is a measurable function \(q\colon\R^n\to\Delta\), where \(q_i(x)\) is the fraction of the workers with skills \(x\) who are employed in sector \(i\). Under \(q\), sector \(i\) employs \(N_i(q;X)\coloneqq\E q_i(X)\) workers, whose total skill is \(L_i(q;X)\coloneqq\E[X_iq_i(X)]\). Write \(N(q;X)\) and \(L(q;X)\) for the corresponding vectors.

  \begin{proposition}
  \label{prop:roy-frontier}
  For random vectors \(X,Y\in\R^n\), the following are equivalent:
  \begin{enumerate}[nosep,noitemsep,label=(\roman*)]
  \item\label{cond:roy-frontier-i} \(X\succeq_{\mathsf{DTP}}Y\).
  \item\label{cond:roy-frontier-ii} For every assignment \(\widetilde q\), there is an assignment \(q\) such that \(N(q;X)=N(\widetilde q;Y)\) and \(L(q;X)\geq L(\widetilde q;Y)\).
  \item\label{cond:roy-frontier-iii} For every \(F\colon\R^n\times\R^n\to\R\) that is nondecreasing in its last \(n\) arguments, \[\sup_qF\left(N(q;X),L(q;X)\right)\geq\sup_{\widetilde q}F\left(N(\widetilde q;Y),L(\widetilde q;Y)\right).\]
  \end{enumerate}
  \end{proposition}

  \conditionref{cond:roy-frontier-ii} says that the population with skills \(X\) can reproduce every vector of sector sizes attainable under \(Y\), while assigning weakly more total skill to every sector. In \conditionref{cond:roy-frontier-iii}, the function \(F\) may describe any aggregate production technology that is weakly increasing in the total skill assigned to each sector. Suppose instead that output depends only on the sectors' total skills, so that \(F\) does not depend on \(N\). The set of skill vectors \(L\) with \(L\leq L(q;X)\) for some assignment \(q\) is closed and convex, with support function \(\lambda\mapsto M_X(0,\lambda)\) on \(\R_+^n\). The comparison in \conditionref{cond:roy-frontier-iii} for every such \(F\) is, therefore, equivalent to \(M_X(0,\lambda)\geq M_Y(0,\lambda)\) for every \(\lambda\in\R_+^n\), and the remaining tests in \Cref{def:order} are those in which employment matters separately from skill.

  \paragraph{Comparative advantage.} Fix the distribution of skill in each sector. By \Cref{prop:extremal-couplings}, aggregate output is lowest, for every \(\alpha\) and \(\lambda\), when skills are comonotone, so that the workers are ranked identically in every sector. With two sectors, \Cref{prop:extremal-couplings} shows that it is highest when skills are countermonotone, so that the workers who are most skilled in one sector are the least skilled in the other. More generally, by \Cref{prop:fixed-marginal-characterizations}, with two sectors \(X\succeq_{\mathsf{DTP}}Y\) if and only if \(\E\min\{a(X_1-r)_+,b(X_2-s)_+\}\leq\E\min\{a(Y_1-r)_+,b(Y_2-s)_+\}\) for every \(r,s\in\R\) and \(a,b\geq0\): a worker whose skill exceeds the threshold in both sectors can use only one of his skills.

  \paragraph{Lognormal skills.} Let \(S\) and \(S'\) be positive random vectors in \(\R^n\) with \(\log S\sim N\left(-\tfrac12\operatorname{diag}\Sigma,\Sigma\right)\) and \(\log S'\sim N\left(-\tfrac12\operatorname{diag}\Lambda,\Lambda\right)\), so that average skill in every sector is one.\footnote{This normalization is WLOG when the two populations have the same average skill in each sector--simply absorb these common sectoral means into \(\lambda_i\).} Applying \Cref{prop:lognormal-vectors} to the two skill distributions produces:

  \begin{corollary}\label{cor:lognormal-skills}
  Let \(\Omega\coloneqq\Sigma-\Lambda\). Aggregate output is weakly higher under \(S\) than under \(S'\) for every \(\alpha\in\R^n\) and \(\lambda\in\R_+^n\) if and only if \(\Omega_{ii}\geq0\) for every \(i\) and \(\Omega_{ij}\leq\sqrt{\Omega_{ii}\Omega_{jj}}\) for every \(i\neq j\).
  \end{corollary}

  Holding average skills fixed, greater dispersion of log skill in each sector and smaller covariances of log skills across sectors thus raise aggregate output for every \(\alpha\) and \(\lambda\).

  \section{Comparison with other orders}
  \label{sec:comparisons}

  Every function used to define the dividing-the-pie order is nondecreasing and convex. Consequently, dominance in the increasing convex order implies dominance in the dividing-the-pie order. Each defining function is also submodular, and so when two vectors have the same marginals, being dominated in the supermodular or concordance order implies dominance in dividing-the-pie. Finally,
  \[ \max\{0,\alpha_i+\lambda_ix_i\colon i=1,\ldots,n\}=\int_0^\infty\1_{\{\alpha_i+\lambda_ix_i>t\text{ for some }i\}}dt, \]
  and, when every \(\lambda_i\) is strictly positive, each integrand is the indicator function of the complement of a lower-orthant. Accordingly, lower-orthant dominance implies the dividing-the-pie comparison. In this section, we establish these implications formally, relegating to \Cref{app:compare} the proofs as well as the examples that reveal none of them is necessary in general when \(n\geq2\).

  \subsection{Monotone and convex orders}
  \label{subsec:convex-orders}

  For random vectors \(X,Y\in\R^n\), write \(X\geq_{\mathrm{st}}Y\), \(X\geq_{\mathrm{icx}}Y\), and \(X\geq_{\mathrm{cx}}Y\) if \(\E f(X)\geq\E f(Y)\) for every nondecreasing, every nondecreasing convex, and every convex function \(f\colon\R^n\to\R\), respectively, for which both expectations exist \citep{shakedshanthikumar2007}. For \(n=1\), the last two orders are those of \Cref{def:convex-orders}.

  \begin{proposition}
  \label{prop:stronger-orders}
  \begin{enumerate}[nosep,noitemsep,label=(\roman*)]
  \item\label{cond:stronger-orders-i} If \(X\geq_{\mathrm{icx}}Y\), then \(X\succeq_{\mathsf{DTP}}Y\).
  \item\label{cond:stronger-orders-ii} If \(F_X\leq F_Y\), then \(X\succeq_{\mathsf{DTP}}Y\).
  \item\label{cond:stronger-orders-iii} If \(X\succeq_{\mathsf{DTP}}Y\), then \((X_i)_{i\in J}\succeq_{\mathsf{DTP}}(Y_i)_{i\in J}\) for every nonempty \(J\subseteq\{1,\ldots,n\}\). In particular, \(X_i\geq_{\mathrm{icx}}Y_i\) for every \(i\).
  \item\label{cond:stronger-orders-iv} Suppose the coordinates of \(X\) are independent and the coordinates of \(Y\) are independent. Then \(X\succeq_{\mathsf{DTP}}Y\) if and only if \(X_i\geq_{\mathrm{icx}}Y_i\) for every \(i\).
  \end{enumerate}
  \end{proposition}

  \(F_X\leq F_Y\) is the lower orthant order \citep{shakedshanthikumar2007}, which \(X\geq_{\mathrm{st}}Y\) implies. \Cref{prop:stronger-orders} is summarized by
  \[\boxed{\begin{array}{ccccc}
  X\geq_{\mathrm{st}}Y & \Longrightarrow & X\geq_{\mathrm{icx}}Y & \Longleftarrow & X\geq_{\mathrm{cx}}Y\\[2pt]
  \Big\Downarrow & & \Big\Downarrow & & \\[2pt]
  F_X\leq F_Y & \Longrightarrow & X\succeq_{\mathsf{DTP}}Y & \Longrightarrow & X_i\geq_{\mathrm{icx}}Y_i\ \text{for every }i.
  \end{array}}
  \]
  Our examples in the appendix reveal that, for \(n\geq2\), no implication into \(X\succeq_{\mathsf{DTP}}Y\) can be reversed.\footnote{By \conditionref{cond:stronger-orders-iv}, the order reduces to a comparison of the marginals when the coordinates are independent. In general, it weighs the dispersion of the marginals against the dependence between the coordinates, as in \Cref{prop:gaussian-vectors}.} By the equivalence between \conditionref{cond:max-icx-i} and \conditionref{cond:max-icx-iii} in \Cref{prop:max-icx}, \(\succeq_{\mathsf{DTP}}\) is the lower orthant order integrated along rays
  and is preserved by nondecreasing affine transformations and, by \Cref{prop:aggregation}, by truncations from below, but not by every nondecreasing transformation. \Cref{prop:lower-orthant-closure} reveals that lower-orthant dominance is the strengthening of the dividing-the-pie order obtained by requiring the comparison to survive every bounded nondecreasing transformation of the coordinates.

  \begin{proposition}
  \label{prop:lower-orthant-closure}
  For random vectors \(X,Y\in\R^n\), \(F_X\leq F_Y\) if and only if
  \[ \left(g_1(X_1),\ldots,g_n(X_n)\right)\succeq_{\mathsf{DTP}}\left(g_1(Y_1),\ldots,g_n(Y_n)\right) \]
  for all bounded nondecreasing functions \(g_1,\ldots,g_n\colon\R\to\R\).
  \end{proposition}

  Consequently, every order that implies \(\succeq_{\mathsf{DTP}}\) and is preserved by nondecreasing transformations of the coordinates implies the lower orthant order. First-order stochastic dominance (\(X\geq_{\mathrm{st}}Y\)) and the orders of interdependence in \secref{subsec:interdependence} are of this kind. Furthermore, for a random vector \(\xi\in\R_+^n\), its \emph{max-zonoid} is \(K_\xi\coloneqq \left\{\left(\E[\xi_iq_i(\xi)]\right)_{i=1}^n\colon q\colon\R_+^n\to\Delta\text{ is measurable}\right\}\). Each point in \(K_\xi\) represents the expected outputs obtained by allocating at most one unit of resource after observing the returns \(\xi\). %\footnote{This set is compact, convex, and downward-closed.} 
  For \(\lambda\in\R_+^n\), assigning the resource to an activity with the largest weighted return \(\lambda_i\xi_i\) yields its support function \citep{molchanov2008}: \(h_{K_\xi}(\lambda) \coloneqq\max_{z\in K_\xi}\lambda\cdot z =\E\max_i\lambda_i\xi_i\).
  \begin{proposition}
  \label{prop:max-zonoid}
  For random vectors \(X,Y\in\R^n\), \(X\succeq_{\mathsf{DTP}}Y\) if and only if
  \[ \E\max_i\lambda_i(X_i-r_i)_+\geq\E\max_i\lambda_i(Y_i-r_i)_+ \qquad\text{for every }r\in\R^n\text{ and }\lambda\in\R_+^n. \]
  Moreover, if \(X\succeq_{\mathsf{DTP}}Y\) and \(Y\succeq_{\mathsf{DTP}}X\), then \(X\) and \(Y\) have the same distribution.
  \end{proposition}

  Accordingly, \(X\succeq_{\mathsf{DTP}}Y\) if and only if, for every threshold vector \(r\), the max-zonoid of the excesses \(((X_i-r_i)_+)_i\) contains that of \(((Y_i-r_i)_+)_i\), and \(\succeq_{\mathsf{DTP}}\) is a partial order on the distributions on \(\R^n\).\footnote{\citet{falk2017} show that expected maxima of this kind determine the distribution of a nonnegative random vector.} For simple max-stable distributions,\footnote{A random vector \(V\in\R^n\) has a \emph{max-stable distribution} if, for every integer \(m\geq1\), the coordinatewise maximum of \(m\) independent copies of \(V\) has the same distribution as \((c_{mi}V_i+d_{mi})_{i=1}^n\) for some \(c_m\in\R_{++}^n\) and \(d_m\in\R^n\). The distribution is \emph{simple} if \(\Prb(V_i\leq t)=\exp(-1/t)\) for every \(i\) and \(t>0\). Every simple max-stable \(V\) has a nonnegative random vector \(Z\), called a \emph{generator}, with \(\E Z_i=1\) for every \(i\), such that \(F_V(t)\coloneqq\Prb(V\leq t) =\exp \left[-\E\max_i\frac{Z_i}{t_i}\right]\) \((t\in\R_{++}^n)\), see \citet[Section~2.1]{corradinistrokorb2024}.} \mbox{\citet[Theorem~4.1]{corradinistrokorb2024}} show that inclusion of max-zonoids is equivalent to the lower orthant order and to the comparison of \(\E\max_ia_iZ_i\) between generators \(Z\) for every \(a\in\R_{++}^n\). %\Cref{prop:max-zonoid} imposes this last comparison on the excesses above every threshold.

  \paragraph{The linear convex order.} Say that \(X\) dominates \(Y\) in the \emph{linear convex order}, \(X\geq_{\mathrm{lcx}}Y\), if \(c\cdot X\geq_{\mathrm{cx}}c\cdot Y\) for every \(c\in\R^n\). The convex order implies it, and for \(n=1\) the two coincide.

  \begin{proposition}
  \label{prop:lcx}
  For every \(n\geq2\), neither of \(X\geq_{\mathrm{lcx}}Y\) and \(X\succeq_{\mathsf{DTP}}Y\) implies the other, even when \(\E X=\E Y\).
  \end{proposition}
  \begin{proof}
  See \Cref{ex:lcx-not-dtp} and \Cref{ex:dtp-not-lcx}.
  \end{proof}

  \Cref{ex:dtp-not-lcx} also reveals that the implication from the increasing convex order in \Cref{prop:stronger-orders} cannot be reversed. Convex comparisons of sums and \(\succeq_{\mathsf{DTP}}\) treat dependence in opposite ways. With the marginals fixed, comonotone coordinates maximize every sum \(c\cdot X\) with \(c\geq0\) in the convex order \citep{meilijsonnadas1979,dhaeneetal2002,kaasetal2002},\footnote{These results are stated for the sum \(\sum_iX_i\). Apply them to the vector \((c_iX_i)_i\), whose comonotone coupling is \((c_iQ_i(U))_i\).} and, by \Cref{prop:extremal-couplings}, they minimize \(M_X(\alpha,\lambda)\) for every \(\alpha\) and \(\lambda\).

  Notably, within the family of Gaussian distributions, there is a relation between the linear convex order and the dividing-the-pie one. To wit, let \(X\) and \(Y\) be Gaussian with \(\E X=\E Y\), and let \(\Omega\coloneqq\Sigma^X-\Sigma^Y\). Each of \(X\geq_{\mathrm{cx}}Y\) and \(X\geq_{\mathrm{lcx}}Y\) holds if and only if \(\Omega\) is positive semidefinite, which implies \(\Omega_{ii}\geq0\) and \(\Omega_{ij}\leq\sqrt{\Omega_{ii}\Omega_{jj}}\). By \Cref{prop:gaussian-vectors}, the linear convex order consequently implies \(\succeq_{\mathsf{DTP}}\) within the Gaussian family. Moreover, for Gaussian vectors, the multivariate convex order and the linear convex order coincide.

  For vectors with \(\E X=\E Y\), we summarize the relations among the convex order, the linear convex order, and \(\succeq_{\mathsf{DTP}}\):
  \[\boxed{\begin{array}{ccc}
  X\geq_{\mathrm{cx}}Y & \Longrightarrow & X\geq_{\mathrm{lcx}}Y\\[2pt]
  \Big\Downarrow & & \Big\Downarrow\\[2pt]
  X\succeq_{\mathsf{DTP}}Y & \Longrightarrow & \lambda_iX_i-\lambda_jX_j\geq_{\mathrm{cx}}\lambda_iY_i-\lambda_jY_j,
  \end{array}}\]
  where the comparison at the bottom right is required for all \(i\neq j\) and \(\lambda_i,\lambda_j\geq0\), and the bottom implication is \Cref{lem:contrasts}.

  \paragraph{Special cases.} By \Cref{prop:stronger-orders} and \Cref{prop:gaussian-vectors}:
  \[
  \begin{array}{ll}
  n=1\colon & X\succeq_{\mathsf{DTP}}Y\iff X\geq_{\mathrm{icx}}Y;\\[3pt]
  \text{independent coordinates}\colon & X\succeq_{\mathsf{DTP}}Y\iff X_i\geq_{\mathrm{icx}}Y_i\text{ for every }i;\\[3pt]
  \text{Gaussian, }\E X=\E Y\colon & X\succeq_{\mathsf{DTP}}Y\iff \Omega_{ii}\geq0\text{ and }\Omega_{ij}\leq\sqrt{\Omega_{ii}\Omega_{jj}}\ \ (i\neq j).
  \end{array}
  \]

  \subsection{Orders of interdependence}
  \label{subsec:interdependence}

  Throughout this subsection, \(X\) and \(Y\) are random vectors in \(\R^n\) with the same marginals. Say that \(Y\) dominates \(X\) in the \emph{supermodular order}, \(Y\geq_{\mathrm{sm}}X\), if \(\E w(Y)\geq\E w(X)\) for every supermodular \(w\colon\R^n\to\R\) for which both expectations exist, and in the \emph{concordance order} of \citet{joe1990}, \(Y\geq_{\mathrm{c}}X\), if \(\Prb(Y\leq z)\geq\Prb(X\leq z)\) and \(\Prb(Y>z)\geq\Prb(X>z)\) for every \(z\in\R^n\).

  \begin{proposition}
  \label{prop:interdependence}
  Suppose \(X\) and \(Y\) have the same marginals.
  \begin{enumerate}[nosep,noitemsep,label=(\roman*)]
  \item\label{cond:interdependence-i} If \(Y\) dominates \(X\) in the supermodular order or in the concordance order, then \(X\succeq_{\mathsf{DTP}}Y\).
  \item\label{cond:interdependence-ii} For \(r\in\R^n\) and \(\lambda\in\R_+^n\), let \(\xi_i\coloneqq\lambda_i(X_i-r_i)_+\) and \(\eta_i\coloneqq\lambda_i(Y_i-r_i)_+\). Then \(X\succeq_{\mathsf{DTP}}Y\) if and only if, for every such \(r\) and \(\lambda\), \(\E\left[\sum_i\xi_i-\max_i\xi_i\right]\leq\E\left[\sum_i\eta_i-\max_i\eta_i\right]\).
  \item\label{cond:interdependence-iii} If \(n=2\) and \(X\succeq_{\mathsf{DTP}}Y\), then \(\E\left[(X_1-r)_+(X_2-s)_+\right]\leq\E\left[(Y_1-r)_+(Y_2-s)_+\right]\) for every \(r,s\in\R\). If, in addition, \(X\) and \(Y\) are square integrable, then \(\operatorname{Cov}(X_1,X_2)\leq\operatorname{Cov}(Y_1,Y_2)\).
  \end{enumerate}
  \end{proposition}

  Indicator functions of lower orthants and of upper orthants are supermodular, so \(Y\geq_{\mathrm{sm}}X\) implies \(Y\geq_{\mathrm{c}}X\), and \conditionref{cond:interdependence-i} and \conditionref{cond:interdependence-iii} are
  \[
  \boxed{\begin{aligned}
  Y\geq_{\mathrm{sm}}X&\implies Y\geq_{\mathrm{c}}X\implies F_Y\geq F_X\implies X\succeq_{\mathsf{DTP}}Y\\
  &\implies\E\left[(X_1-r)_+(X_2-s)_+\right]\leq\E\left[(Y_1-r)_+(Y_2-s)_+\right]\text{ for all }r,s,
  \end{aligned}}
  \]
  where the last implication is for \(n=2\). In the setting of \citet{meyerstrulovici2012}:
  \[
  \begin{aligned}
  \text{greater weak association}&\implies\text{supermodular}\implies\text{convex-modular}\\
  &\implies\text{dispersion}\implies\text{concordance},
  \end{aligned}
  \]
  and for \(n=2\) all of them coincide with \(F_Y\geq F_X\).\footnote{\citet{puccetti2015} review classical bounds on dependence with fixed marginals.} \(F_Y\geq F_X\implies X\succeq_{\mathsf{DTP}}Y\) cannot be reversed, even for \(n=2\) (\Cref{ex:not-lower-orthant}), and for \(n\geq3\) neither can \(Y\geq_{\mathrm{c}}X\implies F_Y\geq F_X\) (\Cref{ex:three-coordinates}).

  \paragraph{Similarity.} \citet{basakdebkuvalekar2026} study how similarity of information affects collective action, and \citet{basakdebkuvalekar2026games} order exchangeable distributions of agents' types, with a common marginal on a finite set, by their similarity. \(Y\) dominates \(X\) in their CAD order, \(Y\geq_{\mathrm{CAD}}X\), if, conditional on one agent's type \(s\), each other agent's type is more likely under \(Y\) than under \(X\) to equal \(s\), and less likely to equal every other value. For an ordered set of types, in their weaker contour order, \(Y\geq_{\mathrm{cCAD}}X\) if, conditional on one agent's type \(s\), each other agent's type is more likely under \(Y\) than under \(X\) to be at least \(\hat s\), for every \(\hat s\leq s\), and to be at most \(\hat s\), for every \(\hat s\geq s\). With two agents, summing the latter inequalities over \(s\leq a\) produces \(F_Y(a,b)\geq F_X(a,b)\) for \(b\geq a\), and exchangeability produces it for \(b<a\). For two agents, therefore,
  \[ Y\geq_{\mathrm{CAD}}X\implies Y\geq_{\mathrm{cCAD}}X\implies F_Y\geq F_X\implies X\succeq_{\mathsf{DTP}}Y, \]
  so greater similarity lowers a vector in \(\succeq_{\mathsf{DTP}}\). The last implication cannot be reversed, even among exchangeable vectors (the vectors in \Cref{ex:not-lower-orthant} are exchangeable). With three or more agents, these orders restrict only the joint distribution of each pair of types, whereas \(\succeq_{\mathsf{DTP}}\) depends on the joint distribution of all of them--the three vectors in \Cref{ex:three-coordinates} have the same bivariate distributions.

  \paragraph{Gaussian vectors.} Let \(X\) and \(Y\) be Gaussian with the same marginals, and let \(\Omega\coloneqq\Sigma^X-\Sigma^Y\), so that \(\Omega_{ii}=0\) for every \(i\). By \Cref{prop:gaussian-vectors}, \(X\succeq_{\mathsf{DTP}}Y\) if and only if \(\Omega_{ij}\leq0\) for every \(i\neq j\), which, by Slepian's inequality \citep{slepian1962} and \Cref{prop:stronger-orders}, holds if and only if \(F_X\leq F_Y\). Within the Gaussian family, therefore, the gap between \(\succeq_{\mathsf{DTP}}\) and the lower orthant order exhibited by \Cref{ex:not-lower-orthant} disappears.

  \subsection{Comparisons of experiments}
  \label{subsec:experiment-orders}

  Let \(P\) and \(Q\) be experiments on \(\Theta=\{0\}\cup\{(i,d)\colon i=1,\ldots,n,\ d\in D_i\}\), as in \secref{sec:statistical}, and suppose \(P_0\) and \(Q_0\) have full support, with score vectors \(X\) and \(Y\). The experiment \(P\) is \emph{Blackwell more informative} than \(Q\), \(P\geq_{\mathrm{B}}Q\), if there is a stochastic matrix \(\kappa\) such that \(q_\theta(t)=\sum_sp_\theta(s)\kappa(t\mid s)\) for every \(\theta\) and \(t\) \citep{blackwell1953}. Write \(P\geq_{\mathrm{lcx}}Q\) if \(X\geq_{\mathrm{lcx}}Y\).\footnote{Equivalently, \(P\) is weakly more valuable than \(Q\) in every decision problem on \(\Theta\) with two actions. \citet{chen2026} compares experiments through this order.}

  \begin{proposition}
  \label{prop:experiment-orders}
  \begin{enumerate}[nosep,noitemsep,label=(\roman*)]
  \item\label{cond:experiment-orders-i} If \(P \geq_{\mathrm{B}} Q\), then \(P\geq_{\mathrm{lcx}}Q\) and \(P\succeq_\Phi Q\).
  \item\label{cond:experiment-orders-ii} Suppose \(n=1\). Then \(P\succeq_\Phi Q\) if and only if \(\lambda\cdot X\geq_{\mathrm{cx}}\lambda\cdot Y\) for every \(\lambda\in\R_+^{D_1}\).\footnote{That is, if and only if, for every probability vector \(\sigma\) on \(D_1\), the experiment \((P_0,\sum_d\sigma_dP_{1d}) \geq_{\mathrm{B}} (Q_0,\sum_d\sigma_dQ_{1d})\).} Consequently, \(P\geq_{\mathrm{lcx}}Q\) implies \(P\succeq_\Phi Q\), and the converse fails whenever \(D_1\) has at least two elements.
  \item\label{cond:experiment-orders-iii} Suppose \(n\geq2\). Then neither of \(P\geq_{\mathrm{lcx}}Q\) and \(P\succeq_\Phi Q\) implies the other.
  \end{enumerate}
  \end{proposition}
  In summary, with one agent,
  \[ P\geq_{\mathrm{B}}Q\implies P\geq_{\mathrm{lcx}}Q\implies P\succeq_\Phi Q, \]
  where the three comparisons coincide if the agent has a single deviation, and the second implication cannot be reversed otherwise. With two or more agents,
  \[P\succeq_\Phi Q \quad \Longleftarrow \quad P\geq_{\mathrm{B}}Q \quad \implies \quad P\geq_{\mathrm{lcx}}Q.
  \]

  \subsection{Convex functions and extreme points}
  \label{sec:extreme-functions}

  The linear convex order and the dividing-the-pie order compare the values of different decisions. In the first, a decision maker combines the coordinates into one index and chooses whether to act. In the second, she chooses which agent receives a common resource. Both comparisons test extreme convex functions, and the functions they select explain the distinction between the orders.

  \paragraph{The linear convex order.}
  For random vectors \(X,Y\in\R^n\) with \(\E X=\E Y\), dominance in the linear convex order is equivalent to \(\E(b\cdot X-t)_+\geq\E(b\cdot Y-t)_+\) for every \(b\in\R^n\) and \(t \in \R\), which arises due to the structure of the extreme points of single-dimensional convex functions.\footnote{See \citet[\S1.2]{chen2026}.} To wit, let \(\mathcal G\) be the convex set of increasing, convex, \(1\)-Lipschitz functions \(g\colon[0,1]\to\R\) with \(g(0)=0\). Every member has a unique representation \(g(s)=\int_{[0,1]}(s-t)_+ \mu(dt)\) for a probability measure \(\mu\) on \([0,1]\). Hence, the extreme points of \(\mathcal G\) are exactly the ``hinges'' \((s-t)_+\).

  \paragraph{A shared pie.} In contrast, the dividing-the-pie order compares expectations of the functions \(f_{\alpha,\lambda}(x)
  \coloneqq\max\{0,\alpha_i+\lambda_i x_i\colon i=1,\ldots,n\}\) (\(\alpha\in\R^n\), \(\lambda\in\R_+^n\)). The payoff from selecting agent \(i\) depends on coordinate \(i\) alone, and the decision maker can select only one agent. The extreme allocations \(0,e_1,\ldots,e_n\) of \(\Delta=\{q\geq0\colon\sum_iq_i\leq1\}\) then yield \(f_{\alpha,\lambda}(x)
  =\max_{q\in\Delta}\sum_iq_i(\alpha_i+\lambda_i x_i)\), which is itself extreme among convex functions.\footnote{That is, if \(f_{\alpha,\lambda}=g+h\) with \(g\) and \(h\) convex, then \(g=cf_{\alpha,\lambda}+\ell\) for some \(c\in[0,1]\) and an affine function \(\ell\). This follows from the indecomposability of simplices \citep[Corollary~3.2.17]{schneider2014}.}

  A hinge has two affine pieces, whose gradients are the endpoints of a line segment. The gradients of \(f_{\alpha,\lambda}\), when all slopes are positive, are the vertices of the simplex \(\operatorname{co}\{0,\lambda_1e_1,\ldots,\lambda_ne_n\}\). If \(r_i=-\alpha_i/\lambda_i\), then \(f_{\alpha,\lambda}(x)\) is the support function of this simplex evaluated at \(x-r\). The linear convex order selects segments in every direction, whereas the DTP order selects simplices whose nonzero vertices lie on the positive coordinate axes.

  \paragraph{Max-zonoids and the order.}
  For \(r\in\R^n\), write \(\mathcal K_X(r)\) for the max-zonoid of the excesses \(((X_i-r_i)_+)_i\). As noted after \Cref{prop:max-zonoid}, \(X\succeq_{\mathsf{DTP}}Y\) if and only if \(\mathcal K_X(r)\supseteq\mathcal K_Y(r)\) for every \(r\in\R^n\). \Cref{fig:max-zonoid-containment} depicts \(\mathcal K_X(0)\) and \(\mathcal K_Y(0)\) when the three coordinates of \(X\) are independent and each equals \(\pm\tfrac12\) with equal probabilities, while \(Y=(Z,Z,Z)\) for a fair \(Z\in\{-\tfrac12,\tfrac12\}\). Independence affords more opportunities to assign the resource to an activity with a positive return, producing the larger set \(\mathcal K_X(0)\). Because \(Y\) is the comonotone coupling of these marginals, \conditionref{cond:extremal-couplings-ii} of \Cref{prop:extremal-couplings} yields \(X\succeq_{\mathsf{DTP}}Y\).

  \begin{figure}[htbp]
  \small
  \centering
  \begingroup
  \definecolor{pieblue}{HTML}{27658D}
  \definecolor{pieorange}{HTML}{C06B24}
  \definecolor{pieframe}{HTML}{CFD3D7}
  \definecolor{pieaxis}{HTML}{555555}
  \begin{tikzpicture}[x=3.85cm,y=3.85cm,font=\small,
    line cap=round,line join=round]
  \begin{scope}
  \draw[draw=pieframe,line width=.35pt] (0.0000000,0.0000000) -- (0.5800000,-0.5000000);
  \draw[draw=pieframe,line width=.35pt] (0.0000000,0.0000000) -- (1.0000000,0.2900000);
  \draw[draw=pieframe,line width=.35pt] (0.0000000,0.0000000) -- (0.0000000,1.0011493);
  \draw[draw=pieframe,line width=.35pt] (0.0000000,1.0011493) -- (0.5800000,0.5011493);
  \draw[draw=pieframe,line width=.35pt] (0.0000000,1.0011493) -- (1.0000000,1.2911493);
  \draw[draw=pieframe,line width=.35pt] (1.0000000,0.2900000) -- (1.5800000,-0.2100000);
  \draw[draw=pieframe,line width=.35pt] (1.0000000,0.2900000) -- (1.0000000,1.2911493);
  \draw[draw=pieframe,line width=.35pt] (1.0000000,1.2911493) -- (1.5800000,0.7911493);
  \draw[draw=pieframe,line width=.35pt] (0.5800000,-0.5000000) -- (1.5800000,-0.2100000);
  \draw[draw=pieframe,line width=.35pt] (0.5800000,-0.5000000) -- (0.5800000,0.5011493);
  \draw[draw=pieframe,line width=.35pt] (0.5800000,0.5011493) -- (1.5800000,0.7911493);
  \draw[draw=pieframe,line width=.35pt] (1.5800000,-0.2100000) -- (1.5800000,0.7911493);
  \fill[fill=pieblue!20!white] (0.8300000,0.0730747) -- (0.5800000,0.0005747) -- (0.5800000,-0.5000000) -- (1.0800000,-0.3550000) -- (1.0800000,-0.1047127) -- cycle;
  \fill[fill=pieblue!11!white] (0.2900000,0.7511493) -- (0.0000000,1.0011493) -- (0.0000000,0.0000000) -- (0.5800000,-0.5000000) -- (0.5800000,0.0005747) -- cycle;
  \fill[fill=pieblue!8!white] (0.6450000,1.0211493) -- (0.5000000,1.1461493) -- (0.0000000,1.0011493) -- (0.2900000,0.7511493) -- (0.5400000,0.8236493) -- cycle;
  \fill[fill=pieblue!23!white] (1.0800000,-0.3550000) -- (1.2900000,0.0400000) -- (1.2900000,0.2902873) -- (1.0800000,-0.1047127) -- cycle;
  \fill[fill=pieblue!17!white] (0.5400000,0.8236493) -- (0.2900000,0.7511493) -- (0.5800000,0.0005747) -- (0.8300000,0.0730747) -- cycle;
  \fill[fill=pieblue!10!white] (1.0000000,0.7905747) -- (0.5000000,1.1461493) -- (0.6450000,1.0211493) -- (1.1450000,0.6655747) -- cycle;
  \fill[fill=pieblue!16!white] (1.2900000,0.2902873) -- (1.1450000,0.6655747) -- (0.6450000,1.0211493) -- (0.5400000,0.8236493) -- (0.8300000,0.0730747) -- (1.0800000,-0.1047127) -- cycle;
  \draw[draw=pieblue!49!black,line width=.42pt,dash pattern=on 2.4pt off 2.1pt] (1.0000000,0.2900000) -- (1.0000000,0.7905747);
  \draw[draw=pieblue!49!black,line width=.42pt,dash pattern=on 2.4pt off 2.1pt] (0.0000000,0.0000000) -- (1.0000000,0.2900000);
  \draw[draw=pieblue!49!black,line width=.42pt,dash pattern=on 2.4pt off 2.1pt] (1.0000000,0.2900000) -- (1.2900000,0.0400000);
  \draw[draw=pieblue!55!black,line width=.48pt] (0.5800000,-0.5000000) -- (0.5800000,0.0005747);
  \draw[draw=pieblue!55!black,line width=.48pt] (1.0800000,-0.3550000) -- (1.0800000,-0.1047127);
  \draw[draw=pieblue!55!black,line width=.48pt] (0.5800000,0.0005747) -- (0.8300000,0.0730747);
  \draw[draw=pieblue!55!black,line width=.48pt] (0.8300000,0.0730747) -- (1.0800000,-0.1047127);
  \draw[draw=pieblue!55!black,line width=.48pt] (0.0000000,1.0011493) -- (0.2900000,0.7511493);
  \draw[draw=pieblue!55!black,line width=.48pt] (0.2900000,0.7511493) -- (0.5800000,0.0005747);
  \draw[draw=pieblue!55!black,line width=.48pt] (0.2900000,0.7511493) -- (0.5400000,0.8236493);
  \draw[draw=pieblue!55!black,line width=.48pt] (0.5000000,1.1461493) -- (0.6450000,1.0211493);
  \draw[draw=pieblue!55!black,line width=.48pt] (0.6450000,1.0211493) -- (0.5400000,0.8236493);
  \draw[draw=pieblue!55!black,line width=.48pt] (1.2900000,0.2902873) -- (1.0800000,-0.1047127);
  \draw[draw=pieblue!55!black,line width=.48pt] (0.5400000,0.8236493) -- (0.8300000,0.0730747);
  \draw[draw=pieblue!55!black,line width=.48pt] (0.6450000,1.0211493) -- (1.1450000,0.6655747);
  \draw[draw=pieblue!78!black,line width=.83pt] (0.0000000,0.0000000) -- (0.0000000,1.0011493);
  \draw[draw=pieblue!78!black,line width=.83pt] (0.0000000,1.0011493) -- (0.5000000,1.1461493);
  \draw[draw=pieblue!78!black,line width=.83pt] (0.5000000,1.1461493) -- (1.0000000,0.7905747);
  \draw[draw=pieblue!78!black,line width=.83pt] (0.5800000,-0.5000000) -- (1.0800000,-0.3550000);
  \draw[draw=pieblue!78!black,line width=.83pt] (0.0000000,0.0000000) -- (0.5800000,-0.5000000);
  \draw[draw=pieblue!78!black,line width=.83pt] (1.2900000,0.0400000) -- (1.2900000,0.2902873);
  \draw[draw=pieblue!78!black,line width=.83pt] (1.0000000,0.7905747) -- (1.1450000,0.6655747);
  \draw[draw=pieblue!78!black,line width=.83pt] (1.1450000,0.6655747) -- (1.2900000,0.2902873);
  \draw[draw=pieblue!78!black,line width=.83pt] (1.2900000,0.0400000) -- (1.0800000,-0.3550000);

  \draw[pieaxis,line width=.45pt,->,>=latex] (.58,-.5)--(.7076,-.61) node[below right,inner sep=2pt] {$z_1$};
  \draw[pieaxis,line width=.4pt,dash pattern=on 2.4pt off 2.1pt] (0,0)--(1.265,.36685);
  \draw[pieaxis,line width=.45pt,->,>=latex] (1.265,.36685)--(1.45,.4205) node[right,inner sep=2pt] {$z_2$};
  \draw[pieaxis,line width=.45pt,->,>=latex] (0,1.0011493)--(0,1.18) node[above,inner sep=2pt] {$z_3$};
  \draw[pieaxis,line width=.45pt] (.564,-.51856)--(.596,-.48144);
  \draw[pieaxis,line width=.45pt] (.99565,.305)--(1.00435,.275);
  \draw[pieaxis,line width=.45pt] (-.025,1.0011493)--(.025,1.0011493);
  \node[anchor=north east,font=\small] at (-.025,-.027) {$0$};
  \node[anchor=north east,font=\small] at (.555,-.515) {$\frac14$};
  \draw[pieaxis!65,line width=.35pt] (1.012,.278)--(1.31,.19);
  \node[anchor=west,font=\small,inner sep=2pt] at (1.31,.19) {$\frac14$};
  \node[anchor=east,font=\small] at (-.04,1.0011493) {$\frac14$};
  \node[font=\small] at (.73,-.9) {$(a)\quad\mathcal K_X(0)$};
  \end{scope}
  \begin{scope}[shift={(1.96,0)}]
  \draw[draw=pieframe,line width=.35pt] (0.0000000,0.0000000) -- (0.5800000,-0.5000000);
  \draw[draw=pieframe,line width=.35pt] (0.0000000,0.0000000) -- (1.0000000,0.2900000);
  \draw[draw=pieframe,line width=.35pt] (0.0000000,0.0000000) -- (0.0000000,1.0011493);
  \draw[draw=pieframe,line width=.35pt] (0.0000000,1.0011493) -- (0.5800000,0.5011493);
  \draw[draw=pieframe,line width=.35pt] (0.0000000,1.0011493) -- (1.0000000,1.2911493);
  \draw[draw=pieframe,line width=.35pt] (1.0000000,0.2900000) -- (1.5800000,-0.2100000);
  \draw[draw=pieframe,line width=.35pt] (1.0000000,0.2900000) -- (1.0000000,1.2911493);
  \draw[draw=pieframe,line width=.35pt] (1.0000000,1.2911493) -- (1.5800000,0.7911493);
  \draw[draw=pieframe,line width=.35pt] (0.5800000,-0.5000000) -- (1.5800000,-0.2100000);
  \draw[draw=pieframe,line width=.35pt] (0.5800000,-0.5000000) -- (0.5800000,0.5011493);
  \draw[draw=pieframe,line width=.35pt] (0.5800000,0.5011493) -- (1.5800000,0.7911493);
  \draw[draw=pieframe,line width=.35pt] (1.5800000,-0.2100000) -- (1.5800000,0.7911493);
  \fill[fill=pieblue!5!white] (0.8300000,0.0730747) -- (0.5800000,0.0005747) -- (0.5800000,-0.5000000) -- (1.0800000,-0.3550000) -- (1.0800000,-0.1047127) -- cycle;
  \fill[fill=pieblue!5!white] (0.2900000,0.7511493) -- (0.0000000,1.0011493) -- (0.0000000,0.0000000) -- (0.5800000,-0.5000000) -- (0.5800000,0.0005747) -- cycle;
  \fill[fill=pieblue!5!white] (0.6450000,1.0211493) -- (0.5000000,1.1461493) -- (0.0000000,1.0011493) -- (0.2900000,0.7511493) -- (0.5400000,0.8236493) -- cycle;
  \fill[fill=pieblue!5!white] (1.0800000,-0.3550000) -- (1.2900000,0.0400000) -- (1.2900000,0.2902873) -- (1.0800000,-0.1047127) -- cycle;
  \fill[fill=pieblue!5!white] (0.5400000,0.8236493) -- (0.2900000,0.7511493) -- (0.5800000,0.0005747) -- (0.8300000,0.0730747) -- cycle;
  \fill[fill=pieblue!5!white] (1.0000000,0.7905747) -- (0.5000000,1.1461493) -- (0.6450000,1.0211493) -- (1.1450000,0.6655747) -- cycle;
  \fill[fill=pieblue!5!white] (1.2900000,0.2902873) -- (1.1450000,0.6655747) -- (0.6450000,1.0211493) -- (0.5400000,0.8236493) -- (0.8300000,0.0730747) -- (1.0800000,-0.1047127) -- cycle;
  \fill[fill=pieorange!39!white] (0.0000000,1.0011493) -- (0.0000000,0.0000000) -- (0.5800000,-0.5000000) -- cycle;
  \fill[fill=pieorange!56!white] (0.0000000,1.0011493) -- (0.5800000,-0.5000000) -- (1.0000000,0.2900000) -- cycle;
  \draw[draw=pieblue!35!white,line width=.34pt,dash pattern=on 2.4pt off 2.1pt] (1.0000000,0.2900000) -- (1.0000000,0.7905747);
  \draw[draw=pieblue!35!white,line width=.34pt,dash pattern=on 2.4pt off 2.1pt] (0.0000000,0.0000000) -- (1.0000000,0.2900000);
  \draw[draw=pieblue!35!white,line width=.34pt,dash pattern=on 2.4pt off 2.1pt] (1.0000000,0.2900000) -- (1.2900000,0.0400000);
  \draw[draw=pieblue!40!white,line width=.39pt] (0.5800000,-0.5000000) -- (0.5800000,0.0005747);
  \draw[draw=pieblue!40!white,line width=.39pt] (1.0800000,-0.3550000) -- (1.0800000,-0.1047127);
  \draw[draw=pieblue!40!white,line width=.39pt] (0.5800000,0.0005747) -- (0.8300000,0.0730747);
  \draw[draw=pieblue!40!white,line width=.39pt] (0.8300000,0.0730747) -- (1.0800000,-0.1047127);
  \draw[draw=pieblue!40!white,line width=.39pt] (0.0000000,1.0011493) -- (0.2900000,0.7511493);
  \draw[draw=pieblue!40!white,line width=.39pt] (0.2900000,0.7511493) -- (0.5800000,0.0005747);
  \draw[draw=pieblue!40!white,line width=.39pt] (0.2900000,0.7511493) -- (0.5400000,0.8236493);
  \draw[draw=pieblue!40!white,line width=.39pt] (0.5000000,1.1461493) -- (0.6450000,1.0211493);
  \draw[draw=pieblue!40!white,line width=.39pt] (0.6450000,1.0211493) -- (0.5400000,0.8236493);
  \draw[draw=pieblue!40!white,line width=.39pt] (1.2900000,0.2902873) -- (1.0800000,-0.1047127);
  \draw[draw=pieblue!40!white,line width=.39pt] (0.5400000,0.8236493) -- (0.8300000,0.0730747);
  \draw[draw=pieblue!40!white,line width=.39pt] (0.6450000,1.0211493) -- (1.1450000,0.6655747);
  \draw[draw=pieblue!70!white,line width=.68pt] (0.0000000,0.0000000) -- (0.0000000,1.0011493);
  \draw[draw=pieblue!70!white,line width=.68pt] (0.0000000,1.0011493) -- (0.5000000,1.1461493);
  \draw[draw=pieblue!70!white,line width=.68pt] (0.5000000,1.1461493) -- (1.0000000,0.7905747);
  \draw[draw=pieblue!70!white,line width=.68pt] (0.5800000,-0.5000000) -- (1.0800000,-0.3550000);
  \draw[draw=pieblue!70!white,line width=.68pt] (0.0000000,0.0000000) -- (0.5800000,-0.5000000);
  \draw[draw=pieblue!70!white,line width=.68pt] (1.2900000,0.0400000) -- (1.2900000,0.2902873);
  \draw[draw=pieblue!70!white,line width=.68pt] (1.0000000,0.7905747) -- (1.1450000,0.6655747);
  \draw[draw=pieblue!70!white,line width=.68pt] (1.1450000,0.6655747) -- (1.2900000,0.2902873);
  \draw[draw=pieblue!70!white,line width=.68pt] (1.2900000,0.0400000) -- (1.0800000,-0.3550000);
  \draw[draw=pieorange!70!black,line width=.46pt,dash pattern=on 2.4pt off 2.1pt] (0.0000000,0.0000000) -- (1.0000000,0.2900000);
  \draw[draw=pieorange!76!black,line width=.68pt] (0.5800000,-0.5000000) -- (0.0000000,1.0011493);
  \draw[draw=pieorange!76!black,line width=.95pt] (0.0000000,0.0000000) -- (0.0000000,1.0011493);
  \draw[draw=pieorange!76!black,line width=.95pt] (1.0000000,0.2900000) -- (0.0000000,1.0011493);
  \draw[draw=pieorange!76!black,line width=.95pt] (0.0000000,0.0000000) -- (0.5800000,-0.5000000);
  \draw[draw=pieorange!76!black,line width=.95pt] (0.5800000,-0.5000000) -- (1.0000000,0.2900000);

  \draw[pieaxis,line width=.45pt,->,>=latex] (.58,-.5)--(.7076,-.61) node[below right,inner sep=2pt] {$z_1$};
  \draw[pieaxis,line width=.4pt,dash pattern=on 2.4pt off 2.1pt] (0,0)--(1.265,.36685);
  \draw[pieaxis,line width=.45pt,->,>=latex] (1.265,.36685)--(1.45,.4205) node[right,inner sep=2pt] {$z_2$};
  \draw[pieaxis,line width=.45pt,->,>=latex] (0,1.0011493)--(0,1.18) node[above,inner sep=2pt] {$z_3$};
  \draw[pieaxis,line width=.45pt] (.564,-.51856)--(.596,-.48144);
  \draw[pieaxis,line width=.45pt] (.99565,.305)--(1.00435,.275);
  \draw[pieaxis,line width=.45pt] (-.025,1.0011493)--(.025,1.0011493);
  \node[anchor=north east,font=\small] at (-.025,-.027) {$0$};
  \node[anchor=north east,font=\small] at (.555,-.515) {$\frac14$};
  \draw[pieaxis!65,line width=.35pt] (1.012,.278)--(1.31,.19);
  \node[anchor=west,font=\small,inner sep=2pt] at (1.31,.19) {$\frac14$};
  \node[anchor=east,font=\small] at (-.04,1.0011493) {$\frac14$};
  \node[font=\small] at (.73,-.9) {$(b)\quad\mathcal K_Y(0)\subseteq\mathcal K_X(0)$};
  \end{scope}
  \end{tikzpicture}
  \endgroup
  \caption{Max-zonoids for independent (blue) and identical (orange) coordinates.}
  \label{fig:max-zonoid-containment}
  \end{figure}

  \appendix
  \addtocontents{toc}{\protect\setcounter{tocdepth}{1}}

  \section{Omitted proofs and derivations}\label[appendix]{app:omitted}

  \subsection{Proof of \texorpdfstring{\Cref{prop:max-icx}}{prop}}
  \begin{proof}
  (\conditionref{cond:max-icx-i} \(\iff\) \conditionref{cond:max-icx-ii}) For every \(k\in\R\), \(\E\left[(T(X)-k)_+\right]=M_X(\alpha-k\1,\lambda)\). If \(X\succeq_{\mathsf{DTP}} Y\), then \(M_X(\alpha-k\1,\lambda)\geq M_Y(\alpha-k\1,\lambda)\) for every \(\alpha,\lambda,k\). Hence, \(\E[(T(X)-k)_+]\geq\E[(T(Y)-k)_+]\) for every \(k\), so \(T(X)\geq_{\mathrm{icx}}T(Y)\). Conversely, if \(T(X)\geq_{\mathrm{icx}}T(Y)\) for every \(\alpha,\lambda\), setting \(k=0\) produces \(M_X(\alpha,\lambda)\geq M_Y(\alpha,\lambda)\), as required.

  \medskip

  \noindent (\conditionref{cond:max-icx-i} \(\iff\) \conditionref{cond:max-icx-iii}) For \(x\in\R^n\) and \(v\in\R_{++}^n\), let \(W=\max\{0,\max_i(X_i-x_i)/v_i\}\). \(\mathbb P(W>t)=1-F_X(x+tv)\) for \(t\geq0\), so, appealing to  Tonelli's theorem:
  \begin{equation} \label{eq:max-tail-identity} \E\left[\max\left\{0,\max_i\frac{X_i-x_i}{v_i}\right\}\right] =\int_0^\infty[1-F_X(x+tv)]dt. \end{equation}
  Likewise for \(Y\). Subtract these formulas for \(X\) and \(Y\) and set \(\alpha_i=-x_i/v_i\) and \(\lambda_i=1/v_i\) (using \(\lambda+\varepsilon\1\) and taking \(\varepsilon\downarrow0\) when some \(\lambda_i=0\)).
  \end{proof}

  \subsection{Proof of \texorpdfstring{\Cref{prop:fixed-marginal-characterizations}}{thm}}

  \begin{proof}
  For \(a,b>0\), set \(\alpha=(-ar,-bs)\) and \(\lambda=(a,b)\). Then
  \begin{equation} \label{eq:max-min-difference-identities} \begin{aligned} M_X(\alpha,\lambda) &=a\E(X_1-r)_++b\E(X_2-s)_+ -\E\min\{a(X_1-r)_+,b(X_2-s)_+\}\\ &=b\E(X_2-s)_++\E[(D(X;r,s))_+]. \end{aligned} \end{equation}
  Because \(X\) and \(Y\) have identical marginals, \(\E(X_1-r)_+=\E(Y_1-r)_+\) and \(\E(X_2-s)_+=\E(Y_2-s)_+\). Every \(\alpha\in\R^2\) and \(\lambda\in\R_{++}^2\) can be written as \(\alpha=(-ar,-bs)\) and \(\lambda=(a,b)\). So, the first equality of \eqref{eq:max-min-difference-identities} proves \conditionref{cond:fixed-marginal-characterizations-i} \(\iff\) \conditionref{cond:fixed-marginal-characterizations-ii}.

  If \conditionref{cond:fixed-marginal-characterizations-iii} holds, then \(\E[(D(X;r,s))_+]\geq\E[(D(Y;r,s))_+]\); and appealing to the second equality of \eqref{eq:max-min-difference-identities}, we deduce \conditionref{cond:fixed-marginal-characterizations-i}.

  To prove \conditionref{cond:fixed-marginal-characterizations-i} \(\implies\) \conditionref{cond:fixed-marginal-characterizations-iii}, suppose \(a,b>0\). \(D(X;r,s)\) and \(D(Y;r,s)\) have the same mean, and for \(k\geq0\), replacing \(r\) by \(r+k/a\) in \eqref{eq:max-min-difference-identities} produces
  \[ M_X((-ar-k,-bs),(a,b)) =b\E(X_2-s)_++\E[(D(X;r,s)-k)_+], \]
  and likewise for \(Y\). Since \(\E(X_2-s)_+=\E(Y_2-s)_+\), \conditionref{cond:fixed-marginal-characterizations-i} implies \(\E[(D(X;r,s)-k)_+] \geq \E[(D(Y;r,s)-k)_+]\). The same argument, \textit{mutatis mutandis}, yields
  \[ \E[(-D(X;r,s)-h)_+] \geq \E[(-D(Y;r,s)-h)_+] \qquad\text{for every }h\geq0. \]
  For \(k<0\), apply \((z-k)_+=z-k+(-z+k)_+\) to \(z=D(X;r,s)\) and \(z=D(Y;r,s)\). Consequently, \(\E[(D(X;r,s)-k)_+] \geq \E[(D(Y;r,s)-k)_+]\), which, thus, holds for every \(k\in\R\). We conclude that \(D(X;r,s)\geq_{\mathrm{cx}}D(Y;r,s)\). If \(a=0\) or \(b=0\), \(D(X;r,s)\) and \(D(Y;r,s)\) have the same distribution.
  \end{proof}

  \subsection{Proof of \texorpdfstring{\Cref{prop:extremal-couplings}}{props}}
  \begin{proof}[Proof of \Cref{prop:extremal-couplings}]
  The Fr\'echet-Hoeffding bounds \citep[Corollary to Theorem~1 and Corollary~2.2]{tchen1980} imply
  \[F_{Z^-}(x,y) =\max\{F_1(x)+F_2(y)-1,0\}\leq F_Z(x,y) \leq\min\{F_1(x),F_2(y)\}=F_{Z^+}(x,y).\]
  \conditionref{cond:max-icx-i} \(\iff\) \conditionref{cond:max-icx-iii} in \Cref{prop:max-icx} then implies \(Z^-\succeq_{\mathsf{DTP}} Z\succeq_{\mathsf{DTP}} Z^+\).

  The upper Fr\'echet-Hoeffding bound is \(F_Z(x)\leq\min_iF_i(x_i)=F_{Z^+}(x)\). Thus, \conditionref{cond:max-icx-i} \(\iff\) \conditionref{cond:max-icx-iii} in \Cref{prop:max-icx} implies \(Z\succeq_{\mathsf{DTP}} Z^+\).

  For the last claim, give every coordinate the stated binary marginal. For any pair \(i,j\) among the first three coordinates, we can choose a coupling with \(Z_j=-Z_i\), which satisfies \(\E\max\{0,Z_i,Z_j\}=a\).

  Suppose a coupling \(W\) satisfies \(W\succeq_{\mathsf{DTP}} Z\) for every coupling \(Z\) of these marginals. In the definition of the DTP order, set \(\alpha=0\), \(\lambda_i=\lambda_j=1\), and \(\lambda_k=0\) for \(k\notin\{i,j\}\). We obtain \(\E\max\{0,W_i,W_j\}\geq a\). Since this maximum is at most \(a\), it must equal \(a\) a.s. Consequently, \(\mathbb{P}(W_i=a\text{ or }W_j=a)=1\). Both events have probability \(1/2\), so \(\mathbb{P}(W_i=a,W_j=a)=0\). Applying this argument to all three pairs makes the three events \(W_1=a\), \(W_2=a\), and \(W_3=a\) pairwise disjoint, although their probabilities sum to \(3/2\), impossible. The same argument applies when \(n>3\), since it uses only the first three coordinates.
  \end{proof}

  \subsection{Proof of \texorpdfstring{\Cref{thm:replacement}}{}}
  \begin{proof}[Proof of \Cref{thm:replacement}]
  Let \(\mathcal A_P\coloneqq \left\{\left((P_0v_i)_i,(P_iv_i)_i\right)\colon v\colon S\to B\Delta\right\} +\left(\{0\}\times\prod_i\R_+^{D_i}\right)\), and define \(\mathcal A_Q\) analogously. \(\left\{\left((P_0v_i)_i,(P_iv_i)_i\right)\colon v\colon S\to B\Delta\right\}\) is a linear image of \(\prod_{s\in S}B\Delta\), so it is compact and convex. Adding the closed convex cone \(\{0\}\times\prod_i\R_+^{D_i}\) makes \(\mathcal A_P\) closed and convex. The existence statement in \Cref{thm:replacement} is equivalent to \(\mathcal A_Q\subseteq\mathcal A_P\).

  The support function \(h_{\mathcal A_P}\), defined in \eqref{eq:contract-support}, is finite precisely in the directions \((a,-b)\), where \(a\in\R^n\) and \(b_i\in\R_+^{D_i}\). If some \(b_{id}<0\), increasing \(y_{id}\) without bound makes the defining supremum infinite. Write \(a_+\coloneqq((a_i)_+)_i\). For \(b\geq0\),
  \begin{equation} \label{eq:contract-support} \begin{aligned} h_{\mathcal A_P}(a,-b) &\coloneqq\sup_{(x,y)\in\mathcal A_P}\sum_i(a_ix_i-b_i\cdot y_i)\\ &=\max_{v\colon S\to B\Delta}\sum_i(a_iP_0v_i-b_i\cdot P_iv_i)\\ &=B\sum_{s\in S}\max\{0,a_ip_0(s)-b_i\cdot p_i(s)\colon i=1,\ldots,n\} =B\Phi_P(a_+,b). \end{aligned} \end{equation}
  For fixed \(v\) and \(b\geq0\), the maximum of \(\sum_i(a_iP_0v_i-b_i\cdot y_i)\) over \(y_i\geq P_iv_i\) is attained at \(y_i=P_iv_i\). For each \(s\), if \(\max_i (a_i p_0(s) - b_i \cdot p_i(s)) > 0\), pick a maximizer \(i\) and set \(v_i(s) = B\) with \(v_j(s) = 0\) for \(j \neq i\); otherwise, set \(v(s) = 0\). If \(a_i<0\), both \(a_ip_0(s)-b_i\cdot p_i(s)\) and \(-b_i\cdot p_i(s)\) are nonpositive, so replacing \(a_i\) by zero does not change \(\max\{0,a_jp_0(s)-b_j\cdot p_j(s)\colon j=1,\ldots,n\}\).\footnote{As both the original and replacement coefficients are weakly negative, and zero is already included in the maximum.} This proves \eqref{eq:contract-support}.

  Inclusion of closed convex sets is equivalent to the corresponding comparison of their support functions \citep[Corollary~13.1.1]{rockafellar1970}. Thus, \(\mathcal A_Q\subseteq\mathcal A_P\) if and only if \(\Phi_P(a_+,b)\geq\Phi_Q(a_+,b)\) for every \(a\in\R^n\) and \(b\geq0\). Since \(a_+\) ranges over \(\R_+^n\), this is exactly \(P\succeq_\Phi Q\). \(B\) cancels from every comparison of supports. \end{proof}

  \subsection{Proofs of \texorpdfstring{\Cref{thm:core,thm:two}}{}}\label{app:monitoring-proofs}

  \begin{proof}[Proof of \Cref{thm:core}]
  \Cref{thm:replacement} proves \conditionref{cond:core-i} \(\iff\) \conditionref{cond:core-ii}. Suppose \conditionref{cond:core-ii} holds. Let \(w\) attain \(C_Q(k)\), and choose \(v\) as in \conditionref{cond:core-ii}. Then \(v\) satisfies \eqref{eq:ic-ir}, and \(P_0\sum_i v_i=Q_0\sum_i w_i=C_Q(k)\). Conversely, suppose \conditionref{cond:core-iii} holds and fix \(w\in\mathcal W_Q\). Set \(k_{i0}=Q_0w_i\) and \(k_i=Q_iw_i\). These costs are nonnegative, and \(w\) satisfies every constraint in \eqref{eq:ic-ir} with equality. Every contract \(\widetilde w\) that implements the target under \(Q\) satisfies \(Q_0\widetilde w_i\geq k_{i0}\) for every \(i\), so \(Q_0\sum_i\widetilde w_i\geq\sum_i k_{i0}\). \(w\) attains this bound, so \(C_Q(k)=\sum_i k_{i0}\). By \conditionref{cond:core-iii}, an optimal contract \(v\) under \(P\) has total expected payment at most this sum. Its participation constraints require \(P_0v_i\geq k_{i0}\) for every agent, so each inequality is an equality. Its incentive constraints then imply \(P_iv_i\leq k_i\) %, which proves \conditionref{cond:core-ii}. 
  Finally, \conditionref{cond:core-i} does not depend on \(B\).
  \end{proof}

  \begin{proof}[Proof of \Cref{thm:two}]
  Suppose \(P\succeq_\Phi Q\), and fix \(K,u\) and a contract \(w\colon T\to K\) under \(Q\). Let \(t_\theta\sim Q_\theta\) and \(s_\theta\sim P_\theta\). We show that there is a contract \(v\colon S\to K\) under \(P\) such that, for every \(i\) and \(d\in D_i\),
  \begin{equation}\label{eq:two-replacement}
   u_i(w_i(t_0))\geq_{\mathrm{cx}}u_i(v_i(s_0)),\qquad\text{\&}\qquad
   u_i(w_i(t_{id}))\geq_{\mathrm{icx}}u_i(v_i(s_{id})).
  \end{equation}

  Write \(z_i=u_i(w_i)\) and let \(U\) be the set of feasible utility pairs. Let \(\overline z_i=\max_{z\in U}z_i\) and \(b(x)=\max\{y\colon(x,y)\in U\}\). Extend the graph of \(b\) vertically down to \((\overline z_1,0)\). Along this boundary, from \((0,\overline z_2)\) to \((\overline z_1,0)\), take finitely many points \((x_j,y_j)_{j=0}^m\), including both endpoints and \((\overline z_1,b(\overline z_1))\), so that every \(z_1(t)\) is some \(x_j\) and every \(z_2(t)\) is some \(y_j\). Write \(a_j=x_j-x_{j-1}\) and \(b_j=y_{j-1}-y_j\).

  For \(j=1,\ldots,m\), let \(q_{1j}=\1_{\{a_j>0,\,z_1\geq x_j\}}\) and \(q_{2j}=\1_{\{b_j>0,\,z_2\geq y_{j-1}\}}\). Since \(y_{j-1}>b(x_j)\) whenever \(a_j,b_j>0\), \(q_{1j}+q_{2j}\leq1\). By our choice of the points, \(z_1=\sum_j a_jq_{1j}\) and \(z_2=\sum_j b_jq_{2j}\). Apply \Cref{thm:replacement} to each \(q_{\cdot j}\), obtaining \(p_{\cdot j}\) under \(P\). Set \(z'_1=\sum_j a_jp_{1j}\) and \(z'_2=\sum_j b_jp_{2j}\).

  To see that \(z'\in U\), take any \(h,k\geq0\). Then
  \[ hz'_1+kz'_2\leq\sum_j\max\{ha_j,kb_j\}=\max_{0\leq j\leq m}\{hx_j+ky_j\}, \]
  where the inequality follows from \(p_{1j}+p_{2j}\leq1\), and the equality from concavity of \(b\), since \(ha_j\geq kb_j\) up to some index and \(ha_j\leq kb_j\) thereafter. Since \(U\) is compact, convex, and downward closed, \(z'(s)\in U\) for every \(s\).

  Now fix \(\theta=0\) or \(\theta=(1,d)\). For every \(k=0,\ldots,m\),
  \[ P_\theta(z'_1-x_k)_+\leq\sum_{j>k}a_jP_\theta p_{1j}
   \leq\sum_{j>k}a_jQ_\theta q_{1j}=Q_\theta(z_1-x_k)_+,\]
  where the first inequality follows from \(\sum_{j\leq k}a_jp_{1j}\leq x_k\) and the second from \Cref{thm:replacement}. Since \(z_1\) takes values only among the \(x_k\)s, \(Q_\theta(z_1-r)_+\) is linear between successive \(x_k\)s, whereas \(P_\theta(z'_1-r)_+\) is convex in \(r\). Hence, the comparison holds for every \(r\in[0,\overline z_1]\) and thus for all \(r\), since both variables take values in this interval. Moreover, \(P_0z'_1=Q_0z_1\) by \Cref{thm:replacement}. The same argument for agent~2 uses \(y_k\) and sums over \(j\leq k\). This proves \eqref{eq:two-replacement} for \(v_i=u_i^{-1}(z'_i)\).\footnote{For general signal spaces, approximate \(z\) uniformly from below by \(U\)-valued simple functions and apply the preceding argument to each. Let \(\mu=|\Theta|^{-1}\sum_\theta P_\theta\). Since \(U\) is compact and convex, the resulting rules under \(P\) have a weak* cluster point \(z'\) in \(L^\infty(\mu;\R^2)\) taking values in \(U\). For every measurable \(A\subseteq S\), \(v\mapsto P_\theta[\1_Av_i]\) is weak* continuous. Consequently, \(P_0z'_i=Q_0z_i\) and, for \(\theta=0\) or \(\theta=(i,d)\), \(P_\theta[\1_A(z'_i-r)]\leq Q_\theta(z_i-r)_+\) for every \(r\). Taking \(A=\{z'_i>r\}\) establishes \eqref{eq:two-replacement}.} Thus, \(v\) satisfies \eqref{eq:two-exact-constraints} whenever \(w\) does. Since \(\psi_i\circ u_i^{-1}\) is convex, \(P_0\psi_i(v_i)\leq Q_0\psi_i(w_i)\) for each \(i\), proving \conditionref{cond:two-ii}.

  Suppose \conditionref{cond:two-ii} holds, and fix \(K,u,\psi\)and \(k\). Assume WLOG \(C_Q(k)=+\infty\) and choose an optimal contract \(w\) under \(Q\) and set \(q_i=Q_0u_i(w_i)\) and \(r_i=Q_iu_i(w_i)\), so that \(V_P(q,r)\leq V_Q(q,r)\leq C_Q(k)\). A minimizing contract under \(P\) gives each agent the same expected utility from payments at the target and a weakly lower expected utility after each of that agent's deviations. Consequently, it satisfies the participation and incentive constraints that \(w\) satisfies, at no greater cost. This proves \conditionref{cond:two-iii}.

  Finally, \conditionref{cond:two-iii} includes \(K=\{w\in\R_+^2\colon w_1+w_2\leq1\}\) and \(u_i(w)=\psi_i(w)=w\). For these choices, \Cref{thm:core} delivers \(P\succeq_\Phi Q\).
  \end{proof}

  \subsection{Proofs of \texorpdfstring{\Cref{thm:allocation} \& \Cref{cor:allocation-general}}{}}
  \begin{proof}[Proof of \Cref{thm:allocation}]
  Suppose \conditionref{cond:allocation-i} holds, and take a mechanism \(q\) under \(Q\). For each report profile \(r\), apply \Cref{thm:replacement} to the allocation rule \(q(r)\). The resulting allocation rule \(a(r)\) under \(P\) satisfies \(P_r a_i(r) = Q_r q_i(r)\) and
  \begin{equation} \label{eq:allocation-replacement-offtype} P_{(t_i,r_{-i})}a_i(r) \leq Q_{(t_i,r_{-i})}q_i(r) \qquad\text{for every }t_i\neq r_i. \end{equation}
  If \(q\) is EPIC, then, for a type profile \(\theta\) and a report \(r_i\neq\theta_i\),
  \[ P_\theta a_i(\theta) =Q_\theta q_i(\theta) \geq Q_\theta q_i(r_i,\theta_{-i}) \geq P_\theta a_i(r_i,\theta_{-i}), \]
  where the middle inequality is incentive compatibility under \(Q\), and the last inequality applies \eqref{eq:allocation-replacement-offtype} at the report profile \((r_i,\theta_{-i})\). Thus, \(a\) is EPIC. If \(q\) is Bayesian incentive compatible under \(\pi\), then, for every \(i,\theta_i,\) and \(r_i\),
  \[
  \begin{aligned}
  \sum_{\theta_{-i}}\pi(\theta_{-i}\mid\theta_i)P_\theta a_i(\theta)
  &=\sum_{\theta_{-i}}\pi(\theta_{-i}\mid\theta_i)Q_\theta q_i(\theta)\\
  &\geq\sum_{\theta_{-i}}\pi(\theta_{-i}\mid\theta_i)Q_\theta q_i(r_i,\theta_{-i})\geq\sum_{\theta_{-i}}\pi(\theta_{-i}\mid\theta_i)P_\theta a_i(r_i,\theta_{-i}),
  \end{aligned}
  \]
  where the first inequality is Bayesian incentive compatibility under \(Q\), and, when \(r_i\neq\theta_i\), the last inequality applies \eqref{eq:allocation-replacement-offtype} at report profile \((r_i,\theta_{-i})\), with \(t_i=\theta_i\). When \(r_i=\theta_i\), the last inequality is an equality. Consequently, \(a\) is Bayesian incentive compatible under \(P\). In either case, the truthful allocation profile is unchanged.

  Conversely, suppose \conditionref{cond:allocation-ii} or \conditionref{cond:allocation-iii} holds. Since every EPIC mechanism is BIC, \(\mathcal A_Q\subseteq\mathcal B_P(\pi)\). Fix a report profile \(r\) and any rule \(f\colon T\to\Delta\). Consider the mechanism under \(Q\) that uses \(q_i(a,t)=\1_{\{a_{-i}=r_{-i}\}}f_i(t)\). Since \(0\leq q_i(a,t)\leq f_i(t)\) for every \(i\), \(q(a,t)\in\Delta\). The mechanism is EPIC because agent \(i\)'s report affects neither the verification law nor \(q_i\).

  By assumption, a BIC mechanism \(g\) under \(P\) satisfies \(P_rg_i(r)=Q_rf_i\). Fix \(i\) and \(t_i\neq r_i\). Whenever \(\theta_{-i}\neq r_{-i}\), type \(t_i\) receives nothing by telling the truth, so he cannot lose by reporting \(r_i\). Bayesian incentive compatibility thus implies \(0\geq\pi(r_{-i}\mid t_i)\left[P_{(t_i,r_{-i})}g_i(r)-Q_{(t_i,r_{-i})}f_i\right]\). Since \(\pi(r_{-i}\mid t_i)>0\), \(P_{(t_i,r_{-i})}g_i(r)\leq Q_{(t_i,r_{-i})}f_i\). By \Cref{thm:replacement}, \(P[r]\succeq_\Phi Q[r]\).

  Finally, for any fixed full-support prior, varying \(V\) spans every linear functional on truthful allocation profiles. The sets of profiles are compact and convex, so comparison of their maxima under all such functionals is equivalent to set inclusion.
  \end{proof}

  \begin{proof}[Proof of \Cref{cor:allocation-general}]
  Suppose \conditionref{cond:allocation-general-i} holds. Fix an admissible \(K\), a report profile \(r\), and a rule \(f\colon T\to K\). Apply \eqref{eq:two-replacement} \Cref{thm:two} to \(P[r]\) and \(Q[r]\), with \(u_i(q_i)=q_i\). Applying \eqref{eq:two-replacement} in the proof of \Cref{thm:two} to \(P[r]\) and \(Q[r]\), with \(u_i(q_i)=q_i\), we obtain a rule \(g\colon S\to K\) such that \(P_rg_i=Q_rf_i\) for every \(i\) and \(P_{(t_i,r_{-i})}g_i\leq Q_{(t_i,r_{-i})}f_i\) for every \(i\) and \(t_i\neq r_i\).

  Apply this construction after every report profile. Exactly as in the proof of \Cref{thm:allocation}, the resulting mechanism under \(P\) has the same truthful quantity profile as the original mechanism under \(Q\) and is EPIC or BIC whenever the original mechanism is EPIC or BIC. This proves \conditionref{cond:allocation-general-ii} and \conditionref{cond:allocation-general-iii}. Conversely, suppose \conditionref{cond:allocation-general-ii} or \conditionref{cond:allocation-general-iii} holds. Taking \(K=\Delta\), we obtain \conditionref{cond:allocation-general-i} from \Cref{thm:allocation}. Finally, since the type and signal spaces are finite and \(K\) is compact and convex, the sets of truthful quantity profiles are compact and convex. The argument for the principal's maximum value is then the same as in the proof of \Cref{thm:allocation}.
  \end{proof}

  \subsection{Proof of \texorpdfstring{\Cref{thm:procurement}}{}}
  \begin{proof}[Proof of \Cref{thm:procurement}]
  Suppose that \conditionref{cond:procurement-i} holds, and fix an allocation rule, cost functions, and a payment menu \(w\) under \(Q\). For each report profile \(r\), apply \Cref{thm:replacement} to the rule \(w(r)\) with budget \(B\). The resulting rule \(z(r)\) under \(P\) satisfies the same budget constraint, \(P_r z_i(r) =Q_r w_i(r)\), and \(P_{(t_i,r_{-i})}z_i(r) \leq Q_{(t_i,r_{-i})}w_i(r) \) for every \(t_i\neq r_i\). These define a payment menu under \(P\) and preserve \textit{ex-post} incentive compatibility and participation, and by averaging the same inequalities under any prior also Bayesian incentive compatibility and interim participation. The expected total payment also is unchanged under every prior. Applying this construction to a minimizing menu under \(Q\) proves both payment comparisons whenever the corresponding value under \(Q\) is finite.\footnote{Note that this argument does not use injectivity of \(x\).} Since \(D_P(c;\pi)\leq C_P(c;\pi)\) and likewise for \(Q\), each of \conditionref{cond:procurement-ii}-\conditionref{cond:procurement-iv} implies that \(D_P(c;\pi)<+\infty\) whenever \(C_Q(c;\pi)<+\infty\).

  Fix a report profile \(r\) and any payment rule \(v\colon T\to B\Delta\). Consider the menu \(w\) under \(Q\) that uses \(v\) after \(r\) and, after every other report profile \(a\), pays the entire \(B\) to one agent \(j\) with \(a_j\neq r_j\). Since \(x\) is injective, the formulas
  \begin{equation} \label{eq:procurement-cost-construction} c_i(x(a),t_i)\coloneqq Q_{(t_i,a_{-i})}w_i(a) \qquad\text{for every }a\in\Theta\text{ and }t_i\in\Theta_i \end{equation}
  produce a well-defined cost function, setting its value equal to 0 at physical outcomes outside \(x(\Theta)\). For every profile \(\theta\) and every report \(a_i\), agent \(i\)'s expected payment under \(Q\) is exactly his cost of \(x(a_i,\theta_{-i})\). So, \(w\) is EPIR and EPIC, and \(C_Q(c;\pi)<+\infty\).

  Thus, \(D_P(c;\pi)<+\infty\). Let \(z\) attain this minimum. By \eqref{eq:procurement-cost-construction}, at every \(\theta\neq r\) the agents \(i\) with \(\theta_i\neq r_i\) incur a total cost of \(B\). Multiplying the interim participation constraint of each type \(t_i\neq r_i\) by \(\pi_i(t_i)\) and summing yields
  \begin{equation}\label{eq:procurement-participation-sum}
   B(1-\pi(r))\leq\sum_{\theta\neq r}\pi(\theta)\sum_{i:\theta_i\neq r_i}P_\theta z_i(\theta)\leq B(1-\pi(r)).
  \end{equation}
  where the last inequality follows from the payment cap. Since \(\pi\) has full support, equality on the left implies that every type \(t_i\neq r_i\) earns zero interim utility, and equality on the right that type \(r_i\) receives nothing except at \(r\).

  Fix \(i\). If \(\theta_{-i}\neq r_{-i}\), \(w_i(r_i,\theta_{-i})=0\), so by \eqref{eq:procurement-cost-construction} reporting \(r_i\) costs agent \(i\) nothing, whatever his type. Thus, type \(r_i\)'s participation constraint reduces to \(P_rz_i(r)\geq Q_rv_i\). For \(t_i\neq r_i\), Bayesian incentive compatibility implies
  \[ 0\geq\mathcal U_i(r_i\mid t_i)\geq\pi(r_{-i}\mid t_i)\left[P_{(t_i,r_{-i})}z_i(r)-Q_{(t_i,r_{-i})}v_i\right]. \]
  As \(\pi(r_{-i}\mid t_i)>0\), \(P_{(t_i,r_{-i})}z_i(r)\leq Q_{(t_i,r_{-i})}v_i\). Scaling down each \(z_i(r)\) to obtain \(P_rz_i(r)=Q_rv_i\) preserves these inequalities and the cap. By \Cref{thm:replacement}, \(P[r]\succeq_\Phi Q[r]\).
  \end{proof}
  \subsection{Proof of \texorpdfstring{\Cref{prop:roy-frontier}}{the assignment result}}
  \begin{proof}[Proof of \Cref{prop:roy-frontier}]
  Let
  \[ \mathcal S_X\coloneqq\left\{(N,L)\in\R^n\times\R^n\colon N=N(q;X)\text{ and }L\leq L(q;X)\text{ for some assignment }q\right\}, \]
  and define \(\mathcal S_Y\) analogously. \conditionref{cond:roy-frontier-ii} is \(\mathcal S_Y\subseteq\mathcal S_X\).

  Let \(\mu\) be the law of \(X\). The assignments form a convex and weak* compact subset of \(L^\infty(\mu;\R^n)\), and \(q\mapsto(N(q;X),L(q;X))\) is linear and weak* continuous, because the coordinate functions \(x\mapsto x_i\) are \(\mu\)-integrable. The image of this map is thus compact and convex, and subtracting the closed convex cone \(\{0\}\times\R_+^n\) makes \(\mathcal S_X\) closed and convex. For \((\alpha,\lambda)\in\R^n\times\R^n\), the support function of \(\mathcal S_X\) is infinite if some \(\lambda_i<0\). If \(\lambda\geq0\), it equals
  \[ \sup_q\E\sum_iq_i(X)\left(\alpha_i+\lambda_iX_i\right)=\E\max\{0,\alpha_i+\lambda_iX_i\colon i=1,\ldots,n\}=M_X(\alpha,\lambda), \]
  where the supremum is attained by the assignment that places a worker in the lowest-indexed sector attaining \(\max_i(\alpha_i+\lambda_ix_i)\) when this maximum is strictly positive, and leaves the worker unemployed otherwise. Inclusion of closed convex sets is equivalent to the corresponding comparison of their support functions \citep[Corollary~13.1.1]{rockafellar1970}, so \conditionref{cond:roy-frontier-i} \(\iff\) \conditionref{cond:roy-frontier-ii}.

  If \conditionref{cond:roy-frontier-ii} holds, then, for every \(\widetilde q\), the corresponding \(q\) satisfies \(F(N(q;X),L(q;X))\geq F(N(\widetilde q;Y),L(\widetilde q;Y))\), because \(F\) is nondecreasing in its last \(n\) arguments; this proves \conditionref{cond:roy-frontier-iii}. Finally, \conditionref{cond:roy-frontier-iii} with \(F(N,L)=\alpha\cdot N+\lambda\cdot L\) and \(\lambda\geq0\) is \(M_X(\alpha,\lambda)\geq M_Y(\alpha,\lambda)\).
  \end{proof}

  \bibliography{maxorder}

@book{shakedshanthikumar2007,
  author    = {Shaked, Moshe and Shanthikumar, J. George},
  title     = {Stochastic Orders},
  publisher = {Springer},
  address   = {New York},
  year      = {2007}
}

@article{meyerstrulovici2012,
  author  = {Meyer, Margaret and Strulovici, Bruno},
  title   = {Increasing Interdependence of Multivariate Distributions},
  journal = {Journal of Economic Theory},
  year    = {2012},
  volume  = {147},
  number  = {4},
  pages   = {1460--1489}
}

@article{joe1990,
  author  = {Joe, Harry},
  title   = {Multivariate Concordance},
  journal = {Journal of Multivariate Analysis},
  year    = {1990},
  volume  = {35},
  number  = {1},
  pages   = {12--30}
}

@article{basakdebkuvalekar2026,
  author  = {Basak, Deepal and Deb, Joyee and Kuvalekar, Aditya},
  title   = {Similarity of Information and Collective Action},
  journal = {American Economic Review},
  year    = {2026},
  volume  = {116},
  number  = {4},
  pages   = {1189--1233}
}

@unpublished{basakdebkuvalekar2026games,
  author = {Basak, Deepal and Deb, Joyee and Kuvalekar, Aditya},
  title  = {Similarity of Information in Games},
  note   = {Mimeo},
  year   = {2026}
}

@article{meilijsonnadas1979,
  author  = {Meilijson, Isaac and N{\'a}das, Arthur},
  title   = {Convex Majorization with an Application to the Length of Critical Paths},
  journal = {Journal of Applied Probability},
  year    = {1979},
  volume  = {16},
  number  = {3},
  pages   = {671--677}
}

@article{dhaeneetal2002,
  author  = {Dhaene, Jan and Denuit, Michel and Goovaerts, Marc J. and Kaas, Rob and Vyncke, David},
  title   = {The Concept of Comonotonicity in Actuarial Science and Finance: Theory},
  journal = {Insurance: Mathematics and Economics},
  year    = {2002},
  volume  = {31},
  number  = {1},
  pages   = {3--33}
}

@article{kaasetal2002,
  author  = {Kaas, Rob and Dhaene, Jan and Vyncke, David and Goovaerts, Marc J. and Denuit, Michel},
  title   = {A Simple Geometric Proof That Comonotonic Risks Have the Convex-Largest Sum},
  journal = {ASTIN Bulletin},
  year    = {2002},
  volume  = {32},
  number  = {1},
  pages   = {71--80}
}

@article{vitale2000,
  author  = {Vitale, Richard A.},
  title   = {Some Comparisons for {G}aussian Processes},
  journal = {Proceedings of the American Mathematical Society},
  year    = {2000},
  volume  = {128},
  number  = {10},
  pages   = {3043--3046}
}

@article{slepian1962,
  author  = {Slepian, David},
  title   = {The One-Sided Barrier Problem for {G}aussian Noise},
  journal = {Bell System Technical Journal},
  year    = {1962},
  volume  = {41},
  number  = {2},
  pages   = {463--501}
}

@article{stein1997,
  author  = {Stein, Jeremy C.},
  title   = {Internal Capital Markets and the Competition for Corporate Resources},
  journal = {Journal of Finance},
  year    = {1997},
  volume  = {52},
  number  = {1},
  pages   = {111--133}
}

@article{roy1951,
  author  = {Roy, A. D.},
  title   = {Some Thoughts on the Distribution of Earnings},
  journal = {Oxford Economic Papers},
  year    = {1951},
  volume  = {3},
  number  = {2},
  pages   = {135--146}
}

@article{levin2003,
  author  = {Levin, Jonathan},
  title   = {Relational Incentive Contracts},
  journal = {American Economic Review},
  year    = {2003},
  volume  = {93},
  number  = {3},
  pages   = {835--857}
}

@article{goldlueckekranz2012,
  author  = {Goldl{\"u}cke, Susanne and Kranz, Sebastian},
  title   = {Infinitely Repeated Games with Public Monitoring and Monetary Transfers},
  journal = {Journal of Economic Theory},
  year    = {2012},
  volume  = {147},
  number  = {3},
  pages   = {1191--1221}
}

@article{rajanreichelstein2006,
  author  = {Rajan, Madhav V. and Reichelstein, Stefan},
  title   = {Subjective Performance Indicators and Discretionary Bonus Pools},
  journal = {Journal of Accounting Research},
  year    = {2006},
  volume  = {44},
  number  = {3},
  pages   = {585--618}
}

@article{ishiguroyasuda2023,
  author  = {Ishiguro, Shingo and Yasuda, Yosuke},
  title   = {Moral Hazard and Subjective Evaluation},
  journal = {Journal of Economic Theory},
  year    = {2023},
  volume  = {209},
  pages   = {105619}
}

@article{goelhanncaruthers2026,
  author  = {Goel, Sumit and Hann-Caruthers, Wade},
  title   = {Multi-Agent Contract Design with a Budget},
  journal = {Games and Economic Behavior},
  year    = {2026},
  volume  = {160},
  pages   = {104041}
}

@article{ballkattwinkel2025,
  author  = {Ball, Ian and Kattwinkel, Deniz},
  title   = {Probabilistic Verification in Mechanism Design},
  journal = {Theoretical Economics},
  year    = {2025},
  volume  = {20},
  pages   = {1247--1284}
}

@article{bishliubish2010,
  author  = {Bish, Ebru K. and Liu, Juqi and Bish, Douglas R.},
  title   = {A Note on `Resource Flexibility with Responsive Pricing'},
  journal = {Naval Research Logistics},
  year    = {2010},
  volume  = {57},
  number  = {2},
  pages   = {119--126}
}

@article{blackwell1953,
  author  = {Blackwell, David},
  title   = {Equivalent Comparisons of Experiments},
  journal = {Annals of Mathematical Statistics},
  year    = {1953},
  volume  = {24},
  number  = {2},
  pages   = {265--272}
}

@unpublished{budde2007,
  author = {Budde, J{\"o}rg},
  title  = {Bonus Pools, Limited Liability, and Tournaments},
  year   = {2007},
  note   = {Mimeo}
}

@unpublished{chen2026,
  author = {Chen, Kailin},
  title  = {Ranking Statistical Experiments via the Linear Convex Order and the {L}orenz Zonoid: Economic Applications},
  year   = {2026},
  note   = {Mimeo}
}

@article{chodrudi2005,
  author  = {Chod, Jiri and Rudi, Nils},
  title   = {Resource Flexibility with Responsive Pricing},
  journal = {Operations Research},
  year    = {2005},
  volume  = {53},
  number  = {3},
  pages   = {532--548}
}

@article{chodrudivanmieghem2012,
  author  = {Chod, Jiri and Rudi, Nils and Van Mieghem, Jan A.},
  title   = {Mix, Time and Volume Flexibility: Valuation and Corporate Diversification},
  journal = {Review of Business and Economic Literature},
  year    = {2012},
  volume  = {57},
  number  = {3},
  pages   = {262--282}
}

@article{dasguptamaskin1987,
  author  = {Dasgupta, Partha and Maskin, Eric},
  title   = {The Simple Economics of Research Portfolios},
  journal = {The Economic Journal},
  year    = {1987},
  volume  = {97},
  number  = {387},
  pages   = {581--595}
}

@article{falk2017,
  author  = {Falk, Michael and Stupfler, Gilles},
  title   = {An Offspring of Multivariate Extreme Value Theory: The Max-Characteristic Function},
  journal = {Journal of Multivariate Analysis},
  year    = {2017},
  volume  = {154},
  pages   = {85--95}
}

@article{kvaloyolsen2019,
  author  = {Kval{\o}y, Ola and Olsen, Trond E.},
  title   = {Relational Contracts, Multiple Agents, and Correlated Outputs},
  journal = {Management Science},
  year    = {2019},
  volume  = {65},
  number  = {11},
  pages   = {5360--5370}
}

@unpublished{kvaloyolsen2023,
  author = {Kval{\o}y, Ola and Olsen, Trond E.},
  title  = {Relational Incentive Contracts for Teams of Multitasking Agents},
  year   = {2023},
  note   = {Mimeo}
}

@article{corradinistrokorb2024,
  author  = {Corradini, Michela and Strokorb, Kirstin},
  title   = {Stochastic ordering in multivariate extremes},
  journal = {Extremes},
  year    = {2024}
}

@unpublished{rahman2026,
  author = {Rahman, David M.},
  title  = {Duality and Recursion in Dynamic Games},
  year   = {2026},
  note   = {Mimeo}
}

@article{torgersen1970,
  author  = {Torgersen, Erik N.},
  title   = {Comparison of experiments when the parameter space is finite},
  journal = {Zeitschrift f{\"u}r Wahrscheinlichkeitstheorie und Verwandte Gebiete},
  year    = {1970},
  volume  = {16},
  pages   = {219--249}
}

@book{schneider2014,
  author    = {Schneider, Rolf},
  title     = {Convex Bodies: The {Brunn--Minkowski} Theory},
  publisher = {Cambridge University Press},
  year      = {2014},
  edition   = {2nd},
  series    = {Encyclopedia of Mathematics and its Applications},
  volume    = {151}
}

@article{levin2002,
  author  = {Levin, Jonathan},
  title   = {Multilateral Contracting and the Employment Relationship},
  journal = {Quarterly Journal of Economics},
  year    = {2002},
  volume  = {117},
  number  = {3},
  pages   = {1075--1103}
}

@article{molchanov2008,
  author  = {Molchanov, Ilya},
  title   = {Convex Geometry of Max-Stable Distributions},
  journal = {Extremes},
  year    = {2008},
  volume  = {11},
  number  = {3},
  pages   = {235--259}
}

@article{mueller2001,
  author  = {M{\"u}ller, Alfred},
  title   = {Stochastic Ordering of Multivariate Normal Distributions},
  journal = {Annals of the Institute of Statistical Mathematics},
  year    = {2001},
  volume  = {53},
  number  = {3},
  pages   = {567--575}
}

@article{puccetti2015,
  author  = {Puccetti, Giovanni and Wang, Ruodu},
  title   = {Extremal Dependence Concepts},
  journal = {Statistical Science},
  year    = {2015},
  volume  = {30},
  number  = {4},
  pages   = {485--517}
}

@book{rockafellar1970,
  author    = {Rockafellar, R. Tyrrell},
  title     = {Convex Analysis},
  year      = {1970},
  address   = {Princeton, NJ},
  publisher = {Princeton University Press}
}

@article{tchen1980,
  author  = {Tchen, Andr{\'e} H.},
  title   = {Inequalities for Distributions with Given Marginals},
  journal = {Annals of Probability},
  year    = {1980},
  volume  = {8},
  number  = {4},
  pages   = {814--827}
}

  \newpage

  \section{Supplement. Additional properties \& characterizations}\label[appendix]{app:supplement}

  We first discuss operations preserving the order.

  \begin{proposition}\label{prop:aggregation} Suppose \(X\succeq_{\mathsf{DTP}} Y\), and let \(W\) be independent of each. Then, \(X+W\succeq_{\mathsf{DTP}} Y+W\) and \(X\vee W\succeq_{\mathsf{DTP}} Y\vee W\). Moreover, for every \(r\in\R^n\), \(\left((X_i-r_i)_+\right)_i\succeq_{\mathsf{DTP}}\left((Y_i-r_i)_+\right)_i\).
  \end{proposition}

  \begin{proof} Take \(\alpha\in\R^n\), \(\lambda\in\R_+^n\), and a vector \(w\). Set \(\beta_i=\alpha_i+\lambda_iw_i\). Since \(X\succeq_{\mathsf{DTP}} Y\),
  \[ M_{X+w}(\alpha,\lambda) =M_X(\beta,\lambda) \geq M_Y(\beta,\lambda) =M_{Y+w}(\alpha,\lambda). \]
  Because \(W\) is independent of \(X\) and \(Y\), integrating this inequality with respect to the distribution of \(W\) produces \(M_{X+W}(\alpha,\lambda)\geq M_{Y+W}(\alpha,\lambda)\), i.e., \(X+W\succeq_{\mathsf{DTP}} Y+W\).

  Set \(c=\max\{0,\alpha_i+\lambda_iw_i\colon i=1,\ldots,n\}\). Since \(\lambda_i\geq0\), \(\alpha_i+\lambda_i\max\{X_i,w_i\}=\max\{\alpha_i+\lambda_iX_i,\alpha_i+\lambda_iw_i\}\). Accordingly,
  \[ \begin{aligned} &\max\{0,\alpha_i+\lambda_i\max\{X_i,w_i\}\colon i=1,\ldots,n\}\\ &\qquad=\max\{c,\alpha_i+\lambda_iX_i\colon i=1,\ldots,n\} =c+\max\{0,\alpha_i-c+\lambda_iX_i\colon i=1,\ldots,n\}. \end{aligned} \]
  Consequently, \(M_{X\vee w}(\alpha,\lambda)=c+M_X(\alpha-c\1,\lambda)\geq c+M_Y(\alpha-c\1,\lambda)=M_{Y\vee w}(\alpha,\lambda)\). Independence again allows us to integrate with respect to the distribution of \(W\), which delivers \(X\vee W\succeq_{\mathsf{DTP}} Y\vee W\).

  Finally, plugging \(W=r\) into \(X\vee W\succeq_{\mathsf{DTP}} Y\vee W\) yields \(X\vee r\succeq_{\mathsf{DTP}} Y\vee r\); \(X+W\succeq_{\mathsf{DTP}} Y+W\) then permits us to subtract the vector \(r\); and, finally, we use \((X\vee r)-r=\left((X_i-r_i)_+\right)_i\).
  \end{proof}

  Let \(X,Y\in\R^2\) have identical marginals. Fix thresholds \(r,s\in\R\), and write \(U\coloneqq(X_1-r)_+\), \(V\coloneqq(X_2-s)_+\), \(\widetilde U\coloneqq(Y_1-r)_+\), and \(\widetilde V\coloneqq(Y_2-s)_+\). Also write \(m_1\coloneqq\E U=\E\widetilde U\), \(m_2\coloneqq\E V=\E\widetilde V\), and \(m\coloneqq m_1+m_2\). Whenever \(m>0\), define a law \(\nu\) on \([0,1]\) by \(\nu(A) \coloneqq \frac{1}{m} \E\left[ (U+V)\1_{\{U/(U+V)\in A\}} \right]\) for every Borel \(A\subseteq[0,1]\).\footnote{When \(U=V=0\), set the ratio \(U/(U+V)\) equal to zero.} Let \(\widetilde\nu\) be the law obtained by replacing \(U,V\) with \(\widetilde U,\widetilde V\).

  \begin{proposition}
  \label{prop:relative-shares}
  Let \(X,Y\in\R^2\) have identical marginals. Then, \(X\succeq_{\mathsf{DTP}} Y\) if and only if \(\nu\geq_{\mathrm{cx}}\widetilde\nu\) for every \(r,s\in\R\) with \(m>0\).
  \end{proposition}

  \begin{proof}
  Fix \(r,s\) with \(m>0\). The laws \(\nu,\widetilde\nu\) both have mean \(m_1/m\). For \(t\in[0,1]\), \[m\int_{[0,1]}(z-t)_+ \nu(dz) =\E[((1-t)U-tV)_+] =\E\max\{(1-t)U,tV\}-t m_2,\] and also for \(\widetilde\nu\). For \(t\geq1\), both integrals \(\int(z-t)_+ \nu(dz) = \int(z-t)_+ \widetilde\nu(dz) = 0\) are zero. For \(t\leq0\), both integrals equal \(m_1/m-t\), because \(\nu\) and \(\widetilde\nu\) have mean \(m_1/m\). Every pair \(a,b\geq0\) with \(a+b>0\) can be written as \((a+b)(1-t,t)\), where \(t=b/(a+b)\). Hence, \(\nu\geq_{\mathrm{cx}}\widetilde\nu\) if and only if \(\E\max\{aU,bV\}\geq\E\max\{a\widetilde U,b\widetilde V\}\) for every \(a,b\geq0\). This is precisely \(X\succeq_{\mathsf{DTP}} Y\), by \eqref{eq:max-min-difference-identities} and the common marginals. If \(m=0\), then \(U,V,\widetilde U,\widetilde V\) are nonnegative with expectation zero, so each vanishes a.s. and the comparisons hold with equality.
  \end{proof}

  Let \(U=(U_1,U_2)\) and \(V=(V_1,V_2)\) have uniform marginals on \((0,1)\), with copulas \(C,D\).\footnote{That is to say, \(C(u,v)=\mathbb{P}(U_1\leq u,U_2\leq v)\) and \(D(u,v)=\mathbb{P}(V_1\leq u,V_2\leq v)\).} If two random vectors have these copulas and common marginal CDFs \(F_1,F_2\), then the equivalence between \conditionref{cond:max-icx-i} and \conditionref{cond:max-icx-iii} in \Cref{prop:max-icx} becomes
  \begin{equation} \label{eq:copula-ray-order} \int_0^\infty \left[ C\left(F_1(x+tv_1),F_2(y+tv_2)\right) -D\left(F_1(x+tv_1),F_2(y+tv_2)\right) \right] dt\leq0 \end{equation}
  for every \(x,y\in\R\) and \(v_1,v_2>0\).

  Let \(\mathcal Q\) consist of the increasing measurable functions \(q\colon(0,1)\to(-\infty,1]\) such that \(\int_0^1|q(u)| du<\infty\) and \(\int_0^1q(u) du=0\).

  \begin{theorem}
  \label{thm:copula-robustness}
  The following are equivalent:
  \begin{enumerate}[nosep,noitemsep,label=(\roman*)]
  \item\label{cond:copula-robustness-i} \(C(u,v)\leq D(u,v)\) for every \((u,v)\in[0,1]^2\).
  \item\label{cond:copula-robustness-ii} For every \(q_1,q_2\in\mathcal Q\), \(\left(q_1(U_1),q_2(U_2)\right)\succeq_{\mathsf{DTP}}\left(q_1(V_1),q_2(V_2)\right)\).
  \item\label{cond:copula-robustness-iii} For every \(q_1,q_2\in\mathcal Q\) taking only two values and every \(a,b\geq0\), \[\E\max\{0,a q_1(U_1),b q_2(U_2)\} \geq \E\max\{0,a q_1(V_1),b q_2(V_2)\}.\]
  \end{enumerate}
  \end{theorem}

  \begin{proof}
  Suppose \conditionref{cond:copula-robustness-i} holds, and fix \(q_1,q_2\in\mathcal Q\). Let \(F_i(x)=\mathbb{P}(q_i(U_i)\leq x)\), which is also the CDF of \(q_i(V_i)\). Since \(q_i\) is increasing, \(\{q_i(U_i)\leq x\}=\{U_i\leq F_i(x)\}\) a.s., and so
  \[ \begin{aligned} \mathbb{P}(q_1(U_1)\leq x,q_2(U_2)\leq y) &=C(F_1(x),F_2(y))\\ &\leq D(F_1(x),F_2(y)) =\mathbb{P}(q_1(V_1)\leq x,q_2(V_2)\leq y). \end{aligned} \]
  The equivalence between \conditionref{cond:max-icx-i} and \conditionref{cond:max-icx-iii} in \Cref{prop:max-icx} implies \conditionref{cond:copula-robustness-ii}. Setting \(\alpha=(0,0)\) and \(\lambda=(a,b)\) in the definition of the DTP order proves \conditionref{cond:copula-robustness-iii}.

  Conversely, suppose \conditionref{cond:copula-robustness-iii} holds. Fix \(u,v\in(0,1)\), and choose \(q_u(t)\coloneqq\1_{\{t>u\}}-(1-u)\) and \(q_v(t)\coloneqq\1_{\{t>v\}}-(1-v)\). \(q_u\) takes the two values \(-(1-u)\) and \(u\), is increasing, and has mean zero. Thus, \(q_u\in\mathcal Q\), and analogously for \(q_v\). With \(a=1/u\) and \(b=1/v\), \(\max\left\{0,\frac{q_u(U_1)}{u},\frac{q_v(U_2)}{v}\right\} =\1_{\{U_1>u\ \text{or}\ U_2>v\}}\). Its expectation is \(1-C(u,v)\), whereas the corresponding expectation for \(V\) is \(1-D(u,v)\). \conditionref{cond:copula-robustness-iii} therefore implies \(C(u,v)\leq D(u,v)\). Moreover, \(C(0,v)=D(0,v)=0\) and \(C(1,v)=D(1,v)=v\), analogously when the second argument is zero or one.\end{proof}

  \subsection{Posterior representation}

  Now fix a prior \(\pi\) with strictly positive probability on every state. Under \(P\), the unconditional probability of signal \(s\) is \(m(s)\coloneqq\sum_\theta\pi_\theta p_\theta(s)\). Discard signals with \(m(s)=0\), and for the remaining signals, the posterior probability of state \(\theta\) is \(z_\theta(s)\coloneqq\pi_\theta p_\theta(s)/m(s)\). Under \(Q\), use \(\widetilde m\) and \(\widetilde z\), again discarding signals with zero unconditional probability. For \(s\in S\) and \(t\in T\), write \(z_i(s)\coloneqq(z_{id}(s))_{d\in D_i}\in[0,1]^{D_i}\) and \(\widetilde z_i(t)\coloneqq(\widetilde z_{id}(t))_{d\in D_i} \in [0,1]^{D_i}\) for the vectors of posterior probabilities of the states \((i,d)\), \(d\in D_i\), under \(P\) and \(Q\), respectively.

  \begin{proposition}\label{prop:prior} For any full-support prior, \(P\succeq_{\Phi} Q\) if and only if
  \[ \E_m\max\{0,a_i z_0-b_i\cdot z_i\colon i=1,\ldots,n\} \geq \E_{\widetilde m}\max\{0,a_i\widetilde z_0-b_i\cdot\widetilde z_i \colon i=1,\ldots,n\} \]
  for every \(a,b\geq0\). The comparison for one full-support prior is equivalent to the comparison for every full-support prior.
  \end{proposition}

  \begin{proof}
  For every \(s\in S\),
  \[\begin{aligned}&m(s)\max\{0, \max_i\left[a_i z_0(s)-b_i\cdot z_i(s)\right]\}\\[-2pt]&\qquad =\max\left\{0,\max_i\left[(a_i\pi_0)p_0(s)-\sum_{d\in D_i}(b_{id}\pi_{id})p_{id}(s)\right]\right\}.\end{aligned}\]
  Summing this over \(s\in S\) produces \[\E_m\max\{0,a_i z_0-b_i\cdot z_i\colon i=1,\ldots,n\} = \Phi_P\left(\pi_0a,\left((\pi_{id}b_{id})_{d\in D_i}\right)_{i=1}^n\right),\] and since \(\pi_0,\pi_{id}>0\), the coefficients on the right-hand side range over all nonnegative vectors as \(a,b\) do. Likewise for \(Q\), which proves both claims.
  \end{proof}

  \begin{lemma}\label{lem:two-row} Let \(A\) and \(D\) be nonnegative matrices with two rows and finitely many columns. The following are equivalent:
  \begin{enumerate}[nosep,noitemsep,label=(\roman*)]
  \item\label{cond:two-row-i} \(\sum_s\max\{uA_{1s},vA_{2s}\}\geq\sum_t\max\{uD_{1t},vD_{2t}\}\) for every \(u,v\geq0\).
  \item\label{cond:two-row-ii} There is a row-stochastic matrix \(K\) such that \(AK\geq D\).
  \end{enumerate}
  \end{lemma}

  \begin{proof}
  Under \conditionref{cond:two-row-ii}, monotonicity, convexity, and positive homogeneity of the maximum imply
  \[ \sum_t\max\{uD_{1t},vD_{2t}\} \leq\sum_t\sum_sK_{st}\max\{uA_{1s},vA_{2s}\} =\sum_s\max\{uA_{1s},vA_{2s}\}. \]

  For the converse, let \(\mathcal C=\{AK-R\colon K\text{ is row-stochastic},\ R\geq0\}\). This set is closed and convex because the possible \(AK\) form a compact convex set, and its support function is finite exactly for matrices \(Q\geq0\), and in those directions it equals
  \[ h_{\mathcal C}(Q)\coloneqq \sup_{C\in\mathcal C}\sum_t Q_{\cdot t}\cdot C_{\cdot t} =\sum_s f(A_{\cdot s}), \qquad \text{where}\qquad f(x,y)\coloneqq\max_t\{Q_{1t}x+Q_{2t}y\}. \]
  For \(Q\geq0\) and \(K\), the maximum of \(\sum_t Q_{\cdot t}\cdot(AK-R)_{\cdot t}\) over \(R\geq0\) is attained at \(R=0\). For each \(s\), the maximum of \(\sum_t K_{st}(Q_{\cdot t}\cdot A_{\cdot s})\) over \(K_{st}\geq0\) with \(\sum_t K_{st}=1\) is \(f(A_{\cdot s})\). Consequently, \(h_{\mathcal C}(Q)=\sum_s f(A_{\cdot s})\). \(g(r) \coloneqq f(r,1)\) is convex, increasing, and piecewise affine on \(\R_+\). Let \(t_j>0\) be the points where the slope of \(g\) changes, let \(e_j\geq0\) be the increase in the slope at \(t_j\), and let \(c\geq0\) be its initial slope. Accordingly, \(g(r)=g(0)+cr+\sum_j e_j(r-t_j)_+\). Its final affine piece has nonnegative intercept \(d=g(0)-\sum_j e_jt_j\), because that piece is one of the affine functions defining \(g\). Positive homogeneity of \(f\) and continuity of \(f\) on \(\R_+^2\) yield
  \begin{equation} \label{eq:planar-support} f(x,y)=cx+dy+\sum_j e_j\max\{x,t_jy\}, \qquad (c,d,e_j\geq0). \end{equation}
  Applying \conditionref{cond:two-row-i} to the terms in \eqref{eq:planar-support} produces
  \[ \sum_t Q_{\cdot t}\cdot D_{\cdot t} \leq\sum_t f(D_{\cdot t}) \leq\sum_s f(A_{\cdot s}) =h_{\mathcal C}(Q) \qquad (Q\geq0). \]
  Since \(\mathcal C\) is closed and convex, its support-function characterization \citep[Corollary~13.1.1]{rockafellar1970} implies \(D\in\mathcal C\). Hence, \(AK\geq D\) for some row-stochastic \(K\).\end{proof}

  When each row of \(A\) and \(D\) sums to one, row-stochasticity of \(K\) makes \(AK\geq D\) equivalent to \(AK=D\). The lemma then specializes to the comparison of binary experiments in \citet{blackwell1953}.

  Fix \(b_i\in\R_+^{D_i}\) and \(r_i\in\R\) for \(i=1,2\). Suppose \(p_0(s)>0\) for every \(s\in S\) and \(q_0(t)>0\) for every \(t\in T\), and define
  \[ A(i,s)\coloneqq p_0(s)(b_i\cdot X_i(s)-r_i)_+, \qquad \text{\&} \qquad D(i,t)\coloneqq q_0(t)(b_i\cdot Y_i(t)-r_i)_+. \]

  \begin{proposition}\label{prop:filtered-matrix} For \(n=2\), \(P\succeq_{\Phi} Q\) if and only if, for every choice of \(b,r\), there is a row-stochastic matrix \(K\) such that \(AK\geq D\).
  \end{proposition}

  \begin{proof}
  For every \(u,v\geq0\),
  \[ \sum_s\max\{uA(1,s),vA(2,s)\} =\E\max\{0,u(b_1\cdot X_1-r_1),v(b_2\cdot X_2-r_2)\}. \]
  The order compares this expression with its counterpart under \(Q\). \Cref{lem:two-row} proves necessity. Conversely, set \(u=v=1\), \(b_i=\lambda_i\), and \(r_i=-\alpha_i\). \(AK\geq D\) then implies \(M_X(\alpha,\lambda)\geq M_Y(\alpha,\lambda)\) for every \(\alpha,\lambda\) in \eqref{eq:block-max-transform}.
  \end{proof}

  \subsection{Supplementary information}\label{sec:robust}

  We now identify the order obtained by requiring comparisons to survive every addition of information. Let \(R\) be a finite, conditionally independent experiment on the same states, with signal probabilities \(r_\theta\). The product experiment \(P\otimes R\) has the set of signals \(S\times U\) and conditional probabilities \(p_\theta(s)r_\theta(u)\).

  For \(w\in\mathcal W_P\), write \(g^P_{id}(w)\coloneqq P_0w_i-P_{id}w_i\) and \(g^P(w)\coloneqq(g^P_{id}(w))_{i,d}\), and suppress the superscript when the experiment is clear. Define
  \[
  \mathcal I_P\coloneqq \left\{c\in\R_+^n\colon \exists w\in\mathcal W_P,\ g^P_{id}(w)\geq c_i \text{ for every }i\text{ and }d\in D_i\right\}
  \]
  and
  \[
  c_P(c)\coloneqq \min\left\{P_0\sum_iw_i\colon w\in\mathcal W_P,\ g^P_{id}(w)\geq c_i \text{ for every }i\text{ and }d\in D_i\right\},
  \]
  with value \(+\infty\) when \(c\notin\mathcal I_P\). This value equals \(C_P(k)\) when \(k_{i0}=c_i\) and \(k_i=0\) for every \(i\).

  For \(\mu\in\R_+^n\), let \(\Lambda(\mu)\) be the set of vectors \(\lambda=(\lambda_i)_{i\in I}\) with \(\lambda_i\in\R_+^{D_i}\) and \(\lambda_i\cdot\1=\mu_i\) for every \(i\). Such a vector divides the weight \(\mu_i\) among agent \(i\)'s deviations.

  \begin{lemma}\label{lem:effort-support} \(\mathcal I_P\) is compact, convex, and downward closed in \(\R_+^n\). For every \(\mu\in\R_+^n\),
  \begin{equation} \max_{c\in\mathcal I_P}\mu\cdot c =B\min_{\lambda\in\Lambda(\mu)}\sum_s\max\left\{0,\lambda_i\cdot\left(p_0(s)\1-p_i(s)\right)\colon i\in I\right\}.\label{eq:effort-support} \end{equation}
  \end{lemma}

  \begin{proof}
  The set of pairs \((c,w)\) with \(w\in\mathcal W_P\), \(c\geq0\), and \(g_{id}(w)\geq c_i\) for every \(i\) and \(d\) is closed and convex. It is bounded because \(\mathcal W_P\) is bounded and \(c_i\leq g_{id}(w)\leq P_0w_i\leq B\). Its projection onto the cost coordinates is \(\mathcal I_P\), which is thus compact and convex. The set \(\mathcal I_P\) is downward closed because the same contract that implements \(c\) implements every \(c'\) with \(0\leq c'\leq c\).

  Take \(\lambda=(\lambda_i)_{i\in I}\) with \(\lambda_i\in\R_+^{D_i}\). The coefficient of \(w_i(s)\) in \(\lambda\cdot g(w)\) is \(\lambda_i\cdot(p_0(s)\1-p_i(s))\). A contract that pays \(B\) at each signal to an agent with the largest strictly positive coefficient, and nothing when no coefficient is strictly positive, thus maximizes \(\lambda\cdot g(w)\), and
  \begin{equation} \label{eq:gain-support} \max_{w\in\mathcal W_P}\lambda\cdot g(w) =B\sum_s\max\left\{0,\lambda_i\cdot\left(p_0(s)\1-p_i(s)\right)\colon i\in I\right\}. \end{equation}

  Fix \(\mu\in\R_+^n\). If \(w\) implements \(c\in\mathcal I_P\) and \(\lambda\in\Lambda(\mu)\), then \(\mu\cdot c=\sum_i\sum_{d}\lambda_{id}c_i\leq\lambda\cdot g(w)\). By \eqref{eq:gain-support}, the left-hand side of \eqref{eq:effort-support} is at most the right-hand side.

  For the reverse inequality, observe that \(\min_{\lambda\in\Lambda(\mu)}\lambda\cdot g(w)=\sum_i\mu_i\min_{d\in D_i}g_{id}(w)\) for every contract \(w\). The function \((w,\lambda)\mapsto\lambda\cdot g(w)\) is bilinear, and \(\mathcal W_P\) and \(\Lambda(\mu)\) are compact convex polyhedra. The minimax theorem \citep[Corollary~37.6.2]{rockafellar1970} and \eqref{eq:gain-support} produce
  \[ \max_{w\in\mathcal W_P}\sum_i\mu_i\min_{d\in D_i}g_{id}(w) =\min_{\lambda\in\Lambda(\mu)}\max_{w\in\mathcal W_P}\lambda\cdot g(w), \]
  the right-hand side of which is the right-hand side of \eqref{eq:effort-support}. Let \(\bar w\) attain the maximum on the left. Define \(w'\) by \(w_i'\coloneqq0\) for every agent with \(\min_dg_{id}(\bar w)<0\) and \(w_i'\coloneqq\bar w_i\) for every other agent. Then \(w'\in\mathcal W_P\). Since \(g_{id}\) depends only on agent \(i\)'s payments, \(\min_dg_{id}(w')=\max\{0,\min_dg_{id}(\bar w)\}\). The vector \(c\) with coordinates \(c_i\coloneqq\min_dg_{id}(w')\) therefore belongs to \(\mathcal I_P\), and \(\mu\cdot c\geq\sum_i\mu_i\min_dg_{id}(\bar w)\).
  \end{proof}

  Because \(\mathcal I_P\) and \(\mathcal I_Q\) are compact, convex, and downward closed, \Cref{lem:effort-support} implies that \(\mathcal I_Q\subseteq\mathcal I_P\) if and only if the right-hand side of \eqref{eq:effort-support} is weakly larger under \(P\) than under \(Q\) for every \(\mu\in\R_+^n\). For \(\lambda\in\Lambda(\mu)\) and \(\mu_i>0\), the vector \(\lambda_i/\mu_i\) is a probability distribution over agent \(i\)'s deviations, and \(\lambda_i\cdot(p_0(s)\1-p_i(s))=\mu_i\left(p_0(s)-\sum_d(\lambda_{id}/\mu_i)p_{id}(s)\right)\). Thus, \Cref{lem:effort-support} reduces inclusion of the implementable-cost sets to comparisons that minimize, for each \(\mu\), over one mixed deviation for each agent.

  \begin{lemma}\label{lem:product} If \(P\succeq_\Phi Q\), then \(P\otimes R\succeq_\Phi Q\otimes R\) for every \(R\). If \(P_j\succeq_\Phi Q_j\) for \(j=1,\ldots,k\), then \(\bigotimes_{j=1}^k P_j\succeq_\Phi\bigotimes_{j=1}^k Q_j\).
  \end{lemma}

  \begin{proof}[Proof of \Cref{lem:product}]
  Fix \(a,b\geq0\). For each \(u\in U\), apply \(P\succeq_\Phi Q\) with coefficients \(a_i^u\coloneqq a_i r_0(u)\) and \(b_{id}^u\coloneqq b_{id}r_{id}(u)\), which are nonnegative. Summing the resulting inequalities over \(u\) produces \(\Phi_{P\otimes R}(a,b)\geq\Phi_{Q\otimes R}(a,b)\), which proves the first assertion. Applying that assertion to one factor at a time proves the second.
  \end{proof}

  \begin{proposition}\label{prop:robust-implementation} Fix \(B>0\). The following are equivalent:
  \begin{enumerate}[nosep,noitemsep,label=(\roman*)]
  \item\label{cond:robust-implementation-i} \(P\succeq_{\Phi} Q\).
  \item\label{cond:robust-implementation-ii} \(\mathcal I_{Q\otimes R}\subseteq\mathcal I_{P\otimes R}\) for every common conditionally independent experiment \(R\).
  \item\label{cond:robust-implementation-iii} \(c_{P\otimes R}(c)\leq c_{Q\otimes R}(c)\) for every such \(R\) and every \(c\geq0\).
  \end{enumerate}
  In \conditionref{cond:robust-implementation-ii} and \conditionref{cond:robust-implementation-iii}, it suffices to consider experiments \(R\) with three signal realizations. It also suffices to consider three-signal experiments that assign positive probability to every signal in every state.
  \end{proposition}

  \begin{proof}[Proof of \Cref{prop:robust-implementation}] \Cref{lem:product} and \Cref{thm:core} yield \conditionref{cond:robust-implementation-i} \(\implies\) \conditionref{cond:robust-implementation-iii}. Every contract has finite expected payment, so \conditionref{cond:robust-implementation-iii} implies \conditionref{cond:robust-implementation-ii}.

  Suppose \conditionref{cond:robust-implementation-ii} holds for three-signal supplementary experiments. Set \(m\coloneqq\sum_i|D_i|\). Fix a coefficient vector \(a,b\geq0\) in \eqref{eq:density-transform}. We show that \(\Phi_P(a,b)\geq\Phi_Q(a,b)\). Without loss of generality, suppose \(a_i>0\) for every \(i\).

  \emph{Step 1: a contract under \(Q\).} Let \(\chi_i(t)\coloneqq a_iq_0(t)-b_i\cdot q_i(t)\). Let \(\omega\colon T\to B\Delta\) pay \(B\) at each signal \(t\) to the agent with the lowest index among those attaining \(\max_j\chi_j(t)\), provided this maximum is strictly positive, and pay nothing otherwise. Then \(\sum_t\sum_i\omega_i(t)\chi_i(t)=B\Phi_Q(a,b)\). Suppose \(\omega_i\neq0\). Agent \(i\) is paid only at signals with \(\chi_i(t)>0\), and at such signals \(q_0(t)>0\). Hence, \(Q_0\omega_i>0\) and
  \[ a_iQ_0\omega_i-\sum_{d\in D_i}b_{id}Q_{id}\omega_i=\sum_t\omega_i(t)\chi_i(t)>0. \]
  For such an agent, let \(\beta_{id}\coloneqq b_{id}Q_{id}\omega_i/Q_0\omega_i\) and \(\sigma_i\coloneqq\sum_d\beta_{id}\), so that \(\sigma_i<a_i\), and let \(Z_i\coloneqq\{d\in D_i\colon b_{id}>0\text{ and }\beta_{id}=0\}\).

  \emph{Step 2: dividing \(a_i\) among the deviations.} Fix \(\varepsilon>0\) such that \(\varepsilon|Z_i|<a_i-\sigma_i\) for every agent with \(\omega_i\neq0\). For an agent with \(\omega_i\neq0\) and \(\sigma_i>0\), set
  \[ \lambda_{id}\coloneqq \begin{cases} \beta_{id}\left(a_i-\varepsilon|Z_i|\right)/\sigma_i,&\beta_{id}>0,\\ \varepsilon,&d\in Z_i,\\ 0,&b_{id}=0. \end{cases} \]
  For every other agent, set \(\lambda_{id}\coloneqq a_i/|D_i|\). In each case \(\lambda_i\cdot\1=a_i\), and \(\lambda_{id}=0\) only if \(b_{id}=0\). Let \(\theta_{id}\coloneqq b_{id}/\lambda_{id}\) if \(\lambda_{id}>0\) and \(\theta_{id}\coloneqq0\) otherwise, so that \(\lambda_{id}\theta_{id}=b_{id}\).

  \emph{Step 3: the supplementary experiment.} Choose \(\delta\in(0,1)\) so that \(\delta\theta_{id}\leq1\) for every \(i\) and \(d\). Construct an experiment \(R\) with outcomes \(*,0,1\) and probabilities
  \begin{equation} \begin{array}{c|ccc} & * & 0 & 1\\ \hline 0 & \delta & 1-\delta & 0\\ (i,d) & \delta\theta_{id} & 0 & 1-\delta\theta_{id} . \end{array}\label{eq:auxiliary} \end{equation}
  Let \(X\) stand for \(P\) or \(Q\), with probabilities \(x_\theta\). The coefficient of \(w_i(s,u)\) in \(\lambda\cdot g^{X\otimes R}(w)\) is \(\sum_d\lambda_{id}\left(x_0(s)r_0(u)-x_{id}(s)r_{id}(u)\right)\). At outcome \(*\) it equals \(\delta\left(a_ix_0(s)-b_i\cdot x_i(s)\right)\). At outcome \(0\) it equals \((1-\delta)a_ix_0(s)\). At outcome \(1\) it is nonpositive. By \eqref{eq:gain-support},
  \begin{equation} \max_{w\in\mathcal W_{X\otimes R}}\lambda\cdot g^{X\otimes R}(w) =B\left\{\delta\Phi_X(a,b)+(1-\delta)\max_i a_i\right\}.\label{eq:auxiliary-identity} \end{equation}

  \emph{Step 4: a cost vector in \(\mathcal I_{Q\otimes R}\).} Let \(j\) be an agent with the largest \(a_i\). Define a contract \(w\) under \(Q\otimes R\) as follows. At \((t,*)\) it pays \(\omega(t)\). At \((t,0)\) it pays \(B\) to agent \(j\). At \((t,1)\) it pays nothing. This contract attains the maximum in \eqref{eq:auxiliary-identity} for \(X=Q\). Since \(r_{id}(0)=0\),
  \[ g^{Q\otimes R}_{id}(w)=\delta\left(Q_0\omega_i-\theta_{id}Q_{id}\omega_i\right)+(1-\delta)B\1_{\{i=j\}}. \]
  If \(\omega_i\neq0\), \(\sigma_i>0\), and \(\beta_{id}>0\), then \(\theta_{id}Q_{id}\omega_i=\beta_{id}Q_0\omega_i/\lambda_{id}=\sigma_iQ_0\omega_i/(a_i-\varepsilon|Z_i|)\), which is the same for every such \(d\). In every other case \(b_{id}Q_{id}\omega_i=0\), and so \(\theta_{id}Q_{id}\omega_i=0\). Let
  \[ \kappa_i\coloneqq \begin{cases} Q_0\omega_i\left(1-\dfrac{\sigma_i}{a_i-\varepsilon|Z_i|}\right),&\omega_i\neq0\text{ and }\sigma_i>0,\\[8pt] Q_0\omega_i,&\text{otherwise,} \end{cases} \]
  and let \(c_i\coloneqq\delta\kappa_i+(1-\delta)B\1_{\{i=j\}}\). Then \(c\geq0\), and \(g^{Q\otimes R}_{id}(w)\geq c_i\) for every \(i\) and \(d\), so \(c\in\mathcal I_{Q\otimes R}\). The difference \(g^{Q\otimes R}_{id}(w)-c_i\) lies between zero and \(\delta B\). It is zero unless \(\omega_i\neq0\), \(\sigma_i>0\), and \(\beta_{id}=0\). In that case either \(d\in Z_i\) and \(\lambda_{id}=\varepsilon\), or \(b_{id}=0\) and \(\lambda_{id}=0\). Since \(\lambda_i\cdot\1=a_i\), these observations and \eqref{eq:auxiliary-identity} produce
  \begin{equation} \label{eq:robust-loss} \begin{aligned} a\cdot c&=\lambda\cdot g^{Q\otimes R}(w)-\sum_i\sum_{d\in D_i}\lambda_{id}\left(g^{Q\otimes R}_{id}(w)-c_i\right)\\ &\geq B\left\{\delta\Phi_Q(a,b)+(1-\delta)\max_ia_i\right\}-\varepsilon\delta Bm. \end{aligned} \end{equation}

  \emph{Step 5: the comparison.} By \conditionref{cond:robust-implementation-ii}, \(c\in\mathcal I_{P\otimes R}\), so some \(v\in\mathcal W_{P\otimes R}\) satisfies \(g^{P\otimes R}_{id}(v)\geq c_i\) for every \(i\) and \(d\). Then \(\lambda\cdot g^{P\otimes R}(v)\geq a\cdot c\), and \eqref{eq:auxiliary-identity} for \(X=P\) and \eqref{eq:robust-loss} imply
  \[ \delta\Phi_P(a,b)+(1-\delta)\max_ia_i\geq\delta\Phi_Q(a,b)+(1-\delta)\max_ia_i-\varepsilon\delta m. \]
  Thus, \(\Phi_P(a,b)\geq\Phi_Q(a,b)-\varepsilon m\). Since \(\varepsilon\) can be arbitrarily small, \(\Phi_P(a,b)\geq\Phi_Q(a,b)\). If \(Z_i=\varnothing\) for every agent with \(\omega_i\neq0\), the last term in \eqref{eq:robust-loss} is zero and one experiment \(R\) suffices, which is the case, for example, when \(Q\) assigns strictly positive probability to every signal in every state. With one deviation per agent, \(\lambda=a\) and \(\theta_i=b_i/a_i\).

  To make the probabilities strictly positive, suppose that \(\Phi_P(a,b)<\Phi_Q(a,b)\), and choose \(\varepsilon\) in Step 2 so that \(\varepsilon m<\Phi_Q(a,b)-\Phi_P(a,b)\). By \eqref{eq:robust-loss}, \Cref{lem:effort-support} with \(\mu=a\), and \eqref{eq:auxiliary-identity},
  \[ \max_{c'\in\mathcal I_{Q\otimes R}}a\cdot c' \geq a\cdot c >B\left\{\delta\Phi_P(a,b)+(1-\delta)\max_ia_i\right\} \geq\max_{c'\in\mathcal I_{P\otimes R}}a\cdot c'. \]
  The last inequality holds because \(\lambda\in\Lambda(a)\). For \(\eta>0\), let \(R^\eta\) be the experiment obtained by replacing each row \(r_\theta\) in \eqref{eq:auxiliary} by \((1-\eta)r_\theta+\eta(1/3,1/3,1/3)\). For \(X=P,Q\), the expression minimized in \eqref{eq:effort-support} for \(X\otimes R^\eta\), with \(\mu=a\), is jointly continuous in \(\lambda\) and the conditional probabilities of \(R^\eta\). The set \(\Lambda(a)\) is compact and independent of those probabilities, so the minimum in \eqref{eq:effort-support}, and hence \(\max_{c\in\mathcal I_{X\otimes R^\eta}}a\cdot c\), is continuous in \(\eta\). Therefore, for all sufficiently small \(\eta>0\), \(\max_{c'\in\mathcal I_{Q\otimes R^\eta}}a\cdot c'>\max_{c'\in\mathcal I_{P\otimes R^\eta}}a\cdot c'\) and so \(\mathcal I_{Q\otimes R^\eta}\not\subseteq\mathcal I_{P\otimes R^\eta}\). Comparisons for positive three-signal experiments thus suffice. Once \conditionref{cond:robust-implementation-i} holds, the first part of the proof establishes \conditionref{cond:robust-implementation-ii} and \conditionref{cond:robust-implementation-iii} for every \(R\).
  \end{proof}
  With one agent, \Cref{lem:effort-support} reveals that the largest \(c_1\) for which the target action is implementable is \(B\min_\sigma\mathrm{TV}\left(p_0,\sum_{d\in D_1}\sigma_dp_{1d}\right)\), where \(\sigma\) ranges over the probability vectors on \(D_1\) and \(\mathrm{TV}(p,q)\coloneqq\frac12\sum_s|p(s)-q(s)|\). This maximum is \(B\) times the total-variation distance from the target distribution to the nearest mixture of the distributions that the agent's deviations induce. With a single deviation it equals \(B\mathrm{TV}(p_0,p_1)\), and the order \(\succeq_\Phi\) is then the usual binary Blackwell order: \eqref{eq:density-transform} compares every weighted binary testing payoff.

  For \(\beta_i\in\R_+^{D_i}\), write \(X^\beta\coloneqq(\beta_1\cdot X_1,\beta_2\cdot X_2)\) and \(Y^\beta\coloneqq(\beta_1\cdot Y_1,\beta_2\cdot Y_2)\).

  \begin{corollary}\label{cor:fixed-marginal-economics}
  Fix \(B>0\). Let \(P,Q\) be experiments with \(I=\{1,2\}\), and suppose that \(P_0\) and \(Q_0\) have full support and \(X_i\stackrel d=Y_i\) for \(i=1,2\). The following  are equivalent:
  \begin{enumerate}[nosep,noitemsep,label=(\roman*)]
  \item\label{cond:fixed-marginal-economics-i} \(P\succeq_{\Phi} Q\).
  \item\label{cond:fixed-marginal-economics-ii} \(D(X^\beta;r,s)\geq_{\mathrm{cx}}D(Y^\beta;r,s)\) for every \(\beta_i\in\R_+^{D_i}\), \(r,s\in\R\), and \(a,b\geq0\).
  \item\label{cond:fixed-marginal-economics-iii} \(C_P(k)\leq C_Q(k)\) for every cost profile \(k\).
  \item\label{cond:fixed-marginal-economics-iv} \(\mathcal I_{Q\otimes R}\subseteq\mathcal I_{P\otimes R}\) for every finite experiment \(R\) on \(\Theta\) whose target-state distribution has full support.
  \item\label{cond:fixed-marginal-economics-v} \(c_{P\otimes R}(c)\leq c_{Q\otimes R}(c)\) for every \(c\in\R_+^2\) and every such \(R\).
  \end{enumerate}
  When each agent has one deviation, \conditionref{cond:fixed-marginal-economics-ii} reduces to \(D(X;r,s)\geq_{\mathrm{cx}}D(Y;r,s)\) for every \(r,s\in\R\) and \(a,b\geq0\).\end{corollary}
  \begin{proof}
  \conditionref{cond:fixed-marginal-economics-i} holds if and only if \(X^\beta\succeq_{\mathsf{DTP}}Y^\beta\) for every \(\beta_1,\beta_2\). Since \(X_i\stackrel d=Y_i\), \(X^\beta\) and \(Y^\beta\) have identical marginals, so \Cref{prop:fixed-marginal-characterizations} delivers \conditionref{cond:fixed-marginal-economics-i} \(\iff\) \conditionref{cond:fixed-marginal-economics-ii}. \Cref{thm:core} proves \conditionref{cond:fixed-marginal-economics-i} \(\iff\) \conditionref{cond:fixed-marginal-economics-iii}, and \Cref{prop:robust-implementation} proves \conditionref{cond:fixed-marginal-economics-i} \(\iff\) \conditionref{cond:fixed-marginal-economics-iv} \(\iff\) \conditionref{cond:fixed-marginal-economics-v}. 
  \end{proof}

  Appending the same experiment \(R\) preserves equality of the agent-specific likelihood-ratio laws. Indeed, if \(L_i=(L_{id})_{d\in D_i}\) is the vector of likelihood ratios under \(R\), the likelihood-ratio vectors under the two product experiments are \(\left((1-X_{id})L_{id}\right)_{d\in D_i}\) and \(\left((1-Y_{id})L_{id}\right)_{d\in D_i}\), which have the same law because \(X_i\stackrel d=Y_i\).

  As a special case, consider two agents with one deviation each and fixed marginal score laws of finite support. \Cref{prop:extremal-couplings} and \Cref{cor:fixed-marginal-economics} identify the best and worst monitoring experiments for these comparisons. The countermonotone coupling is best, and the comonotone coupling is worst. For three or more agents, \Cref{prop:extremal-couplings} shows that a best coupling need not exist.

  \section{Supplement. Gaussian \& lognormal vectors}\label[appendix]{sec:gausss}

  \subsection{Proof of \texorpdfstring{\Cref{prop:gaussian-vectors}}{prop}}
  We first prove a lemma:
  \begin{lemma}
  \label{lem:contrasts}
  Let \(X,Y\in\R^n\) be such that \(\E X=\E Y\). If \(X\succeq_{\mathsf{DTP}}Y\), then \(X_i\geq_{\mathrm{cx}}Y_i\) for every \(i\), and \(\lambda_iX_i-\lambda_jX_j\geq_{\mathrm{cx}}\lambda_iY_i-\lambda_jY_j\) for every \(i\neq j\) and \(\lambda_i,\lambda_j\geq0\).
  \end{lemma}

  \begin{proof}[Proof of \Cref{lem:contrasts}]
  Fix \(i\) and \(k\in\R\). Setting \(\lambda_i=1\), \(\alpha_i=-k\), and every other coefficient in \eqref{eq:max-transform} equal to zero yields \(\E(X_i-k)_+\geq\E(Y_i-k)_+\), and since \(\E X_i=\E Y_i\), \(X_i\geq_{\mathrm{cx}}Y_i\).

  Fix \(i\neq j\), \(\lambda_i,\lambda_j\geq0\), and \(k\in\R\). For \(t\geq0\), set \(\alpha_i=t\), \(\alpha_j=t+k\), and every coefficient with an index outside \(\{i,j\}\) equal to zero. Subtracting \(t\) from both sides of \(M_X(\alpha,\lambda)\geq M_Y(\alpha,\lambda)\) yields \(\E\max\{-t,\lambda_iX_i,k+\lambda_jX_j\}\geq\E\max\{-t,\lambda_iY_i,k+\lambda_jY_j\}\). The absolute value of the integrand on the left-hand side is at most \(\lambda_i|X_i|+\lambda_j|X_j|+|k|\), and as \(t\to\infty\), the integrand converges pointwise to
  \[ \max\{\lambda_iX_i,k+\lambda_jX_j\}=k+\lambda_jX_j+(\lambda_iX_i-\lambda_jX_j-k)_+. \]
  The same holds for \(Y\). The dominated convergence theorem and \(\E X_j=\E Y_j\) thus imply \(\E(\lambda_iX_i-\lambda_jX_j-k)_+\geq\E(\lambda_iY_i-\lambda_jY_j-k)_+\) for every \(k\in\R\). The two differences have the same mean, so \(\lambda_iX_i-\lambda_jX_j\geq_{\mathrm{cx}}\lambda_iY_i-\lambda_jY_j\).
  \end{proof}
  Now we complete the proof of the proposition:
  \begin{proof}[Proof of \Cref{prop:gaussian-vectors}]
  \conditionref{cond:gaussian-vectors-i} \(\implies\) \conditionref{cond:gaussian-vectors-ii}. The convex order implies a weakly larger second moment, and the variables compared in \Cref{lem:contrasts} have equal means.

  \conditionref{cond:gaussian-vectors-ii} \(\iff\) \conditionref{cond:gaussian-vectors-iii}. The first parts of the two statements coincide, so suppose \(\Omega_{ii}\geq0\) for every \(i\). For \(i\neq j\),
  \[\operatorname{Var}(\lambda_iX_i-\lambda_jX_j)-\operatorname{Var}(\lambda_iY_i-\lambda_jY_j) = \Omega_{ii}\lambda_i^2+\Omega_{jj}\lambda_j^2-2\Omega_{ij}\lambda_i\lambda_j.\]
  If \(\Omega_{ij}\leq\sqrt{\Omega_{ii}\Omega_{jj}}\), then completing the square shows that the right-hand side is at least \((\sqrt{\Omega_{ii}}\lambda_i-\sqrt{\Omega_{jj}}\lambda_j)^2\), which is nonnegative. Conversely, suppose the right-hand side is nonnegative for every \(\lambda_i,\lambda_j\geq0\). If \(\Omega_{ii}\Omega_{jj}>0\), choose \(\lambda_i=\sqrt{\Omega_{jj}}\) and \(\lambda_j=\sqrt{\Omega_{ii}}\). The resulting inequality is \(2\sqrt{\Omega_{ii}\Omega_{jj}} \left(\sqrt{\Omega_{ii}\Omega_{jj}}-\Omega_{ij}\right)\geq0\), so \(\Omega_{ij}\leq\sqrt{\Omega_{ii}\Omega_{jj}}\). If \(\Omega_{ii}=0\), set \(\lambda_j=1\) and let \(\lambda_i\to\infty\), producing \(\Omega_{ij}\leq0\). The same argument applies when \(\Omega_{jj}=0\).

  \medskip

  \noindent \conditionref{cond:gaussian-vectors-ii} \(\implies\) \conditionref{cond:gaussian-vectors-i}. Fix \(\alpha\in\R^n\) and \(\lambda\in\R_+^n\). Define Gaussian vectors \(Z,W\in\R^{n+1}\) by
  \[Z_0=W_0=0, \qquad Z_i=\alpha_i+\lambda_iX_i, \qquad\text{\&}\qquad W_i=\alpha_i+\lambda_iY_i \quad(i=1,\ldots,n).\]
  Since \(\E X=\E Y\), \(\E Z_i=\E W_i\) for every \(i=0,\ldots,n\). For every \(i\geq1\),
  \[\E(Z_i-Z_0)^2-\E(W_i-W_0)^2 = \lambda_i^2 \left[\operatorname{Var}(X_i)-\operatorname{Var}(Y_i)\right] \geq0.\]
  For distinct \(i,j\geq1\), using the equality of the corresponding means,
  \[\E(Z_i-Z_j)^2-\E(W_i-W_j)^2 = \operatorname{Var}(\lambda_iX_i-\lambda_jX_j) - \operatorname{Var}(\lambda_iY_i-\lambda_jY_j)\geq0.\]
  Appealing to the Sudakov-Fernique inequality, in the equal-mean form of \citet{vitale2000}, we obtain \(M_X(\alpha,\lambda) = \E\max_{0\leq i\leq n}Z_i \geq \E\max_{0\leq i\leq n}W_i = M_Y(\alpha,\lambda)\), and since \(\alpha\) and \(\lambda\) were arbitrary, \(X\succeq_{\mathsf{DTP}}Y\). \end{proof}

\subsection{Proof of \texorpdfstring{\Cref{prop:lognormal-vectors}}{the lognormal characterization}}
  \begin{proof}[Proof of \Cref{prop:lognormal-vectors}]
  Suppose \conditionref{cond:lognormal-vectors-iii} holds. Let \(Z\) be standard normal and independent of \(S'\). For each \(i\), set \(d_i=\sqrt{\Omega_{ii}}\) and \(\widehat S_i=S'_i\exp(d_iZ-d_i^2/2)\). Since \(\E[\widehat S\mid S']=S'\), \(\widehat S\succeq_{\mathsf{DTP}}S'\) and \(-\widehat S\succeq_{\mathsf{DTP}}-S'\). By construction, \(\log\widehat S_i\) and \(\log S_i\) have the same distribution for every \(i\), and for \(i\neq j\),
  \(\operatorname{Cov}(\log\widehat S_i,\log\widehat S_j)=\Lambda_{ij}+d_id_j\geq\Sigma_{ij}\).
  Applying Slepian's inequality \citep{slepian1962} to \(\log S\) and \(\log\widehat S\) and then to their negatives produces \(F_S\leq F_{\widehat S}\) and \(F_{-S}\leq F_{-\widehat S}\). Thus, \conditionref{cond:lognormal-vectors-i} follows from \Cref{prop:max-icx}.

  Conversely, suppose \conditionref{cond:lognormal-vectors-i} holds. By \Cref{lem:contrasts}, \(S_i\geq_{\mathrm{cx}}S'_i\) and \(S_i-bS_j\geq_{\mathrm{cx}}S'_i-bS'_j\) for every \(i\neq j\) and \(b>0\), since changing signs preserves the convex order. Since \(\E S_i^2=(\E S_i)^2\mathrm{e}^{\Sigma_{ii}}\) and likewise for \(S'_i\), \(S_i\geq_{\mathrm{cx}}S'_i\) implies implies \(\Omega_{ii}\geq0\).

  For \(x,y>0\), \(p\geq1\), and \(q>0\), substituting in \(u=by/x\): \[ \int_0^\infty b^{q-1}(x-by)_+^p db=x^{p+q}y^{-q}\int_0^1u^{q-1}(1-u)^p du.\]
  Since \(z\mapsto(z_+)^p\) is convex, \(\E(S_i-bS_j)_+^p\geq\E(S'_i-bS'_j)_+^p\). Integrating against \(b^{q-1} db\) and appealing to Tonelli's theorem yields \(\E[S_i^{p+q}S_j^{-q}]\geq\E[(S'_i)^{p+q}(S'_j)^{-q}]\).

  Fix \(a>c>0\) and take \(p=t(a-c)\), \(q=tc\) for \(t\) sufficiently large. Taking logs of the two expectations, dividing by \(t^2/2\), and letting \(t\to\infty\) yields
  \[\operatorname{Var}(a\log S_i-c\log S_j)\geq\operatorname{Var}(a\log S'_i-c\log S'_j),\]
  since \(\log\E\exp(tX)=t\E X+t^2\operatorname{Var}(X)/2\) for Gaussian \(X\). Interchanging \(i\) and \(j\) establishes the inequality for \(c>a>0\) and so for \(a,c\geq0\), since both variances are continuous in \((a,c)\). As in the proof of \Cref{prop:gaussian-vectors}, this is equivalent to \conditionref{cond:lognormal-vectors-iii}.
  \end{proof}

  \subsection{Proof of \texorpdfstring{\Cref{prop:gaussian}}{prop}}
  \begin{proof}[Proof of \Cref{prop:gaussian}]
  For sufficiency, fix \(a\in\R_+^n\) and \(b_i\in\R_+^{D_i}\), and define the convex function \(f(\ell)\coloneqq\max\{0,a_i-b_i\cdot\ell_i\colon i=1,\ldots,n\}\). Let \(D\) be the diagonal matrix with entries \(D_{id,id}=\Sigma_{id,id}-\Lambda_{id,id}\geq0\), and set \(C=\Lambda+D\). Take a positive vector \(R\), independent of \(H\), with \(\log R\sim N\left(-\tfrac12\operatorname{diag}D,D\right)\), and define \(\widehat H_{id}=H_{id}R_{id}\). Each coordinate of \(R\) has mean one, so \(\E[\widehat H\mid H]=H\), and so \(\E f(\widehat H)\geq\E f(H)\). Moreover, \(\log\widehat H\sim N\left(-\tfrac12\operatorname{diag}C,C\right)\). The matrices \(C\) and \(\Sigma\) have identical diagonal entries, and the off-diagonal entries of \(C\) equal those of \(\Lambda\).

  For distinct \(d,e\in D_i\), fixing every coordinate except \(\ell_{id}=x\) and \(\ell_{ie}=y\) leaves \(\max\{c,A-\beta x-\gamma y\}\), where \(c,\beta,\gamma\geq0\). This function is supermodular because \(t\mapsto\max\{c,t\}\) is convex. For \(i\ne j\), \(d\in D_i\), and \(e\in D_j\), fixing every coordinate except \(\ell_{id}=x\) and \(\ell_{je}=y\) leaves \(\max\{c,A-\beta x,B-\gamma y\}\), which is submodular. Since the exponential function is increasing, \(g(z)\coloneqq f((\mathrm{e}^{z_{id}})_{i,d})\) is supermodular in \((z_{id},z_{ie})\) for distinct \(d,e\in D_i\), and submodular in \((z_{id},z_{je})\) for \(i\ne j\). Moreover, \(g\) is continuous and bounded between zero and \(\max_i a_i\).

  Convolve \(g\) with a nonnegative smooth probability density supported in a ball of radius \(\varepsilon>0\), and denote the resulting function by \(g_\varepsilon\). Averaging translates preserves the supermodularity of \(g\) in \((z_{id},z_{ie})\), for distinct \(d,e\in D_i\), and its submodularity in \((z_{id},z_{je})\), for \(i\ne j\). Hence \(\partial_{id,ie}g_\varepsilon\geq0\) for distinct \(d,e\in D_i\), and \(\partial_{id,je}g_\varepsilon\leq0\) for \(i\ne j\). Since \(C\) and \(\Lambda\) have the same off-diagonal entries, the inequalities \(\Sigma_{id,ie}\geq\Lambda_{id,ie}\) for \(d\ne e\) and \(\Sigma_{id,je}\leq\Lambda_{id,je}\) for \(i\ne j\) produce \(\sum_{i,d,j,e} (\Sigma_{id,je}-C_{id,je})\partial_{id,je}g_\varepsilon(z)\geq0 \qquad\text{for every }z\). The terms indexed by \((i,d)=(j,e)\) are zero because \(C\) and \(\Sigma\) have the same diagonal. The function \(g_\varepsilon\) is smooth with bounded derivatives, and \(\log L\) and \(\log\widehat H\) have the same mean, so \citet[Corollary~3]{mueller2001} produces \(\E g_\varepsilon(\log L)\geq\E g_\varepsilon(\log\widehat H)\). Continuity of \(g\) implies \(g_\varepsilon\to g\) pointwise, and \(0\leq g_\varepsilon\leq\max_i a_i\). The bounded convergence theorem and \(\E f(\widehat H)\geq\E f(H)\) thus yield \(\E f(L)\geq\E f(H)\). Since \(X=\1-L\) and \(Y=\1-H\), every expression in \eqref{eq:block-max-transform} has this form with \(a_i=\alpha_i+\lambda_i\cdot\1\) and \(b_i=\lambda_i\). A negative \(a_i\) can be replaced by zero without changing the maximum with zero. Consequently, \(X\succeq_{\mathsf{DTP}} Y\).

  For the converse statements, suppose \(X\succeq_{\mathsf{DTP}} Y\). By \eqref{eq:block-max-transform},
  \begin{equation}\label{eq:gaussian-test-comparison} \E\max\{0,a_i-b_i\cdot L_i\colon i=1,\ldots,n\} \geq \E\max\{0,a_i-b_i\cdot H_i\colon i=1,\ldots,n\} \end{equation}
  for every \(a\in\R_+^n\) and \(b_i\in\R_+^{D_i}\). Fix \((i,d)\), and set every coefficient except \(a_i=k\) and \(b_{id}=1\) equal to zero. Then \(\E(k-L_{id})_+\geq\E(k-H_{id})_+\) for every \(k \geq 0\), and for \(k<0\), both sides are zero. For every random variable \(Z\) and \(k\in\R\),
  \begin{equation} \label{eq:gaussian-put-call} \E(Z-k)_+=\E Z-k+\E(k-Z)_+. \end{equation}
  Since \(L_{id},H_{id}>0\) and \(\E L_{id}=\E H_{id}=1\), \eqref{eq:gaussian-put-call} yields \(L_{id}\geq_{\mathrm{cx}}H_{id}\). Consequently, \(\mathrm{e}^{\Sigma_{id,id}} =\E L_{id}^2 \geq\E H_{id}^2 =\mathrm{e}^{\Lambda_{id,id}}\), which proves \(\Sigma_{id,id}\geq\Lambda_{id,id}\).

  Suppose now that the diagonal entries of \(\Sigma\) and \(\Lambda\) agree. Fix \(i\) and distinct \(d,e\in D_i\). In \eqref{eq:gaussian-test-comparison}, set every coefficient except \(a_i=k\) and \(b_{id}=b_{ie}=1\) equal to zero. This produces
  \[ \E(k-L_{id}-L_{ie})_+\geq\E(k-H_{id}-H_{ie})_+ \qquad\text{for every }k\geq0. \]
  Since \(\E(L_{id}+L_{ie})=\E(H_{id}+H_{ie})=2\), \eqref{eq:gaussian-put-call} produces \(L_{id}+L_{ie}\geq_{\mathrm{cx}}H_{id}+H_{ie}\). Using the equal diagonal entries,
  \[ 0\leq\E(L_{id}+L_{ie})^2-\E(H_{id}+H_{ie})^2 =2\left(\mathrm{e}^{\Sigma_{id,ie}}-\mathrm{e}^{\Lambda_{id,ie}}\right). \]
  Hence, \(\Sigma_{id,ie}\geq\Lambda_{id,ie}\).

  Fix \(i\ne j\), \(d\in D_i\), \(e\in D_j\), and \(k\in\R\). For \(t\geq\max\{0,k\}\), use \eqref{eq:gaussian-test-comparison} with \(a_i=t\), \(a_j=t-k\), \(b_{id}=b_{je}=1\), and all remaining coefficients zero. Subtracting \(t\) yields
  \[ \E\max\{-t,-L_{id},-k-L_{je}\} \geq\E\max\{-t,-H_{id},-k-H_{je}\}. \]
  As \(t\to\infty\), the integrand \(\max\{-t,-L_{id},-k-L_{je}\}\) converges pointwise to \(-L_{id}+(L_{id}-L_{je}-k)_+\), and its absolute value is at most \(L_{id}+|k|\). The corresponding bound for the integrand involving \(H\) is \(H_{id}+|k|\). These bounds are integrable, and \(\E L_{id}=\E H_{id}=1\). The dominated convergence theorem thus implies \(\E(L_{id}-L_{je}-k)_+\geq\E(H_{id}-H_{je}-k)_+\) for every \(k\in\R\).

  Since \(\E(L_{id}-L_{je})=\E(H_{id}-H_{je})=0\), \(L_{id}-L_{je}\geq_{\mathrm{cx}}H_{id}-H_{je}\). Using the equal diagonal entries again,
  \[ 0\leq\E(L_{id}-L_{je})^2-\E(H_{id}-H_{je})^2 =-2\left(\mathrm{e}^{\Sigma_{id,je}}-\mathrm{e}^{\Lambda_{id,je}}\right). \]
  Hence, \(\Sigma_{id,je}\leq\Lambda_{id,je}\).
  \end{proof}

  \section{Supplement. Optimization over two coordinates}
  \label[appendix]{sec:frontier}

  Let \(K\subseteq\R_+^2\) be nonempty, compact, convex, and downward closed.\footnote{If \(w\in K\) and \(0\leq\widetilde w\leq w\), then \(\widetilde w\in K\).} Write \(\overline w_i\coloneqq\max\{w_i\colon w\in K\}\). For each coordinate, let \(u_i\colon[0,\overline w_i]\to\R_+\) be continuous, strictly increasing, and concave, with \(u_i(0)=0\). Let \(c_i\colon[0,\overline w_i]\to\R_+\) be continuous, increasing, and convex, with \(c_i(0)=0\). When \(\overline w_i=0\), the corresponding functions have domain \(\{0\}\).

  For \(v\in\R^2\), define \(\Gamma(v)\coloneqq \max_{w\in K}\sum_{i=1}^2 \left[v_i u_i(w_i)-c_i(w_i)\right]\). Set \(\overline z_i\coloneqq u_i(\overline w_i)\), and let \(h_i=u_i^{-1}\) on \([0,\overline z_i]\). When \(\overline w_i=0\), set \(h_i(0)=0\). Define \[U\coloneqq\{(u_1(w_1),u_2(w_2))\colon w\in K\}\qquad\text{\&}\qquad \kappa_i\coloneqq c_i\circ h_i.\] Each \(h_i\) is continuous, increasing, and convex, so \(\kappa_i\) is continuous, increasing, and convex, with \(\kappa_i(0)=0\). \(U\) is compact and downward closed. For \(z,\widetilde z\in U\) and \(t\in[0,1]\), convexity of \(h_i\)s yields
  \[ \left(h_i(tz_i+(1-t)\widetilde z_i)\right)_{i=1,2} \leq t\left(h_i(z_i)\right)_{i=1,2} +(1-t)\left(h_i(\widetilde z_i)\right)_{i=1,2}. \]
  Convexity of \(K\) places the right-hand side in \(K\), and downward closure of \(K\) places the left-hand side there as well. Thus, \(U\) is convex. Changing variables, \(\Gamma(v)=\max_{z\in U}\sum_{i=1}^2 \left[v_i z_i-\kappa_i(z_i)\right]\).

  Set \(A\coloneqq\overline z_1\), \(b(x)\coloneqq\max\{y\colon(x,y)\in U\}\) for \(x\in[0,A]\), and \(f_i(t)\coloneqq v_i t-\kappa_i(t)\). Write \(f_i'=v_i-\kappa_i'\), and set \(-b'(x)f_2'(b(x))\coloneqq0\) whenever \(b'(x)=0\).

  \begin{lemma}
  \label{lem:frontier}Suppose \(\overline z_1,\overline z_2>0\).
  For every \(v\in\R^2\),
  \begin{equation} \label{eq:frontier-identity} \Gamma(v) =\int_0^{b(A)}[f_2'(t)]_+ dt +\int_0^A\max\{0,f_1'(x),-b'(x)f_2'(b(x))\} dx. \end{equation}
  \end{lemma}

  \begin{proof}
  Convexity, downward closure, and compactness of $U$ make $b$ continuous, concave, and decreasing on $[0, A]$. Being concave, $b$ is locally Lipschitz on $(0, A)$ with $b' \le 0$ almost everywhere. Consequently, $b(x) - b(0) = \int_0^x b'(t)dt$ for every $x \in [0, A]$ and so $b$ is absolutely continuous on $[0, A]$, and likewise each $\kappa_i$ on $[0, \overline{z}_i]$.

  Fix \(v\), and let \(g_i(t)\coloneqq\max_{0\leq z\leq t}f_i(z)\) and \(m_i\coloneqq[f_i']_+\). Since \(f_i\) is concave and \(f_i(0)=0\), \(g_i\) is increasing and concave, with \(g_i(t)=\int_0^t m_i(z) dz\). Downward closure of \(U\) implies that replacing \(f_i\) by \(g_i\) leaves \(\Gamma(v)\) unchanged. Since \(g_2\) is increasing, \(\Gamma(v)=\max_{0\leq x\leq A}H(x)\), where \(H(x)\coloneqq g_1(x)+g_2(b(x))\).

  Since $0 \le m_2 \le (v_2)_+$, $g_2$ is Lipschitz on $[0, \overline{z}_2]$. The function $H$ is concave and absolutely continuous, with $H'(x) = m_1(x) + b'(x)m_2(b(x))$ almost everywhere. Where $b'(x) = 0$, both $(g_2 \circ b)'(x)$ and $b'(x)m_2(b(x))$ are zero. Its derivative is nonnegative before a maximizer and nonpositive afterward. Therefore,
  \[\Gamma(v) =H(A)+\int_0^A[-H'(x)]_+ dx =g_2(b(A))+\int_0^A \max\{m_1(x),-b'(x)m_2(b(x))\} dx.\]
  Finally, \(g_2(b(A))=\int_0^{b(A)}[f_2'(t)]_+ dt\), and, since \(m_i=[f_i']_+\) and \(-b'\geq0\), \[\max\{m_1,-b'm_2\}=\max\{0,f_1',-b'f_2'\}.\] We conclude \eqref{eq:frontier-identity}.
  \end{proof}

  When \(\overline z_1=0<\overline z_2\), downward closure of \(U\) implies \(U=\{0\}\times[0,\overline z_2]\), so \(\Gamma(v)=\int_0^{\overline z_2}[f_2'(t)]_+ dt\). Analogously when \(\overline z_2=0 < \overline z_1\). If \(\overline z_1=0=\overline z_2\), then \(\Gamma=0\).

  \begin{proposition}
  \label{prop:optimization-order}
  For random vectors \(X,Y\in\R^2\), \(X\succeq_{\mathsf{DTP}} Y\) holds if and only if \(\E\Gamma(v(X))\geq\E\Gamma(v(Y))\) for every \(K,u,c\) satisfying the preceding assumptions and every \(\alpha\in\R^2\), \(\lambda\in\R_+^2\), where \(v_i(x)=\alpha_i+\lambda_i x_i\).
  \end{proposition}

  \begin{proof}
  Fix \(K,u,c,\alpha,\lambda\). Suppose \(X\succeq_{\mathsf{DTP}} Y\), and substitute \(v_i=\alpha_i+\lambda_iX_i\) in \eqref{eq:frontier-identity}. For each \(x\), the second integrand becomes
  \[ \max\left\{ 0, \alpha_1+\lambda_1X_1-\kappa_1'(x), -b'(x)\left[\alpha_2+\lambda_2X_2-\kappa_2'(b(x))\right] \right\}. \]
  The coefficients on \(X_1\) and \(X_2\) are \(\lambda_1\) and \(-b'(x)\lambda_2\), both of which are nonnegative. Consequently, as \(X\succeq_{\mathsf{DTP}} Y\), the expected value of this integrand is at least as large when evaluated at \(X\) as when evaluated at \(Y\). Likewise for the first integrand, \([\alpha_2+\lambda_2X_2-\kappa_2'(t)]_+\), since \(\lambda_2\geq0\). Consequently, \(\E\Gamma(v(X))\geq\E\Gamma(v(Y))\).

  If \(\overline z_1=0<\overline z_2\) or \(\overline z_2=0<\overline z_1\) the analogous argument works, and if \(\overline z_1=\overline z_2=0\), then \(\Gamma=0\).

  Conversely, suppose \(\E\Gamma(v(X))\geq\E\Gamma(v(Y))\) for every \(K,u,c,\alpha,\lambda\) in the statement. Take \(K=\{w\in\R_+^2\colon w_1+w_2\leq1\}\), \(u_i(w_i)=w_i\), and \(c_i=0\). Then
  \[ \Gamma(v(X)) =\max\{0,\alpha_1+\lambda_1X_1,\alpha_2+\lambda_2X_2\}. \]
  For these choices, the inequality we assumed is \(M_X(\alpha,\lambda)\geq M_Y(\alpha,\lambda)\), and since this holds for every \(\alpha\in\R^2\) and \(\lambda\in\R_+^2\), \(X\succeq_{\mathsf{DTP}} Y\).
  \end{proof}

  \section{Supplement. Relational contracts}
  \label[appendix]{sec:relational}

  When discretionary payments must be self-enforcing in an ongoing relationship, the amount that the parties lose after a default limits the payments that they can credibly promise. Suppose any default terminates the relationship and unrestricted noncontingent transfers are available at the start of each period. The monitoring technology then governs both the minimum discretionary payment pool needed to deter unilateral deviations and the lowest discount factor that sustains the target action profile. Throughout this section, we denote \(\mathcal W_P(B)\) and \(\mathcal I_P(B)\) for the sets previously denoted by \(\mathcal W_P\) and \(\mathcal I_P\) to keep track of the cap \(B\geq0\).

  \paragraph{Minimum Payment Pool.} For each agent \(i\) and deviation \(d\in D_i\), let \(\gamma_{id}\in\R\) be the change in agent \(i\)'s payoff before payments when that agent chooses \(d\) and every other agent chooses the target action. In the notation of \eqref{eq:ic-ir}, \(\gamma_{id}=k_{i0}-k_{id}\) and \(\gamma=(\gamma_{id})_{i,d}\) for these payoff changes. A contract \(w\) deters all the deviations described by \(\gamma\) if and only if \(g^P_{id}(w)\geq\gamma_{id}\) for every agent \(i\) and every \(d\in D_i\). Define
  \[ \mathcal J_P(B)\coloneqq\left\{\gamma\colon\exists w\in\mathcal W_P(B),\ g^P_{id}(w)\geq\gamma_{id}\text{ for every }i\text{ and }d\in D_i\right\}. \]
  \(\mathcal J_P(B)\) contains exactly the collections of payoff changes that contracts with cap \(B\) can deter. A vector \(c\in\R_+^n\) belongs to \(\mathcal I_P(B)\) if and only if the collection defined by \(\gamma_{id}=c_i\) for every \(i\) and \(d\in D_i\) belongs to \(\mathcal J_P(B)\). For \(\lambda=(\lambda_i)_{i\in I}\) with \(\lambda_i\in\R_+^{D_i}\), define \(\varphi_P(\lambda)\coloneqq\sum_s\max\left\{0,\lambda_i\cdot\left(p_0(s)\1-p_i(s)\right)\colon i\in I\right\}\), so that \eqref{eq:gain-support} reads \(\max_{w\in\mathcal W_P(B)}\lambda\cdot g^P(w)=B\varphi_P(\lambda)\). In terms of \eqref{eq:density-transform}, \(\varphi_P(\lambda)=\Phi_P((\lambda_i\cdot\1)_{i\in I},\lambda)\), and when \(P_0\) has full support, \(\varphi_P(\lambda)=M_X(0,\lambda)\) in \eqref{eq:block-max-transform}.

  \begin{lemma}
  \label{lem:enforceable-gains}
  For every \(B\geq0\), \(\mathcal J_P(B)\) is closed, convex, and downward closed. Its support function at \(\lambda=(\lambda_i)_{i\in I}\), with \(\lambda_i\in\R^{D_i}\), equals \(B\varphi_P(\lambda)\) if \(\lambda\geq0\), and is infinite otherwise.
  \end{lemma}

  \begin{proof}
  The set \(\mathcal W_P(B)\) is compact and convex and \(g^P\) is linear, so \(g^P(\mathcal W_P(B))\) is compact and convex. Subtracting the closed convex cone \(\prod_i\R_+^{D_i}\) from this set produces \(\mathcal J_P(B)\), which is, therefore, closed, convex, and downward closed. If some \(\lambda_{id}<0\), decreasing \(\gamma_{id}\) without bound makes \(\lambda\cdot\gamma\) arbitrarily large. If \(\lambda\geq0\), the supremum of \(\lambda\cdot\gamma\) over \(\mathcal J_P(B)\) is \(\max_{w\in\mathcal W_P(B)}\lambda\cdot g^P(w)\), which equals \(B\varphi_P(\lambda)\) by \eqref{eq:gain-support}.
  \end{proof}

  The smallest payment cap that deters all the deviations described by \(\gamma\) is
  \[ B_P^*(\gamma)\coloneqq\min\left\{B\geq0\colon\gamma\in\mathcal J_P(B)\right\}, \]
  with value \(+\infty\) if no finite cap deters them.
  \begin{proposition}
  \label{prop:liquidity}
  For every collection \(\gamma=(\gamma_{id})_{i,d}\) of payoff changes caused by unilateral deviations,
  \begin{equation}
  \label{eq:liquidity}
  B_P^*(\gamma)=\sup\left\{\lambda\cdot\gamma\colon\lambda\geq0,\ \varphi_P(\lambda)\leq1\right\},
  \end{equation}
  and \(\gamma\in\mathcal J_P(B)\) if and only if \(B\geq B_P^*(\gamma)\). Moreover, \(B_P^*(\gamma)<+\infty\) for every collection \(\gamma=(\gamma_{id})_{i,d}\) of payoff changes caused by unilateral deviations if and only if there is no agent \(i\) for whom \(p_0\) belongs to the convex hull of \(\{p_{id}\colon d\in D_i\}\).\footnote{Equivalently, for each agent, no lottery over that agent's deviations induces the same signal distribution as the target action profile.}
  \end{proposition}

  \begin{proof}
  A closed convex set is the intersection of the half-spaces defined by its support function \citep[Theorem~13.1]{rockafellar1970}. By \Cref{lem:enforceable-gains}, \(\gamma\in\mathcal J_P(B)\) if and only if
  \begin{equation}
  \label{eq:liquidity-halfspaces}
  \lambda\cdot\gamma\leq B\varphi_P(\lambda) \qquad\text{for every }\lambda\geq0.
  \end{equation}
  The set of \(B\geq0\) satisfying \eqref{eq:liquidity-halfspaces} is closed and upward closed, so the minimum that defines \(B_P^*(\gamma)\) is attained whenever this set is nonempty, and \(\gamma\in\mathcal J_P(B)\) if and only if \(B\geq B_P^*(\gamma)\).

  Let \(V\) denote the right-hand side of \eqref{eq:liquidity}; \(V\geq0\) because \(\lambda=0\) is feasible. If \(B\) satisfies \eqref{eq:liquidity-halfspaces}, then \(\lambda\cdot\gamma\leq B\) whenever \(\varphi_P(\lambda)\leq1\), so \(V\leq B\). Conversely, suppose \(V<\infty\), and take \(\lambda\geq0\). If \(\varphi_P(\lambda)>0\), then \(\lambda/\varphi_P(\lambda)\) is feasible in \eqref{eq:liquidity}, because \(\varphi_P\) is positively homogeneous, so \(\lambda\cdot\gamma\leq V\varphi_P(\lambda)\). If \(\varphi_P(\lambda)=0\), then \(t\lambda\) is feasible for every \(t>0\), so \(\lambda\cdot\gamma\leq0=V\varphi_P(\lambda)\). Thus \(B=V\) satisfies \eqref{eq:liquidity-halfspaces}, which proves \eqref{eq:liquidity}.

  By \eqref{eq:liquidity}, \(B_P^*(\gamma)<\infty\) for every \(\gamma\) if and only if the closed convex set \(\{\lambda\geq0\colon\varphi_P(\lambda)\leq1\}\) is bounded, that is, if and only if \(\varphi_P(\lambda)>0\) for every nonzero \(\lambda\geq0\). Suppose \(\varphi_P(\lambda)=0\). Then \(\lambda_i\cdot(p_0(s)\1-p_i(s))\leq0\) for every \(i\) and \(s\). For each \(i\), these numbers sum to zero over \(s\), so each of them is zero, and \((\lambda_i\cdot\1)p_0=\sum_{d\in D_i}\lambda_{id}p_{id}\). If \(\lambda_i\neq0\), then \(p_0\) is a mixture of agent \(i\)'s deviation distributions. Conversely, if \(p_0=\sum_{d\in D_i}\sigma_dp_{id}\) for a probability vector \(\sigma\), then \(\varphi_P(\lambda)=0\) for \(\lambda_i=\sigma\) and \(\lambda_j=0\), \(j\neq i\).
  \end{proof}

  \begin{example}
  \label{ex:liquidity}
  (a) Suppose the signal reveals the state. Then \(\varphi_P(\lambda)=\max_i\lambda_i\cdot\1\), and \eqref{eq:liquidity} yields \(B_P^*(\gamma)=\sum_i\max_{d\in D_i}(\gamma_{id})_+\).

  (b) Suppose each agent has one deviation, and write \(\tau_i\coloneqq\mathrm{TV}(p_0,p_i)>0\). With one agent, \(B_P^*(\gamma)=(\gamma_1)_+/\tau_1\). With several agents, suppose first that the sets \(\{s\colon p_0(s)>p_i(s)\}\), \(i\in I\), are pairwise disjoint. Then \(\varphi_P(\lambda)=\sum_i\lambda_i\tau_i\) and \( B_P^*(\gamma)=\max_i\frac{(\gamma_i)_+}{\tau_i}\). Suppose instead that the function \(s\mapsto(p_0(s)-p_i(s))_+/\tau_i\) is the same for every agent. Then \(\varphi_P(\lambda)=\max_i\lambda_i\tau_i\) and \(B_P^*(\gamma)=\sum_i\frac{(\gamma_i)_+}{\tau_i}\). For every experiment with one deviation per agent, \(\max_i\lambda_i\tau_i\leq\varphi_P(\lambda)\leq\sum_i\lambda_i\tau_i\). By \eqref{eq:liquidity}, these inequalities imply \[ \max_i\frac{(\gamma_i)_+}{\tau_i} \leq B_P^*(\gamma) \leq \sum_i\frac{(\gamma_i)_+}{\tau_i}. \] Pairwise disjoint favorable-signal sets attain the lower bound: one pool large enough for the most demanding agent suffices for everyone. Identical normalized favorable-signal distributions attain the upper bound: the principal must add the amounts that the agents would require separately.
  \end{example}

  \paragraph{The lowest discount factor that sustains the target.} Consider a repeated interaction between the agents and the principal, whom we index by \(0\). All parties discount future payoffs by \(\delta\in(0,1)\). At the beginning of each period, the parties may make unrestricted signed transfers that do not depend on the signal. The agents then choose their actions, and the signal \(s\) is realized. Finally, the principal makes the prescribed discretionary transfer \(\zeta_i(s)\in\R\) to each agent \(i\). Each prescribed discretionary transfer is executed separately, so a party may withhold the discretionary transfers it owes without canceling transfers owed to it.

  Payoffs are quasilinear in transfers, and each party's per-period payoff before transfers depends only on the action profile. Let \(\Pi\) be the sum of these payoffs at the target profile. As above, \(\gamma_{id}\) is the change in agent \(i\)'s payoff when that agent alone deviates to \(d\in D_i\). Transfers are publicly observed. If a party withholds a noncontingent transfer, the relationship ends immediately. If a party withholds a discretionary transfer, the relationship ends before the next period. After termination, party \(j\) receives \(\underline\rho_j\) in every period, where \(\underline\Pi\coloneqq\sum_{j=0}^n\underline\rho_j<\Pi\). A \emph{stationary relational contract} prescribes the same target action profile and the same transfer rules in every period. The contract is \emph{self-enforcing} if no party gains by withholding a prescribed transfer and no agent gains by choosing a unilateral deviation.\footnote{As in the multilateral relational contracts of \citet{levin2002}, a default against one agent ends the relationship with every agent; see also \citet{levin2003}. \citet{goldlueckekranz2012} show that, in a broader repeated-game environment with public monitoring and transfers, every public perfect equilibrium payoff can be implemented by a simple stationary class with stick-and-carrot punishments.}

  \begin{lemma}
  \label{lem:stationary-contracts}
  A stationary relational contract can sustain the target action profile if and only if
  \[ \gamma\in\mathcal J_P\left(\frac{\delta}{1-\delta}\left(\Pi-\underline\Pi\right)\right), \qquad\text{equivalently,}\qquad \frac{\delta}{1-\delta}\left(\Pi-\underline\Pi\right)\geq B_P^*(\gamma). \]
  \end{lemma}

  \begin{proof}
  Write \(B\coloneqq\frac{\delta}{1-\delta}(\Pi-\underline\Pi)\). Take a self-enforcing stationary relational contract, and let \(\rho_j\) be party \(j\)'s per-period payoff under it, so that \(\sum_{j=0}^n\rho_j=\Pi\). After signal \(s\), the principal owes \(\sum_i(\zeta_i(s))_+\) and agent \(i\) owes \((-\zeta_i(s))_+\). A party who withholds what it owes saves that amount in the current period and obtains \(\underline\rho_j\) rather than \(\rho_j\) in every later period. Self-enforcement thus requires, for every \(s\),
  \[ \sum_i(\zeta_i(s))_+\leq\frac{\delta}{1-\delta}\left(\rho_0-\underline\rho_0\right) \qquad\text{\&}\qquad (-\zeta_i(s))_+\leq\frac{\delta}{1-\delta}\left(\rho_i-\underline\rho_i\right) \quad\text{for every }i. \]
  Define \(w_i(s)\coloneqq\zeta_i(s)+\frac{\delta}{1-\delta}(\rho_i-\underline\rho_i)\). The second inequality implies \(w_i(s)\geq0\), and adding the first to the sum of the constants produces \(\sum_iw_i(s)\leq B\), so \(w\in\mathcal W_P(B)\). A deviation by agent \(i\) to \(d\in D_i\) is not observed, and the contract is stationary, so the deviation does not change later play. It changes his current payoff before transfers by \(\gamma_{id}\) and changes his expected discretionary payment from \(P_0\zeta_i\) to \(P_{id}\zeta_i\). Hence, \(\gamma_{id}\leq P_0\zeta_i-P_{id}\zeta_i=g^P_{id}(w)\), and \(\gamma\in\mathcal J_P(B)\).

  Conversely, take \(w\in\mathcal W_P(B)\) with \(g^P_{id}(w)\geq\gamma_{id}\) for every \(i\) and \(d\). Set \(\zeta_i=w_i\), and choose the noncontingent transfers so that \(\rho_i=\underline\rho_i\) for every agent \(i\). Then \(\rho_0-\underline\rho_0=\Pi-\underline\Pi>0\). No party gains by withholding a noncontingent transfer, because \(\rho_j\geq\underline\rho_j\) for every \(j\). The agents do not owe discretionary payments, and the principal owes \(\sum_iw_i(s)\leq B=\frac{\delta}{1-\delta}(\rho_0-\underline\rho_0)\). No agent gains by deviating from the target, because \(g^P_{id}(w)\geq\gamma_{id}\). The equivalent formulation is \Cref{prop:liquidity}.
  \end{proof}

  When \(B_P^*(\gamma)<+\infty\), define \(\delta_P^*(\gamma) \coloneqq \frac{B_P^*(\gamma)}{B_P^*(\gamma)+\Pi-\underline\Pi}\). If there isn't a finite cap that can deter the deviations, set \(\delta_P^*(\gamma)\coloneqq1\). By \Cref{lem:stationary-contracts}, the parties can sustain the target if and only if \(\delta\geq\delta_P^*(\gamma)\). A larger minimum payment cap therefore requires a weakly larger discount factor.

  \begin{proposition}
  \label{prop:critical-discount}
  The following are equivalent:
  \begin{enumerate}[nosep,noitemsep,label=(\roman*)]
  \item\label{cond:critical-discount-i} \(\varphi_P(\lambda)\geq\varphi_Q(\lambda)\) for every \(\lambda=(\lambda_i)_{i\in I}\) with \(\lambda_i\in\R_+^{D_i}\).
  \item\label{cond:critical-discount-ii} \(\mathcal J_Q(B)\subseteq\mathcal J_P(B)\) for every \(B\geq0\).
  \item\label{cond:critical-discount-iii} \(B_P^*(\gamma)\leq B_Q^*(\gamma)\) for every collection \(\gamma=(\gamma_{id})_{i,d}\) of payoff changes caused by unilateral deviations.
  \item\label{cond:critical-discount-iv} For every such collection \(\gamma\), every \(\Pi>\underline\Pi\), and every \(\delta\in(0,1)\), a stationary relational contract can sustain the target under \(P\) whenever one can sustain it under \(Q\).
  \end{enumerate}
  In \conditionref{cond:critical-discount-ii}, it suffices to consider one \(B>0\). When \(P_0\) and \(Q_0\) have full support, \conditionref{cond:critical-discount-i} is \(M_X(0,\lambda)\geq M_Y(0,\lambda)\) for every such \(\lambda\) in \eqref{eq:block-max-transform}.
  \end{proposition}

  \begin{proof}
  By \Cref{lem:enforceable-gains} and \citet[Corollary~13.1.1]{rockafellar1970}, for each \(B>0\), \(\mathcal J_Q(B)\subseteq\mathcal J_P(B)\) if and only if \conditionref{cond:critical-discount-i} holds; and \(\mathcal J_Q(0)=\mathcal J_P(0)\). This proves \conditionref{cond:critical-discount-i} \(\iff\) \conditionref{cond:critical-discount-ii} and the sufficiency of one \(B>0\). By \Cref{prop:liquidity}, \(\gamma\in\mathcal J_P(B)\) if and only if \(B\geq B_P^*(\gamma)\), and likewise for \(Q\), so \conditionref{cond:critical-discount-ii} \(\iff\) \conditionref{cond:critical-discount-iii}. \Cref{lem:stationary-contracts} yields \conditionref{cond:critical-discount-iii} \(\implies\) \conditionref{cond:critical-discount-iv}. Conversely, if \(B_P^*(\gamma)>B_Q^*(\gamma)\) for some \(\gamma\), set \(\Pi-\underline\Pi=1\) and choose \(\delta\) so that \(B_Q^*(\gamma)\leq\frac{\delta}{1-\delta}<B_P^*(\gamma)\). By \Cref{lem:stationary-contracts}, a self-enforcing stationary relational contract exists under \(Q\) but not under \(P\), which contradicts \conditionref{cond:critical-discount-iv}. The final assertion is the identity \(\varphi_P(\lambda)=M_X(0,\lambda)\).
  \end{proof}

  \conditionref{cond:critical-discount-i} uses only those tests in \(\Phi_P(a,b)\geq\Phi_Q(a,b)\) for which \(a_i=b_i\cdot\1\) for every agent. Equivalently, it sets \(\alpha=0\) in \eqref{eq:block-max-transform}. These tests ask how large a payment pool the principal needs to create the required differences between the target state and the unilateral deviations. With one agent and one deviation, the comparison reduces to the total-variation distances \(\mathrm{TV}(p_0,p_1)\) and \(\mathrm{TV}(q_0,q_1)\). The comparison \(P\succeq_\Phi Q\) requires this payment-pool ranking to continue to hold after the parties append any common public experiment that is conditionally independent given the state.

  \begin{corollary}
  \label{cor:robust-discount}
  \(P\succeq_\Phi Q\) if and only if the equivalent statements of \Cref{prop:critical-discount} hold for \(P\otimes R\) and \(Q\otimes R\), for every finite experiment \(R\) on \(\Theta\) appended conditionally independently given the state. It suffices to consider experiments \(R\) with three signal realizations.
  \end{corollary}

  \begin{proof}
  If \(P\succeq_\Phi Q\), then \(P\otimes R\succeq_\Phi Q\otimes R\) by \Cref{lem:product}, and \(\varphi_{P\otimes R}(\lambda)=\Phi_{P\otimes R}((\lambda_i\cdot\1)_{i\in I},\lambda)\geq\Phi_{Q\otimes R}((\lambda_i\cdot\1)_{i\in I},\lambda)=\varphi_{Q\otimes R}(\lambda)\) for every \(\lambda\geq0\). Conversely, \(\mathcal J_{Q\otimes R}(B)\subseteq\mathcal J_{P\otimes R}(B)\) implies \(\mathcal I_{Q\otimes R}(B)\subseteq\mathcal I_{P\otimes R}(B)\). Indeed, \(c\in\mathcal I_P(B)\) if and only if the collection \(\gamma^c\), defined by \(\gamma^c_{id}=c_i\) for every agent \(i\) and deviation \(d\in D_i\), belongs to \(\mathcal J_P(B)\). \Cref{prop:robust-implementation} then delivers \(P\succeq_\Phi Q\), together with the sufficiency of three-signal experiments.
  \end{proof}

  Thus, \(P\succeq_\Phi Q\) if and only if the following statement holds. After the parties append the same public signal to both monitoring technologies, conditionally independently given the action profile, the fixed target action profile can be sustained under \(P\) whenever it can be sustained under \(Q\), holding fixed the discount factor, the surplus lost after termination, and the payoff change caused by each unilateral deviation.
  \section{Supplement. Comparison with other orders}\label[appendix]{app:compare}
  We first prove \Cref{prop:stronger-orders}, which states
  \[
  \begin{array}{ccccc}
  X\geq_{\mathrm{st}}Y & \Longrightarrow & X\geq_{\mathrm{icx}}Y & \Longleftarrow & X\geq_{\mathrm{cx}}Y\\[2pt]
  \Big\Downarrow & & \Big\Downarrow & & \\[2pt]
  F_X\leq F_Y & \Longrightarrow & X\succeq_{\mathsf{DTP}}Y & \Longrightarrow & X_i\geq_{\mathrm{icx}}Y_i\ \text{for every }i.
  \end{array}
  \]
  \begin{proof}[Proof of \Cref{prop:stronger-orders}]
  (\(X\geq_{\mathrm{icx}}Y\) \(\implies\) \(X\succeq_{\mathsf{DTP}}Y\)) The test functions in \eqref{eq:max-transform} are nondecreasing and convex, and each of \(X\geq_{\mathrm{st}}Y\) and \(X\geq_{\mathrm{cx}}Y\) implies \(X\geq_{\mathrm{icx}}Y\).

  (\(F_X\leq F_Y\) \(\implies\) \(X\succeq_{\mathsf{DTP}}Y\)) Immediate from the equivalence between \conditionref{cond:max-icx-i} and \conditionref{cond:max-icx-iii} in \Cref{prop:max-icx}. 

  (\(X\succeq_{\mathsf{DTP}}Y\) \(\implies\) \((X_i)_{i\in J}\succeq_{\mathsf{DTP}}(Y_i)_{i\in J}\) for every nonempty \(J\subseteq\{1,\ldots,n\}\)) Set \(\alpha_i=\lambda_i=0\) for every \(i\notin J\) in \eqref{eq:max-transform}, and when \(J=\{i\}\), the resulting comparison is \(X_i\geq_{\mathrm{icx}}Y_i\).

  (For independent coordinates \(X\) and \(Y\), \(X\succeq_{\mathsf{DTP}}Y\) \(\iff\) \(X_i\geq_{\mathrm{icx}}Y_i\) for every \(i\)) ``\(\implies\)'' is the previous statement, and for \(n=1\) the two comparisons coincide. Suppose the coordinates of each vector are independent and \(X_i\geq_{\mathrm{icx}}Y_i\) for every \(i\). Each test function in \eqref{eq:max-transform} is nondecreasing and convex in each coordinate, so \(M_X(\alpha,\lambda)\geq M_Y(\alpha,\lambda)\) by \citet[Theorem~4.A.15]{shakedshanthikumar2007}.
  \end{proof}

  We now prove that lower-orthant dominance is the strengthening of the dividing-the-pie order obtained by requiring the comparison to survive every bounded nondecreasing transformation of the coordinates.

  \begin{proof}[Proof of \Cref{prop:lower-orthant-closure}] 
  Suppose \(F_X\leq F_Y\). The lower orthant order is preserved by nondecreasing transformations of the coordinates \citep[Theorem~6.G.3(a)]{shakedshanthikumar2007}, so the distribution function of \((g_i(X_i))_i\) lies below that of \((g_i(Y_i))_i\), and \Cref{prop:stronger-orders} applies.

  Conversely, fix \(a\in\R^n\) and set \(g_i(x)\coloneqq\1_{\{x>a_i\}}\). The assumed comparison for the transformed vectors, with \(\alpha=0\) and \(\lambda=\1\), produces \(1-F_X(a)=\E\max_i g_i(X_i)\geq\E\max_i g_i(Y_i)=1-F_Y(a)\). Hence, \(F_X(a)\leq F_Y(a)\).
  \end{proof}

  We now prove that \(X\succeq_{\mathsf{DTP}}Y\) if and only if, for every threshold vector \(r\), the max-zonoid of the excesses \(((X_i-r_i)_+)_i\) contains that of \(((Y_i-r_i)_+)_i\), and \(\succeq_{\mathsf{DTP}}\) is a partial order on the distributions on \(\R^n\).
  \begin{proof}[Proof of \Cref{prop:max-zonoid}]
  Since \(\max_i\lambda_i(x_i-r_i)_+=\max\{0,\lambda_i(x_i-r_i)\colon i=1,\ldots,n\}\), the displayed comparison is \(M_X(\alpha,\lambda)\geq M_Y(\alpha,\lambda)\) with \(\alpha_i=-\lambda_ir_i\). Conversely, fix \(\alpha\in\R^n\) and \(\lambda\in\R_+^n\), let \(J\coloneqq\{i\colon\lambda_i>0\}\), and let \(c\geq0\) be the maximum of zero and the constants \(\alpha_i\), \(i\notin J\). Then
  \[ \max\{0,\alpha_i+\lambda_ix_i\colon i=1,\ldots,n\}=c+\max_{i\in J}\lambda_i(x_i-r_i)_+, \qquad\text{where }r_i\coloneqq\frac{c-\alpha_i}{\lambda_i}, \]
  with the maximum over an empty set equal to zero. The displayed comparison, with \(\lambda_i\) replaced by zero for \(i\notin J\), thus implies \(M_X(\alpha,\lambda)\geq M_Y(\alpha,\lambda)\).

  For the final assertion, let \(H\coloneqq F_X-F_Y\). By the equivalence between \conditionref{cond:max-icx-i} and \conditionref{cond:max-icx-iii} in \Cref{prop:max-icx}, \(\int_0^\infty H(x+tv)dt=0\) for every \(x\in\R^n\) and \(v\in\R_{++}^n\). Applying this at \(x\) and at \(x+sv\) yields \(\int_0^sH(x+tv)dt=0\) for every \(s\geq0\), so \(H(x+tv)=0\) for almost every \(t\geq0\). Since \(t\mapsto H(x+tv)\) is right-continuous, \(H(x)=0\).
  \end{proof}

  We now show by example that for every \(n\geq2\), neither of \(X\geq_{\mathrm{lcx}}Y\) and \(X\succeq_{\mathsf{DTP}}Y\) implies the other, even when \(\E X=\E Y\). It suffices to impose \(n=2\), since, for \(n>2\), we can simply append the zero coordinates to the vectors in these examples.
  \begin{example}
  \label{ex:lcx-not-dtp}
  Let \(y^1=(1,0)\), \(y^2=(0,1)\), and \(y^3=(-1,-1)\). Let \(Y\) be uniform on \(\{y^1,y^2,y^3\}\), and let \(X\) equal \((0,0)\) with probability \(1/2\) and each of \(-2y^1,-2y^2,-2y^3\) with probability \(1/6\). Both vectors have mean zero.

  Fix \(c\in\R^2\) and write \(z_k\coloneqq c\cdot y^k\), so that \(z_1+z_2+z_3=0\). Relabel the indices so that \(z_1\) and \(z_2\) are both nonnegative or both nonpositive. If \(z_1+z_2=0\), then \(c\cdot X=c\cdot Y=0\). Otherwise, let \(\vartheta_k\coloneqq z_k/(2(z_1+z_2))\in[0,1]\) for \(k=1,2\), so that \(\vartheta_1+\vartheta_2=1/2\) and
  \[ z_k=\vartheta_k(-2z_3)+(1-\vartheta_k)0 \quad(k=1,2), \qquad\text{\&}\qquad z_3=\tfrac12(-2z_1)+\tfrac12(-2z_2). \]
  Define a random variable \(W\) as follows. Conditional on \(Y=y^k\), \(k=1,2\), \(W\) equals \(-2z_3\) with probability \(\vartheta_k\) and \(0\) otherwise. Conditional on \(Y=y^3\), \(W\) equals \(-2z_1\) or \(-2z_2\), each with probability \(1/2\). Then \(\E[W\mid Y]=c\cdot Y\), and \(W\) equals \(0\) with probability \((2-\vartheta_1-\vartheta_2)/3=1/2\) and each of \(-2z_1,-2z_2,-2z_3\) with probability \(1/6\), which is the law of \(c\cdot X\). By conditional Jensen's inequality, \(c\cdot X\geq_{\mathrm{cx}}c\cdot Y\). Hence, \(X\geq_{\mathrm{lcx}}Y\).

  However, \(\E\max\{0,X_1,X_2\}=1/3<2/3=\E\max\{0,Y_1,Y_2\}\), so \(X\succeq_{\mathsf{DTP}}Y\) fails.
  \end{example}

  \begin{example}
  \label{ex:dtp-not-lcx}
  Let \(Z\) equal \(1\) or \(-1\) with probability \(1/2\) each, and let \(X=(Z,-Z)\) and \(Y=(Z,Z)\). By \Cref{prop:extremal-couplings}, \(X\succeq_{\mathsf{DTP}}Y\). However, \(\E(X_1+X_2)_+=0<1=\E(Y_1+Y_2)_+\), so neither \(X\geq_{\mathrm{lcx}}Y\) nor \(X\geq_{\mathrm{icx}}Y\) holds.
  \end{example}

  \subsection{Orders of interdependence and experiments proofs}

  \begin{proof}[Proof of \Cref{prop:interdependence}]
  The negative of each test function in \eqref{eq:max-transform} is supermodular, and concordance dominance includes \(F_X\leq F_Y\), so \conditionref{cond:interdependence-i} follows from the definition of the supermodular order and from \Cref{prop:stronger-orders}. Since the marginals coincide, \(\E\sum_i\xi_i=\E\sum_i\eta_i\), and \conditionref{cond:interdependence-ii} is \Cref{prop:max-zonoid}.

  For \conditionref{cond:interdependence-iii}, observe that, for \(u,v\geq0\),
  \[ uv=\int_0^\infty\left[\min\{(u-c)_+,v\}+\min\{u,(v-c)_+\}\right]dc. \]
  Indeed, if \(u\geq v\), the first term integrates to \(uv-v^2/2\) and the second to \(v^2/2\), and symmetrically if \(v\geq u\). Apply this identity to \(u=(X_1-r)_+\) and \(v=(X_2-s)_+\), for which \((u-c)_+=(X_1-r-c)_+\) and \((v-c)_+=(X_2-s-c)_+\), and take expectations using Tonelli's theorem. By \Cref{prop:fixed-marginal-characterizations}, the expectation of each integrand is weakly smaller for \(X\) than for \(Y\). Finally, \Cref{lem:contrasts} implies \(X_1-X_2\geq_{\mathrm{cx}}Y_1-Y_2\), so \(\operatorname{Var}(X_1-X_2)\geq\operatorname{Var}(Y_1-Y_2)\), and the variances of the coordinates coincide.
  \end{proof}

  In the next example, \(X\succeq_{\mathsf{DTP}}Y\) although \(F_X\leq F_Y\) fails. By \Cref{prop:lower-orthant-closure}, some nondecreasing transformation of the coordinates of the two vectors in the example therefore reverses or destroys their ranking.

  \begin{example}
  \label{ex:not-lower-orthant}
  Let \(Y\) be uniform on \(\{1,2,3\}^2\), and let
  \[ \left(\Prb(X=(j,k))\right)_{j,k=1,2,3}=\frac1{18}\begin{pmatrix}3&0&3\\0&4&2\\3&2&1\end{pmatrix}. \]
  Both vectors are exchangeable, and their coordinates are uniform on \(\{1,2,3\}\). The difference \(F_X-F_Y\) equals \(1/18\) on \(A\coloneqq[1,2)^2\), equals \(-1/18\) on \([1,3)^2\setminus A\), and vanishes elsewhere. \(F_X(1,1)>F_Y(1,1)\) and \(F_X(2,2)<F_Y(2,2)\), so the distribution functions are not ordered.

  Nevertheless, \(X\succeq_{\mathsf{DTP}}Y\). Fix \(x\in\R^2\) and \(v\in\R_{++}^2\). Each coordinate of the ray \(t\mapsto x+tv\) increases by at most one while the ray is in \(A\), so the ray spends time at most \(\min\{1/v_1,1/v_2\}\) there. When it leaves \(A\), both of its coordinates are at most \(2\), and it remains in \([1,3)^2\setminus A\) until one of them reaches \(3\), which takes time at least \(\min\{1/v_1,1/v_2\}\). Hence, \(\int_0^\infty[F_X(x+tv)-F_Y(x+tv)]dt\leq0\), and \Cref{prop:max-icx} applies.
  \end{example}

  For \(n\geq3\), the order differs from the orderings of interdependence in kind as well as in strength, because it depends on lower orthants alone.

  \begin{example}
  \label{ex:three-coordinates}
  Let \(U_1,U_2,U_3\) be independent and uniform on \(\{0,1\}\), and let
  \[ X^+\coloneqq(U_1,U_2,1-|U_1-U_2|), \quad X^0\coloneqq(U_1,U_2,U_3), \quad\text{\&}\quad X^-\coloneqq(U_1,U_2,|U_1-U_2|). \]
  Each vector is exchangeable, and in each, every pair of coordinates is independent and uniform on \(\{0,1\}^2\). The three distribution functions therefore differ only through the probability that all three coordinates equal zero, which is \(0\), \(1/8\), and \(1/4\), respectively. By \Cref{prop:stronger-orders}, \(X^+\succeq_{\mathsf{DTP}}X^0\succeq_{\mathsf{DTP}}X^-\), and the comparisons are strict, since \(\E\max_iX_i\) equals \(1\), \(7/8\), and \(3/4\), respectively. The probability that all three coordinates equal one is \(1/4\), \(1/8\), and \(0\), respectively. Hence, no two of the three vectors are ranked by the concordance order, nor, therefore, by any of the five orderings of \citet{meyerstrulovici2012}.
  \end{example}

  In \Cref{ex:three-coordinates}, the vector that is highest in the order is the one most likely to have all of its coordinates high. With more than two coordinates, what lowers a vector in the order is that its coordinates are low together, not that they are high together. Upper orthant probabilities alone carry no implication for the order: in \Cref{ex:three-coordinates}, the vector with the larger ones is higher, whereas for \(n=2\) and common marginals, a vector with larger upper orthant probabilities has the larger distribution function and is lower.

  Now we prove the proposition comparing orders on Blackwell experiments, i.e., with one agent,
  \[ P\geq_{\mathrm{B}}Q\implies P\geq_{\mathrm{lcx}}Q\implies P\succeq_\Phi Q, \]
  where the three comparisons coincide if the agent has a single deviation, and the second implication cannot be reversed otherwise; and with two or more agents,
  \[P\succeq_\Phi Q \quad \Longleftarrow \quad P\geq_{\mathrm{B}}Q \quad \implies \quad P\geq_{\mathrm{lcx}}Q.
  \]
  \begin{proof}[Proof of \Cref{prop:experiment-orders}]
  \conditionref{cond:experiment-orders-i} If \(P\geq_{\mathrm{B}}Q\), then \(\sum_s\psi\left((p_\theta(s))_\theta\right)\geq\sum_t\psi\left((q_\theta(t))_\theta\right)\) for every sublinear function \(\psi\colon\R^\Theta\to\R\), which is the easy half of the theorem of \citet{blackwell1953}. Both \(\Phi_P(a,b)\) in \eqref{eq:density-transform} and \(\E_{P_0}(k-c\cdot X)_+=\sum_s(kp_0(s)-\sum_{i,d}c_{id}(p_0(s)-p_{id}(s)))_+\) are sums of this form, with \(\psi\) a maximum of linear functions. Since the scores have mean zero, the latter comparisons, for every \(k\in\R\), yield \(c\cdot X\geq_{\mathrm{cx}}c\cdot Y\).

  \conditionref{cond:experiment-orders-ii} \(P\succeq_\Phi Q\) if and only if \(\E(\alpha+\lambda\cdot X)_+\geq\E(\alpha+\lambda\cdot Y)_+\) for every \(\alpha\in\R\) and \(\lambda\in\R_+^{D_1}\), and the scores have mean zero. This is the first characterization. For the second, write \(b=\beta\sigma\) in \eqref{eq:density-transform}, with \(\beta\geq0\) and \(\sigma\) a probability vector on \(D_1\). Then \(\Phi_P(a,b)=\sum_s(ap_0(s)-\beta\sum_d\sigma_dp_{1d}(s))_+\), and comparing these sums for every \(a,\beta\geq0\) is the Blackwell comparison of the two binary experiments, as in \secref{sec:robust}. The first characterization restricts the comparisons that define \(P\geq_{\mathrm{lcx}}Q\) to nonnegative \(c\). \Cref{ex:one-agent-lcx} shows that the restriction matters when \(D_1\) has two elements; for a larger \(D_1\), add deviations \(d\) with \(p_{1d}=p_0\) and \(q_{1d}=q_0\).

  \conditionref{cond:experiment-orders-iii} Halve the vectors in \Cref{ex:lcx-not-dtp,ex:dtp-not-lcx}, resulting in vectors with mean zero and coordinates that are at most one, so each is the score vector of the experiment in \eqref{eq:canonical-score-experiment}, with two agents and one deviation each, and both orders are invariant to the rescaling. For more agents, or more deviations, add states \((i,d)\) with \(p_{id}=p_0\) and \(q_{id}=q_0\).
  \end{proof}

  \begin{example}
  \label{ex:one-agent-lcx}
  Let \(n=1\) and \(D_1=\{1,2\}\), let \(Z\) equal \(1\) or \(-1\) with probability \(1/2\) each, and let \(P\) and \(Q\) be the experiments in \eqref{eq:canonical-score-experiment} with score vectors \(X=(Z,Z)\) and \(Y=(Z,-Z)\). For \(\lambda\in\R_+^2\), \(\lambda\cdot X=(\lambda_1+\lambda_2)Z\) and \(\lambda\cdot Y=(\lambda_1-\lambda_2)Z\), so \(\lambda\cdot X\geq_{\mathrm{cx}}\lambda\cdot Y\), and \(P\succeq_\Phi Q\). However, \(X_1-X_2=0\) and \(Y_1-Y_2=2Z\), so \(P\geq_{\mathrm{lcx}}Q\) fails. Under \(Q\), the signal distinguishes the two deviations from each other, but that distinction does not help the principal deter both simultaneously: their equal mixture induces the same signal distribution as the target action.
  \end{example}
  \end{document}